\documentclass[a4paper,reqno,oneside]{amsart}
\usepackage{etoolbox} 

\usepackage[utf8]{inputenc}
\usepackage{a4wide}
\usepackage{amsmath}
\usepackage{amssymb}
\usepackage[english]{babel}
\usepackage{color}
\usepackage{enumitem}
\usepackage[breaklinks,colorlinks=true, citecolor=blue]{hyperref}
\usepackage{dsfont}
\usepackage{mathrsfs}
\usepackage{mathtools}
\usepackage{algorithm}
\usepackage[noend]{algpseudocode}
\usepackage{graphicx}
\usepackage{stmaryrd}
\usepackage{thm-restate}
\usepackage[normalem]{ulem}
\usepackage{tikz}
\usetikzlibrary{matrix}
\usetikzlibrary{arrows}
\usetikzlibrary{patterns, shapes, positioning}
\usetikzlibrary{decorations.pathmorphing,shapes}
\usepackage{makecell, multirow} 
\usepackage{setspace}
\usepackage{xspace}
\usepackage{comment}
\usepackage{bbm}
\usepackage[foot]{amsaddr}
\usepackage{tcolorbox}
\usepackage{caption}

 \newcommand{\F}{\mathbb{F}}

\renewcommand{\vec}[1]{\mathbf{#1}}

\newcommand{\xv}{\vec{x}}
\newcommand{\yv}{\vec{y}}
\newcommand{\cv}{\vec{c}}
\newcommand{\ev}{\vec{e}}

\newcommand{\sv}{\vec{s}}
\renewcommand{\yv}{\vec{y}}

\newcommand{\GL}{\mathbf{GL}}

\newcommand{\CC}{\mathcal{C}}
\newcommand{\acts}{\curvearrowright}

\newcommand{\abs}[1]{\left|#1\right|}

\newcommand{\ket}[1]{\left|#1\right\rangle}
\newcommand{\bra}[1]{\left\langle#1\right|}

\newcommand{\Set}[2]{\left\{#1\colon\;#2\right\}}

\newcommand*{\eqdef}{\stackrel{\text{def}}{=}}

\newtheorem{definition}{Definition}

\newtheorem{lemma}{Lemma}
\newtheorem{proposition}{Proposition}
\newtheorem{remark}{Remark}
\newtheorem*{remark*}{Remark}
\newtheorem{theorem}{Theorem}
\newtheorem*{theorem*}{Theorem}
\newtheorem{fact}{Fact}
\newtheorem{problem}{Problem}

\newtheorem{corollary}{Corollary}

\newtheorem*{problem*}{Problem}
\newtheorem*{example*}{Examples}

\newcommand{\norme}[1]{\| #1 \|}

\DeclareMathOperator{\Prob}{\mathbb{P}}

\newcommand{\stab}{H}

\newcommand{\QFT}{\mathcal{F}}

\newcommand{\A}{\mathcal{A}}

\newcommand{\B}{\mathcal B}
\newcommand{\C}{\mathbb C}

\newcommand{\zv}{\mathbf{z}}
\newcommand{\tv}{\mathbf{t}}

\newcommand{\maxence}[1]{\footnote{\textcolor{blue}{\textbf{[\ Max\ :\ #1]}}}}

\renewcommand{\geq}{\geqslant}
\renewcommand{\leq}{\leqslant}

\newcommand{\proj}[1]{\ket{#1}\hspace{-4pt}\bra{#1}}

\newcommand{\dcoset}{\stab \hspace{-2pt}\setminus \hspace{-2pt}G/\stab}

\newcommand{\ketbra}[2]{|#1\rangle\hspace{-3pt}\langle#2|}

\newcommand{\braket}[2]{\langle #1 | #2 \rangle}

\newcommand{\cO}{\mathcal{O}}
\newcommand{\Span}{\mathbf{Span}}
\newcommand{\LWE}{\textsf{LWE}}
\newcommand{\LWO}{\textsf{LWO}}
\newcommand{\DP}{\textsf{DP}}
\newcommand{\LIP}{\textsf{LIP}}
\newcommand{\CEP}{\textsf{CEP}}

\newcommand{\dtr}[2]{\mathrm{D}_{\mathrm{tr}}\left(#1,#2\right)}

\newcommand{\ideal}{\Psi_{\mathrm{ideal}}}

\newcommand{\bfemph}[1]{{\bf \noindent #1}}

\newcommand{\CK}{\cO_K}

\newcommand{\gbinomtwo}[2]{\genfrac{[}{]}{0pt}{}{#1}{#2}_2}

\author{Thomas Debris--Alazard$^{\star}$}
\email{thomas.debris@inria.fr}

\author{Maxence Jauberty$^{\star}$}
\email{maxence.jauberty@inria.fr}

\address{$^{\star}$ Inria and  Laboratoire LIX, \'Ecole Polytechnique, Palaiseau, France}

 \title{When Delsarte meets Regev: a quantum algorithm for sampling dual points from Homogeneous spaces}

\begin{document}

\maketitle

\begin{abstract}
	Regev’s quantum reduction has proved to be a fundamental quantum algorithm in cryptography, but also, more recently, in quantum computing. This reduction demonstrated that Learning With Errors ($\mathsf{LWE}$) is a problem particularly well-suited to cryptography by identifying its source of hardness and thereby providing strong guarantees regarding its difficulty. Regev's framework has also proved recently to be particularly useful in demonstrating algorithmic quantum advantages.

	We extend Regev’s quantum reduction to a much more general context using objects from Delsarte’s association scheme theory (tools originally useful for obtaining packing bounds), in particular Gelfand pairs and Fourier theory derived from homogeneous spaces via representation theory. We obtain a quantum reduction which identifies the Learning With Orbits ($\mathsf{LWO}$) problem and its source of hardness. $\LWO$ is a problem parametrized by the choice of a group and a set on which it acts. We show how to make this choice in order to recover $\LWE$, but also problems that, at first sight, appear unrelated, such as those involving in deciding whether two Euclidean lattices or two linear codes are isometric like $\LIP$, as well as problems whose hardness is used as a security assumption in multivariate--  and isogeny--based cryptography. Therefore our quantum reduction makes it possible to identify the source of hardness for the vast majority (if not all) of the problems used in quantum-safe cryptography.

	Another of our contributions is to show, via our reduction, how to use Sendrier’s so-called support-splitting algorithm (which efficiently compute the underlying isometry between any two isometric binary linear codes) as well as the quantum Fourier transform over $\GL_{n}(\F_2)$, to obtain in sub-exponential time a quantum sampler that would, in principle, require exponential time in the classical setting. This thus demonstrates how our approach can be used to achieve potential new algorithmic quantum advantages.

	These are preliminary results. Our quantum algorithm offers a huge degree of freedom: to be instantiated, it requires only a homogeneous space, that is, a group acting transitively on a set.  
\end{abstract} \section{Introduction}

Public-key cryptography based on Euclidean lattices is undoubtedly nowadays considered to be the most secure form of cryptography. This can surely be traced back to the introduction by Regev~\cite{R05}  of the Learning with Errors (\LWE) problem (which basically amounts to solving a linear system where in the list of equations some are ``with errors''). The main
appeal of \LWE{} for cryptographic applications rests on its simplicity: it is almost straightforward to design
encryption schemes whose security relies on its hardness. It has therefore been crucial to give evidences that \LWE{} was indeed a hard problem, and a particularly convincing argument has been to trace its hardness back to an identifiable source, thereby assuring us of its intractability. This is precisely what Regev did, and to understand how, we need to move a bit backward, before the introduction of \LWE.

Historically, there were many attempts to compute efficiently points in a lattice with a small Euclidean norm. It was certainly motivated by the fact that doing so would provide an efficient algorithm to break \textsf{RSA} \cite{S91b}. However, this approach was not successful. Instead, \textsf{RSA} was eventually broken by Shor's quantum algorithm \cite{S94a} which does not rely on a subroutine computing short lattice points. Instead, Shor used the ability of quantum computers to efficiently perform {\it Fourier transforms}.

	Probably motivated by the research of an efficient algorithm to compute short lattice points, Regev turned to Shor's powerful approach: the use of a quantum Fourier transform. Certainly, but how should this quantum operator be used for this purpose? In particular, to which quantum state should it be applied to be useful? Given that the quantum Fourier transform is a unitary operator, it is invertible. A rather natural way of answering these questions is thus to apply its inverse on the final state, {\it i.e.,} the one we would like to quantumly compute in order to obtain short lattices points. Surprisingly, Regev showed \cite{R05} that the resulting quantum state has a particularly simple form: it is a noisy superposition over the {dual lattice}, but above all, this state can generically be built by using any \LWE{} solver over this dual lattice. 
	 In other words, Regev provided via the use of a quantum Fourier transform a reduction: \LWE{} is harder than finding a short lattice point.
Instead of providing attacks, translation of Shor's approach by Regev resulted in the identification of \LWE{} as a suitable problem for cryptography, showing that attacks, {\it i.e.,} cryptanalyses, and proofs of hardness, {\it i.e.,} reductions,  are two sides of the same coin. This identification was a major achievement, \LWE{} hardness is currently one of the most used assumptions to ensure the security of quantum safe cryptographic schemes.
	
	There has recently been a particularly marked resurgence of interest in Regev’s reduction.
		Starting with~\cite{CLZ22}, a long line of works (see for instance~\cite{YZ22,JSWZSKIKB25,CT25a,BDGJLS26}) has demonstrated how this framework can provide quantum algorithmic advantages (though the initial quantum advantage \cite{CLZ22} have ultimately turned out not to be such \cite{KOW25}). 
	The idea is rather simple. 
As we just saw, a decoder on a dual lattice, {\it i.e.,} an \LWE{} solver on this lattice, can be used to prepare a quantum state such that applying the quantum Fourier transform on it and then  measuring
	gives a sample concentrated on short vectors of the primal lattice. When decoding, {\it i.e.,} solving \LWE{}, dominates the cost of the reduction, it also governs the running time of the sampler. It turns out that, for some highly
	structured lattices (in particular far from random), decoding on the dual side is easy, while
	sampling short vectors on the primal side still appears hard classically. This is where Regev's framework yielded quantum
	speed-ups.

	Given this state of affairs, and given the considerable influence of Regev’s reduction beyond the cryptographic community, it becomes natural to ask the following question:
	\medskip  
	\begin{center}
		{\it Would it be possible to extend Regev’s reduction to broader contexts with the hope to identify new hard problems \`a la $\mathsf{LWE}$ as well as new quantum advantages?}
	\end{center}
	\medskip
	
	One partial answer came from coding theory where an adaptation of Regev’s reduction has shown that finding codewords of low Hamming weight in a linear code reduces to the Decoding Problem (\textsf{DP}) in the Hamming metric (but also in the rank metric)~\cite{DRT23}. This is hardly
	surprising given the close similarity between \textsf{DP} and \LWE{}  (the difference between both problems lies in the size of the modulus and the non-linear constraints on the errors under consideration).

	Unfortunately, Regev's framework has never been extended to other useful problems in cryptography like for instance the Lattice Isomorphism Problem (\textsf{LIP}) \cite{PS97, HR14,DvW22} or the Code Equivalence Problem
	(\textsf{CEP}) \cite{PR97, S00,BMPS20}. The former asks for an orthogonal transformation (and therefore an isometry for the Euclidean norm) mapping one given lattice onto another, and the latter for a coordinate permutation (and therefore an isometry for the Hamming metric) mapping one given linear code onto another.
	At first sight, it may seem understandable that Regev’s reduction has yet to be extended to \LIP{} or \CEP{}, given how far these problems seem from \LWE{} and \DP{}. However, after a closer look, the absence of such an extension is rather surprising. To see why, let us recall how the reduction works.
\medskip

	{\bf \noindent Regev's reduction in a nutshell.} In \LWE, one is given $(\vec{A},\vec{A}\vec{s}+\vec{e})$ where~$\vec{A} \in \left( \mathbb{Z}/q\mathbb{Z}\right)^{m \times n}$ and the error $\vec{e}\in (\mathbb{Z}/q\mathbb{Z})^{m}$ has ``small'' coefficients modulo $q$, and one is asked to recover $\vec{e}$. It defines a lattice--based problem as it can be viewed as decoding the lattice $\vec{A}\left( \mathbb{Z}/q\mathbb{Z}\right)^{n} + q\mathbb{Z}^{m}$, where decoding means recovering the closest lattice point from a given target. Regev's reduction (as re-interpreted in \cite{SSTX09}) ultimately computes a short point in the dual of the above lattice,~{\it i.e.,}
	$$
	\Lambda_{q}^{\perp}(\vec{A}) \eqdef \left\{ \vec{x} \in \mathbb{Z}^{m}\colon\; \vec{x}^{\top}\vec{A} = \vec{0} \bmod{q} \right\}.
	$$
	To do so, it performs the following three steps that we could summarize as: $(i)$ use a \LWE{} solver,~$(ii)$ apply the Quantum Fourier Transform ($\mathsf{QFT}$) and $(iii)$ measure in the appropriate basis. 
	\begin{enumerate}[label=\textcolor{blue}{\arabic*.}, ref=\arabic*]\setlength{\itemsep}{5pt}
		\item \label{step1}
		Given $\vec{A} \in \left( \mathbb{Z}/q\mathbb{Z} \right)^{m \times n}$, use a quantized version of any classical algorithm solving \textsf{LWE} for some error distribution $|f|^{2}$ to prepare the superposition of noisy lattice points, 
		\begin{equation}\label{eq:psit} 
			\frac{1}{\sqrt{Z}}\;\sum_{\vec{s} \in \left( \mathbb{Z}/q\mathbb{Z} \right)^{n}, \; \vec{e} \in \left( \mathbb{Z}/q\mathbb{Z} \right)^{m}} f(\vec{e}) \ket{\vec{A}\vec{s} + \vec{e}},
		\end{equation} 
		where $Z$ is a normalizing constant.
		This is done via the following steps,
		\medskip 
		\begin{enumerate}[label=\textcolor{red}{\roman*.}, ref=\roman*]\setlength{\itemsep}{5pt}
			\item\label{substep:i} by preparing first the following superposition,
			$$
			\frac{1}{\sqrt{q^{n}}} \sum_{\vec{s} \in\left( \mathbb{Z}/q\mathbb{Z} \right)^{n}} \sum_{\vec{e} \in \left( \mathbb{Z}/q\mathbb{Z} \right)^{m}} f(\vec{e}) \ket{\vec{A}\vec{s}}\ket{\vec{e}},
			$$ 
			\item\label{substep:ii} then adding the second register to the first one to get the entangled state 
			$$
			\frac{1}{\sqrt{q^{n}}} \sum_{\vec{s} \in \left( \mathbb{Z}/q\mathbb{Z} \right)^{n}} \sum_{\vec{e} \in \left( \mathbb{Z}/q\mathbb{Z}\right)^{m}} f(\vec{e})\ket{\vec{A}\vec{s} + \vec{e}}\ket{\vec{e}},
			$$
			\item\label{stepiii} and finally disentangling it thanks to a quantized version of any algorithm solving \textsf{LWE}, which recovers $\vec{e}$ from $\vec{A}\vec{s} + \vec{e}$, and then subtracts it from the first register to get the state
			$$
			\frac{1}{\sqrt{Z}} \sum_{\vec{s} \in \left( \mathbb{Z}/q\mathbb{Z} \right)^{n}} \sum_{\vec{e} \in \left( \mathbb{Z}/q\mathbb{Z} \right)^{m}} f(\vec{e}) \ket{\vec{A}\vec{s}+\vec{e}}\ket{\vec{0}}.
			$$
		\end{enumerate} 
		\item\label{step2} Apply the $\mathsf{QFT}$ to obtain a superposition of elements $\vec{x}^{\perp}$ in the dual lattice $\Lambda_{q}^{\perp}(\vec{A})$,  
		\begin{equation}\label{eq:dualLV} 
			\sum_{\vec{x}^{\perp} \in\Lambda_{q}^{\perp}(\vec{A})} \widehat{f}\left(\vec{x}^{\perp}\right)\ket{\vec{x}^{\perp}}\ket{\vec{0}}
		\end{equation} 
		where $\widehat{f}$ is the Fourier transform of $f$.

		\item\label{step3} Measure the first register to output $\vec{x}^{\perp} \in \Lambda_{q}^{\perp}(\vec{A})$ with probability $|\widehat{f}\left(\vec{x}^{\perp}\right)|^{2}$. 
	\end{enumerate}
	\medskip

	Adapting this framework to \LIP{} and \CEP{} settings therefore initially boils down to using an oracle that solves one of these problems and then applying a $\mathsf{QFT}$. 
To simplify our discussion (and without loss of generality), let us restrict ourselves to the case of \CEP{} in the binary setting. In this problem, one is given as input a binary linear code $\mathcal{C}$, that is a subspace of $\mathbb{F}_{2}^{n}$ with dimension\footnote{Fixing the dimension of a linear code is equivalent to fixing the covolume of a lattice}~$k$ and its permuted $\pi \cdot \mathcal{C} \eqdef \left\{ (c_{\pi^{-1}(1)},\dots,c_{\pi^{-1}(n)})\colon \; \vec{c} \in \mathcal{C} \right\}$ where $\pi \in \mathfrak{S}_{n}$, and one is asked to recover~$\pi$. Following Step~\ref{step1} of Regev’s framework consists in performing the following quantum computations, which in its step \ref{substep:ii} disentangles the first register given an oracle that recovers $\pi$ from~$\pi \cdot \mathcal{C}$, 
	\begin{equation}\label{eq:QSpiC}
	\sum_{\pi \mathfrak{S}_{n}}\ket{\mathcal{C}}\ket{\pi} \xrightarrow{\textup{\ref{substep:i}}} \sum_{\pi \in \mathfrak{S}_{n}} \ket{\pi \cdot \mathcal{C}}\ket{\pi} \xrightarrow{\textup{\ref{substep:ii}}}  \sum_{\pi \in \mathfrak{S}_{n}} \ket{\pi \cdot \mathcal{C}}\ket{\pi^{-1} \pi}= \sum_{\pi \in \mathfrak{S}_{n}} \ket{\pi \cdot \mathcal{C}}\ket{\mathrm{id}}.
	\end{equation}

	Adapting Step~\ref{step1} therefore seems straightforward. However, to follow Step~\ref{step2}, we must now apply a $\mathsf{QFT}$. But (and this was deliberate) 
we have not yet explicitly specified which\footnote{Recall that Fourier transforms are defined relatively to an underlying group.} $\mathsf{QFT}$ was under consideration in the original reduction. 
	\medskip

	{\bf \noindent Decoding as inverting an action.}
Regev's reduction uses the $\mathsf{QFT}$ over the {\it additive group} $(\mathbb{Z}/q\mathbb{Z})^{m}$ and this is not a coincidence. Viewing $\sum_{\vec{x}} h(\vec{x})\ket{\vec{x}}$ as the expansion of the function~$h$ in the canonical basis of Dirac delta functions, we identify the quantum state from Equation~\eqref{eq:psit}, 
	$$
	\sum_{\vec{s}\in(\mathbb Z/q\mathbb Z)^n}
	\sum_{\vec{e}\in(\mathbb Z/q\mathbb Z)^m}
	f(\vec{e})\ket{\vec{A}\vec{s}+\vec{e}}
	$$
	as the {\it convolution} of the indicator function of the ($q$-ary) code $\left\{\vec{A}\vec{s}\colon\; \vec{s}\in(\mathbb Z/q\mathbb Z)^n\right\}$ with the error function $f$, up to normalization. The Fourier transform over $(\mathbb{Z}/q\mathbb{Z})^{m}$ of this convolution is then proportional to the {\it product} of $\widehat f$ and the indicator function of the dual code $\Lambda_q(\vec{A})^\perp$, which incidentally explains why Regev's reduction ends with the quantum superposition over the dual code with amplitude~$\widehat{f}$, {\it i.e.,} 
$$
	\mathsf{QFT}_{(\mathbb{Z}/q\mathbb{Z})^{m}}\sum_{\vec{s}\in(\mathbb Z/q\mathbb Z)^n}
	\sum_{\vec{e}\in(\mathbb Z/q\mathbb Z)^m}
	f(\vec{e})\ket{\vec{A}\vec{s}+\vec{e}} = \sum_{\vec{x}^{\perp} \in\Lambda_{q}^{\perp}(\vec{A})} \widehat{f}\left(\vec{x}^{\perp}\right)\ket{\vec{x}^{\perp}} \ . 
	$$

	Regev's  reduction therefore crucially relies 
on the fact that the used Fourier transform maps a convolution into a product. It is worth noting that this stems from the fact that {\it all} translation operators are diagonal in the Fourier basis (which is the image by the Fourier transform of the basis of Dirac delta functions). This then allows us to make the connection between the used $\mathsf{QFT}$ and the decoder used for disentangling.
	The $\LWE$ decoder is nothing other than the operation that inverts the action induced by translation operators, {\it i.e.,} from $\vec{e} \cdot \vec{A}\vec{s}\eqdef \vec{A}\vec{s}+ \vec{e}$, it removes the error term $\vec{e}$. Therefore, the $\mathsf{QFT}$ to be used within Regev's framework is nothing other than the operator that co-diagonalises the operators which the ``decoder'', in turn, inverts.

	Applying this reasoning into the context of $\CEP$, where the ``decoder'' consists of inverting the action of $\pi \in \mathfrak{S}_{n}$ on a linear code $\mathcal{C}$,
therefore naturally leads to consider the $\mathsf{QFT}$ over the symmetric group $\mathfrak{S}_n$.
	Unfortunately, this does not
yield anything of interest.
This can be noticed from the following. Let $H$ be the so-called automorphism group (or $\mathfrak{S}_{n}$--stabilizer) of the linear code $\mathcal{C}$, {\it i.e.,}~$H \eqdef \left\{ \pi \in \mathfrak{S}_{n}\colon \; \pi \cdot \mathcal{C} = \mathcal{C} \right\}$. Then the resulting quantum state from Equation~\eqref{eq:QSpiC} can be rewritten as
$$
	 |H| \sum_{\pi H \in \mathfrak{S}_{n}/H} \ket{\pi \cdot \mathcal{C}}\ket{\mathrm{id}},
$$
	 since the permutations that send $\mathcal{C}$ to $\pi \cdot \mathcal{C}$ are exactly those in the left coset $\pi H$. To apply the $\mathsf{QFT}$ over
	 $\mathfrak{S}_{n}$ to the first register, we encode each
	 $\ket{\pi \cdot \mathcal{C}}$ as the uniform superposition
	 $\frac{1}{\sqrt{|H|}}\sum_{\sigma \in \pi H}\ket{\sigma}$.
	 The distinct left cosets $\pi H$ partition $\mathfrak{S}_n$, so each permutation appears in exactly one of the coset superpositions. After normalization, the first register is therefore in the state
	 $
	 \frac{1}{\sqrt{n!}}\sum_{\sigma \in \mathfrak{S}_n}\ket{\sigma}.
	 $
	 Applying the $\mathsf{QFT}$ to this register then gives a state with zero amplitude at
	 every output label except one (in particular we loose the dependency in $\mathcal{C}$), just as the $\mathsf{QFT}$ over a cyclic group sends the uniform superposition to $\ket{0}$.
Our approach to generalising Regev’s reduction by interpreting it as inverting an action 
	and then applying the $\mathsf{QFT}$ associated to this action, therefore seems to yield nothing more than a trivial quantum state, rendering our efforts futile.

	Fortunately, the story is not over. It turns out that we have not fully exploited the degree of freedom on the choice of the group from which the Fourier transform is derived. 
	Note that what caused our approach to fail in the $\CEP$ setting is that the built quantum state is uniform across the cosets of $\mathfrak{S}_{n}/H$. Therefore, applying the $\mathsf{QFT}$ over $\mathfrak{S}_n $ will, roughly speaking, yield the trivial state~$\ket{0}$. It is however possible to interpret the cosets of $\mathfrak{S}_{n}/H$ as belonging to a {\it larger} group $G$, in which case the $\mathsf{QFT}$ on $G$ will have no reason to yield the trivial state. We previously proposed applying the $\mathsf{QFT}$ over $\mathfrak{S}_n$ by analogy with Regev’s reduction, where all operations appear to take place within the group $(\mathbb{Z}/q\mathbb{Z})^{m}$ precisely where the elements of the action ``reside''. However, 
	it is entirely possible that the commutativity of the group $\left( \mathbb{Z}/q\mathbb{Z}\right)^{m}$ is blinding us (commutativity can tend to oversimplify structures) and leading us to the wrong interpretation. As we will see later, it is indeed the case (for instance the right $\mathsf{QFT}$ to apply in the $\mathsf{CEP}$ setting is over $\GL_n(\F_2)$). But to understand why, and how deriving the right algebraic structures to consider, we have to come back to Regev's reduction, and particularly its last step. 
	Step~\ref{step3} reveals certain quantities that turn out to have connections with structures which are surprisingly derived from the Fourier theory over non-commutative groups, even in the $\LWE$ case! 
\medskip

	{\bf \noindent Regev's reduction and packing bounds.} Up to now, we had not clarified an important point. Errors usually considered in $\LWE$ do indeed have small coefficients modulo $q$, but more precisely, they have a small Euclidean norm $\| \cdot \|_{2}$ (when viewing $(\mathbb{Z}/q\mathbb{Z})^{m}$ as a subset of $\mathbb{R}^{m}$).  Regev's reduction encodes this in the choice of the amplitude function~$f$ of the quantum state derived from Equation~\eqref{eq:psit}. If the $\LWE$ solver decodes at distance $t$, then the amplitude function~$f$ must be centred on vectors of Euclidean norm~$t$, {\it i.e.,}~$\sum_{\vec{x}\in \mathcal{S}_{t}} |f(\vec{x})|^{2} \approx 1$ where $\mathcal{S}_{t}$ denotes the set of words with Euclidean norm $t$ (similarly, Regev's reduction in the Hamming case considers amplitudes $f$ centred on vectors with Hamming weight $t$).
	The original approach has consisted of choosing $f$ as the square root of an appropriate Gaussian distribution (or the square root of a Bernoulli distribution in the Hamming case), {\it i.e.,} 
	$$
	f = \sqrt{\rho_{t}} \quad \mbox{ where }\; \rho_{t}(\vec{x}) \eqdef \mathrm{e}^{-\frac{\pi \| \vec{x} \|_{2}^{2}}{s^{2}}}/s^{m} \; \mbox{ with } \; s \eqdef t\sqrt{2\pi/m}\ .
	$$  
	 However, this choice puts hard constraints on the reduction, particularly during the final step. The vectors of the measured dual code $\Lambda_{q}(\vec{A})^{\perp}$ follow the distribution $|\widehat{f}|^{2} = \rho_{t^{\perp}}$ where
	 \begin{equation}\label{eq:tperp}
		t^{\perp} \eqdef \frac{n}{4\pi t } \ . 
	 \end{equation} 
	 Thus, decoding at distance $\approx t$, implies sampling dual vectors with ``dual'' norm $\approx t^{\perp}$. But as noticed in \cite{DRT23}, the ``dual'' relation $t \mapsto t^{\perp}$ turns out to have an intriguing connection with the area of packing bounds, {\it i.e.,} upper bounds on the covolume $1/|\Lambda|$ of a lattice $\Lambda\subseteq \mathbb{R}^{m}$ given its minimum distance $d$.  It is a very fundamental and old issue to determine the best upper bound. Among the most powerful techniques we have the linear programming approach as originally introduced by Delsarte in the code-based setting \cite{D72,MRRW77} where the goal is to provide upper-bounds on the size $|\mathcal{C}|$ of a code $\mathcal{C} \subseteq \mathbb{F}_{q}^{n}$ (non-necessarily linear) given its minimum distance. It has then been demonstrated how to adapt these  bounds into the lattice context~\cite{KL78,L79a,CE03} via the same approach but in different spaces as explained by {Conway} and {Sloane} \cite[Ch. $9$]{CS99} or by {Delsarte} and {Levenshtein} \cite{DL98}.
For this reason, these bounds for codes and lattices 
	 	are known under the same name: {\it linear programming bounds}. 
	 One of these bounds, the first linear programming bound~\cite{MRRW77,L79a,CE03}, states,
\begin{equation}\label{eq:MRRW1} 
	 \left( |\Lambda | \cdot v_{m} \right)^{-1/m} \leq d^{\perp}(1+o(1))
	 \end{equation} 
	 where $v_m$ is the volume of the Euclidean ball of radius one and $d^{\perp}$ turns out to be the ``dual'' distance of $d$, defined as in Equation~\eqref{eq:tperp} with $t = d$. Equation~\eqref{eq:MRRW1} is therefore particularly surprising, as there is at first sight no reason why Regev’s reduction should yield fundamental quantities related to packing bounds. It turns out that a connection does exist via the Fourier theory. Indeed, as we are now going to explain, the first linear programming bound follows from a ``well-chosen'' Fourier theory. 
	 \medskip 
	 
	 {\bf\noindent Packing bounds from Delsarte's approach.} In order to simplify our discussion (in particular to avoid technical considerations related to the continuous case), and without loss of generality, let us describe the relation between linear programming bounds and Fourier theory in the case of binary codes, that is, subsets~$\mathcal{C}$ of the Hamming cube $\mathbb{F}_{2}^{n}$. Certain quantities that we are about to introduce will be important for understanding why our generalisation of Regev’s reduction is the correct setting to consider. Our discussion generalises to the continuous case, as explained in~\cite[Ch. $9$]{CS99}.

	 The first idea to derive upper-bounds on the size of $\mathcal{C}\subseteq \mathbb{F}_{2}^{n}$, given its minimum distance, 
	 $$
	 d \eqdef \min \Big\{\tau_{\textup{H}}\left( \vec{c}_1,\vec{c}_2\right)\colon \; \vec{c}_1,\vec{c}_2 \in \mathcal{C} \mbox{ and } \vec{c}_1 \neq \vec{c}_2 \Big\}, 
	 $$
	 where $\tau_{\textup{H}}$ stands for the Hamming distance (that is the number of coordinates where input vectors differ), is to introduce the weight distribution of $\mathcal{C}$, {\it i.e.,}
	 \begin{equation}\label{eq:wdc} 
	 \forall j \in [0,n], \quad a(j) \eqdef \frac{1}{|\mathcal{C}|}\cdot\Big| \left\{ (\vec{c}_1,\vec{c}_2) \in \mathcal{C}^{2}\colon \; \tau_{\textup{H}}(\vec{c}_1,\vec{c}_2) = j \right\} \Big|
	 \end{equation}
	 and to notice that by definition of the minimum distance $d$ of $\mathcal{C}$,
	 \begin{equation}\label{eq:constraints1}
	 a(0) = 1, \quad \forall j \in [1, d-1], \;\; a(j) = 0 \quad \mbox{ and } \quad  a \geq 0 \ . 
\end{equation}
	 In other words, the size $|\mathcal{C}| = \sum_{j=0}^{n} a(j)$ of $\mathcal{C}$ is the sum of the terms of a function $a$ that is positive but zero for certain inputs depending on $d$ and equal to $1$ in $0$. To derive an upper-bound on $|\mathcal{C}|$, we can therefore look for a function $a$ that satisfies these linear constraints and whose sum is maximized, which corresponds to solve a linear program. However, doing so with linear constraints from Equation~\eqref{eq:constraints1} yields only to trivial bounds on $|\mathcal{C}|$. Delsarte \cite{D72} subsequently observed that the weight distribution from Equation~\eqref{eq:wdc} of a code always satisfies further linear constraints given by the so-called  MacWilliams inequalities,
	 \begin{equation}\label{eq:dualwdc}
	 \forall j \in [0,n], \quad a'(j) \eqdef \sum_{\ell = 0}^{n} a(\ell) \Phi_{j}(\ell) \geq 0 
	 \end{equation} 
	 where the $\Phi_{j}$'s are the well-known Krawtchouk polynomials (see for instance~\cite[Ex. $1$]{DL98}). Simply adding this set of constraints to that of Equation~\eqref{eq:constraints1} to derive an upper-bound on the size of $\mathcal{C}$ then yielded the so-called first and second linear programming bounds \cite{MRRW77,R80}, which remained the best packing bounds for almost fifty years (see the recent work \cite{AG26}, which provides an improvement).

	 It turns out that the function $a'$, known as the {\it dual distribution} of the code, is nothing other than the standard Fourier transform over $\mathbb{F}_{2}^{n}$ of the weight distribution $a$ of the code $\mathcal{C}$ (where we view $a$ as a function on $\mathbb F_2^n$ by setting $a(\vec{x})\eqdef a(|\vec{x}|)$ with $|\cdot |$ being the Hamming weight, that is the number of non-zero coordinates). It is precisely here that we see the relation between linear programming bounds and Fourier theory.
	 But more importantly – and this is the key point of our discussion – what we have just explained can be applied to a much broader context than just the Hamming cube: {\it association schemes} as pointed out by Delsarte~\cite{D73}. These are essentially metric spaces $(X,\tau)$ to which we can append a graph structure with good properties (see for instance~\cite[\S 2.1]{CD25} or \cite[\S 2]{DL98}). This theory then allows to provide upper-bounds on the size of any subset $\mathcal{C}$ of $X$ with a fixed minimum distance,
	 $$
	 d \eqdef \min\Big\{\tau(\vec{c}_1,\vec{c}_2)\colon \; \vec{c}_1,\vec{c}_2 \in \mathcal{C} \mbox{ and } \vec{c}_1 \neq \vec{c}_2 \Big\}\ .
	 $$ 
	 The weight distribution $a_{(X,\tau)}$ is then defined as in Equation~\eqref{eq:wdc}, replacing the Hamming distance~$\tau_{\textup{H}}$ with~$\tau$. What is surprising is that association schemes come with a so-called ``$Q$--transform'' \cite[Definition 6]{DL98} which allows one to obtain the equivalent of the relation given in Equation~\eqref{eq:dualwdc}, the so-called generalized MacWilliams identities (see \cite[Theorem 3]{DL98}),
	 \begin{equation}\label{eq:acdualwdc} 
	 \forall j \in [0,n], \quad a_{(X,\tau)}'(j) = \sum_{\ell=0}^{n} a_{(X,\tau)}(\ell) \Phi_{j}^{(X,\tau)}(\ell) \geq 0
	 \end{equation} 
	 where we considered that $\tau\colon X \times X \rightarrow [0,n]$ and the $\Phi_{j}^{(X,\tau)}$'s are some polynomials depending of the underlying association scheme $(X,\tau)$.
	  A linear program can then be formulated to derive upper-bounds on $|\mathcal{C}|$ where $\mathcal{C} \subseteq X$ has minimum distance $d$.

	 Given the relation between Regev's reduction and the first linear programming bound on the Hamming cube, and given that this bound generalises to association schemes, it is not without foundation to suggest that association schemes may provide the appropriate framework for generalising Regev's approach. Let us recall that one of the frameworks in which we would like to generalise Regev's reduction is provided by the $\CEP$ problem. In this problem, given a $k$--dimensional code~$\mathcal{C}$ over $\mathbb{F}_{2}^{n}$ and its permuted $\pi\cdot \mathcal{C}$, the task is to recover $\pi$. Note that $\mathcal{C}$ can be viewed as {\it a point} in the space of $k$-dimensional vector spaces over $\mathbb{F}_{2}^{n}$, {\it i.e.,} the Grassmannian $\mathcal{G}_{2}(n,k)$ with parameters~$(n,k,2)$. Now, $\mathcal{G}_{2}(n,k)$, endowed with the ``intersection distance'', {\it i.e.,}~$\tau(\mathcal{C}_1,\mathcal{C}_2) \eqdef k - \dim (\mathcal{C}_1 \cap \mathcal{C}_2)$ given $\mathcal{C}_1,\mathcal{C}_2 \in  \mathcal{G}_{2}(n,k)$, turns out to be an association scheme, the so-called {\it $q$-Johnson association scheme} \cite{D78}.

	 It therefore seems that we are on the right avenue to generalise Regev’s reduction. However, as we have explained, Regev's reduction amounts to choosing an ``appropriate'' Fourier theory. Whilst Delsarte’s theory on the Hamming cube is clearly related to the standard Fourier theory over this group via the dual distribution $a'$ (it turns out that $a'$ in the case of a linear code $\mathcal{C} \subseteq \mathbb{F}_{2}^{n}$ is nothing other than the weight distribution of the dual code $\mathcal{C}^{\perp} \eqdef \left\{ \vec{x} \in \mathbb{F}_{2}^{n}: \; \forall \vec{c} \in \mathcal{C}, \; \sum_{i} x_i c_i = 0 \right\}$ of $\mathcal{C}$ \cite[\S 3. A.]{DL98}), it seems that we lose this relation with the Fourier theory when moving to general association schemes.  Indeed, the latter involves this times the $Q$--transform \cite[Definition 6]{DL98} to define~$a_{(X,\tau)}'$ as in Equation~\eqref{eq:acdualwdc}. But, this $Q$--transform is also derived from a Fourier theory! 
\medskip 
	
{\bf \noindent From association schemes to Gelfand pairs and homogeneous spaces.} Association schemes generally turn out to be structures which can be defined from ``richer'' structures called {\it Gelfand pairs}\footnote{Functions defined over association schemes turn out to be linear combinations of the so-called ``spherical'' functions of the associated Gelfand pairs, which form a {\it subclass} of the functions defined on Gelfand pairs.} \cite[pp. $60$--$61$]{Dia88}. These provide a lower-level description of the corresponding association
	schemes and are themselves objects \cite[Ch. F, \S 2]{Dia88} derived from what are known as {\it homogeneous spaces}  \cite[Ch. F, \S 1]{Dia88}. The latter are mathematical structures coming with a Fourier theory. A homogeneous space is simply a pair~$(G, X)$ where $G$ is a group acting transitively on the set~$X$, {\it i.e.,} for any~$\vec{x}, \vec{y} \in X$, it exists a~$g \in G$ such that~$g \cdot \vec{x} = \vec{y}$.
	These spaces are particularly well-suited for defining Markov chains on $X$, where the action of $G$ allows ``steps'' to be defined. And where there are Markov chains, there is Fourier theory. The latter is then defined via the group~$G$.    
Depending on the structure of $G$, the Fourier theory associated with the homogeneous space will be more or less complex and it may or not involve {\it representation theory}. The simplest case being when~$G$ is commutative, while difficulties (and representation theory) arise when commutativity is lost.
	In particular, the associated Fourier transforms no longer map functions from~$X \rightarrow \mathbb{C}$ to functions from~$X \rightarrow \mathbb{C}$, but instead it maps functions from~$X \rightarrow \mathbb{C}$ to functions returning complex matrices of size greater than~$1 \times 1$. Gelfand pairs are then special homogeneous spaces~$(G,X)$ in which a subclass of functions from~$X \rightarrow \mathbb{C}$, known as radial or spherical functions, admit a Fourier transform that {\it always} returns matrices of size~$1 \times 1$~\cite[Th. $9$, $(3)$]{Dia88}. Roughly speaking, Gelfand pairs allow us to mimic commutative Fourier theory when restricting to the so-called set of radial functions. It is worth noting that Gelfand pairs are abundant, being a Gelfand pair is asking very mild conditions. Now let us recall that what interests us is the relation with the $Q$--transform of association schemes and the Fourier theory derived from homogeneous spaces. It turns out that association schemes can be instantiated as Gelfand pairs~$(G,X)$, and the~$Q$--transform is precisely the Fourier transform over the group $G$ restricted to radial functions.  We have therefore achieved our aim: extending Regev’s reduction 
amounts to moving into a homogeneous space $(G,X)$, where the $\LWE$ instances live in~$X$ and the Fourier theory is that derived from the group $G$.
	
	\medskip

	{\bf \noindent Our contribution.} Just as Regev did with his reduction by identifying $\LWE$ and its source of hardness, we identify a problem that generalises $\LWE$, along with its source of hardness. We decided to call this problem Learning With Orbits ($\LWO$), and it is defined as follows. 
	\begin{problem*}[Learning With Orbits] Let $G$ be a group acting transitively on a set $X$, {\it i.e.,} $(G,X)$ being an homogeneous space. Let $\xv_0\in X$ and let $H$ be its stabilizer in~$G$, {\it i.e.,} 
		\begin{equation}\label{eq:H} 
		H \eqdef \left\{ g \in G, \; g \cdot \vec{x}_0 = \vec{x}_0 \right\}. 
		\end{equation} 
		Let $f:X\to \mathbb{C}$ such that $|f|^2$ is a distribution and $K$ be a subgroup of $G$. The Learning With Orbits $(\mathsf{LWO})$ problem is the following. 
		\medskip
		
		\noindent $\mathsf{LWO}(G,X,\xv_0,f,K)\colon$
		\begin{itemize}\setlength{\itemsep}{5pt}
			\item Given $\yv \eqdef k\cdot \vec{e}$ where $k$ is sampled uniformly from $K$ and $\vec{e}$ be sampled according 
			to $|f|^2$.
			\item Goal: find $k'\in k\left( H \cap K \right)$.
		\end{itemize}
	\end{problem*}

	\begin{remark*}
		We call the set $\mathcal{O}_{K} \eqdef \left\{ k \cdot \vec{x}_0\colon k \in K \right\} \subseteq X$ an orbit code. The $\mathsf{LWO}$ problem essentially amounts to recover $k\in K$ (up to a point in the stabilizer of $\vec{x}_0$) from $k \cdot \vec{e}$ which belongs to a ``close'' orbit of the orbit code $\mathcal{O}_{K}$, where closeness is encoded in $\vec{e}$ distributed as $|f|^{2}$. 
		Notice that it is entirely possible to instantiate $\mathsf{LWO}$ when there are no ``errors'', and this corresponds to:
given~$k \cdot \vec{x}_0 \in \mathcal{O}_{K}$, recover $k$. 
Surprisingly, this is not without interest, it basically amounts to consider problems like $\mathsf{LIP}$ or $\mathsf{CEP}$.
\end{remark*}

	The $\LWO$ problem generalises $\LWE$, $\DP$, but also $\CEP$ and $\LIP$, as well as the problems whose hardness is used as security assumption in multivariate-- and even isogeny--based cryptography. It essentially comes down to choosing the appropriate homogeneous space~$(G,X)$. Here are a few examples of instantiations. Of particular interest is the fact that the same problem
	may arise from different homogeneous space structures,
	each of which may highlight different geometric properties
	of the underlying space.
	\medskip

	{\bf \noindent Some instantiations of $\LWO$.}
		\begin{enumerate}\setlength{\itemsep}{5pt}
\item Let $G = \F_2^n$ act on $X = \F_2^n$ by translations,
that is, $\vec{c} \cdot \vec{e} = \vec{c} + \vec{e}$. Fixing
$\xv_0 = \mathbf{0}$, we have~$H = \{\mathbf{0}\}$, and
the corresponding orbit codes are precisely the linear
codes~$\CC \subseteq \F_2^n$. In this setting,
\[
\mathsf{LWO}\Big(\F_2^n,\F_2^n,\mathbf{0},f,\CC\Big)
\]
consists in recovering $\vec{c} \in \CC$ given
$\yv = \vec{c} \cdot \vec{e} = \vec{c} + \vec{e}$, where $\vec{c}$ is sampled
uniformly from~$\CC$ and $\vec{e}$ is sampled independently
according to the distribution $\abs{f}^2$. This is precisely
the decoding problem for $\CC$.

However, this homogeneous space structure does not intrinsically
capture the Hamming geometry. In particular, the orbit
decomposition under the stabilizer $H$ of the origin $\vec{x}_0$ yields no
simplification, as all orbits are singletons. To exploit the
symmetries of the Hamming metric, we have instead to consider
the following homogeneous space structure.

\item\label{ex:Hc}
Let $G = \F_2^n \rtimes \mathfrak{S}_n$ be the full isometry
group of the binary Hamming space, acting on~$X = \F_2^n$ via
$
(\vec{c},\pi) \cdot \vec{e} = \vec{c} + \pi(\vec{e})
$. 
Fixing $\xv_0 = \mathbf{0}$, we have
$H = \{\mathbf{0}\} \times \mathfrak{S}_n$.
Given a binary linear code $\CC \subseteq \F_2^n$, consider
the subgroup $K = \CC \times \{\mathrm{id}\}$ of $G$. Then,
\[
\mathsf{LWO}\Big(\F_2^n \rtimes \mathfrak{S}_n,
\F_2^n,\mathbf{0},f,K\Big)
\]
again amounts to recovering $\vec{c} \in \CC$ given
$\yv = (\vec{c},\mathrm{id}) \cdot \vec{e} = \vec{c} + \vec{e}$,
where $\vec{c}$ and $\vec{e}$ are sampled as above.

We thus recover the same decoding problem. However, in this setting the orbits of $H$ on $X$ are precisely the Hamming
spheres centered at the origin. Consequently, the orbit
decomposition of $X$ under $H$ consists of only $n+1$ orbits,
as opposed to $2^n$ in the previous example. In particular, a function $f:X\to\mathbb{C}$ is
$H$-invariant if and only if it depends solely on the
Hamming weight of its argument.
\item\label{ex:GLn} Let $G = \GL_{n}(\F_2)$ acting on $X = \mathcal{G}_{2}(n,k)$ be the set of $k$-dimensional subspaces of~$\F_2^n$ as~$A\cdot \mathcal{C} = \{Av\colon \; v\in \mathcal{C} \}$. 
			Fix $\xv_0 = \CC_0$ to be a linear code of dimension $k$ in $\F_2^n$. Consider~$K = \{P_\pi\colon\; \pi\in\mathfrak{S}_n\}$ with the permutations matrices $P_\pi \in \mathbb{F}_{2}^{n \times n}$ associated to~$\pi \in \mathfrak{S}_n$. Then $K\cong\mathfrak{S}_n$ is a subgroup and, 
			$$
			\mathsf{LWO}\Big(\GL_{n}(\F_2),\mathcal{G}_{2}(n,k),\CC_0,\mathbf{1}_{\CC_0},\mathfrak{S}_n\Big), 
			$$
			where $\mathbf{1}_{\CC_0}$ denote the Dirac delta at $\CC_0$, consists in recovering $\pi'\in \mathfrak{S}_n$ given $\CC = P_\pi \cdot \CC_0$ such that $P_{\pi'}\cdot \CC_0 = \CC$. That is one instance of the Code Equivalence Problem (\CEP).

			\item Let $G=\mathbf{GL}_n(\mathbb R)$ act on
			$X=\mathbf{Sym}_n^{++}(\mathbb R)$, the set of real symmetric
			positive definite matrices of size $n$, as
			$A\cdot Q=AQA^\top$. Fix $\mathbf x_0=Q_0$ to be an arbitrary
			positive definite quadratic form. Its stabilizer in $G$ is
			$H=Q_0^{1/2}\mathbf O_n(\mathbb R)Q_0^{-1/2}$.
			Consider the subgroup\footnote{Here we focus solely on the underlying algebraic structure, since \(\mathbf{GL}_n(\mathbb Z)\) admits no uniform distribution.}~$K=\mathbf{GL}_n(\mathbb Z)$ of
			unimodular matrices. Then,
			\[
			\mathsf{LWO}\Big(
			\mathbf{GL}_n(\mathbb R),
			\mathbf{Sym}_n^{++}(\mathbb R),
			Q_0,\mathbf 1_{Q_0},\mathbf{GL}_n(\mathbb Z)
			\Big)
			\]
			where $\mathbf 1_{Q_0}$ denotes the Dirac delta at $Q_0$,
			consists in finding, given $Q=UQ_0U^\top$, a matrix~$U'\in\mathbf{GL}_n(\mathbb Z)$ such that
			$U'Q_0(U')^\top=Q$. This is precisely the quadratic form
			formulation of the Lattice Isomorphism Problem
			(\textsf{LIP}) \cite[\S 2.2]{DvW22}.

			\item
			Let $p>3$ be a prime with $p\equiv 3\pmod 4$, and let
			$\pi=\sqrt{-p}$ and $\mathcal O=\mathbb Z[\pi]$. Let
			$X=\operatorname{Ell}_p(\mathcal O,\pi)$ denote the set of
			$\mathbb F_p$-isomorphism classes of supersingular elliptic curves~$E/\mathbb F_p$ with~$\operatorname{End}_{\mathbb F_p}(E)\simeq\mathcal O$,
			where Frobenius corresponds to~$\pi$.
			The ideal class group $G=\operatorname{Cl}(\mathcal O)$ acts freely and
			transitively on $X$ by $[\mathfrak a]\star E=E/E[\mathfrak a]$, using an
			integral representative prime to $p$.
			Take $\mathbf x_0=E_0\in X$ and $K=G$. Then~$~H=\{1\}$ and,
			\[
			\mathsf{LWO}\Big(\operatorname{Cl}(\mathcal O),
			\operatorname{Ell}_p(\mathcal O,\pi),E_0,
			\mathbf 1_{E_0},\operatorname{Cl}(\mathcal O)\Big)
			\]
			consists of recovering the unique ideal class $[\mathfrak a]$ given
			$E=[\mathfrak a]\star E_0$. This is the vectorization problem
			\cite[Problem~6]{Cou06} for the action used in \textsf{CSIDH}.

			\item Let $q$ be a prime power and let $X=\mathcal Q_{n,m}$
			denote the vector space of $m$-tuples of quadratic forms in
			$n$ variables over $\mathbb F_q$. Consider
			$
			G = \mathcal Q_{n,m} \rtimes
			\bigl(\mathbf{GL}_n(\mathbb F_q)
			\times \mathbf{GL}_m(\mathbb F_q)\bigr)
			$
			acting on $X$ by
			$
			(\mathbf P,S,T)\cdot\mathbf F
			= \mathbf P + T\circ\mathbf F\circ S^{-1}$. 
			Fix $\mathbf x_0=\mathbf F_0\in X$ and consider the subgroup
			$
			K = \{\mathbf 0\}\times
			\bigl(\mathbf{GL}_n(\mathbb F_q)
			\times \mathbf{GL}_m(\mathbb F_q)\bigr)
			$
			of $G$. Then,
			\[
			\mathsf{LWO}\bigl(G,\mathcal Q_{n,m},
			\mathbf F_0,\mathbf 1_{\mathbf F_0},K\bigr)
			\]
			consists in finding, given
			$\mathbf F=T\circ\mathbf F_0\circ S^{-1}$, a pair
			$(S',T')\in\mathbf{GL}_n(\mathbb F_q)
			\times\mathbf{GL}_m(\mathbb F_q)$ such that
			$\mathbf F=T'\circ\mathbf F_0\circ(S')^{-1}$.
			This is the homogeneous quadratic variant of the Isomorphism
			of Polynomials with Two Secrets problem (IP2S)
			\cite[Definitions~2.11 and~2.15]{DPS20}.
			
\end{enumerate}
		\medskip 
	
	The source of hardness of $\LWO$ is then obtained, as in Regev’s reduction, via three steps: $(i)$ using an $\LWO$ solver to disentangle a state, $(ii)$ applying $\mathsf{QFT}$ over the group $G$ to the resulting state, and then $(iii)$ measuring in a good basis. 
		\begin{enumerate}[label=\arabic*.]\setlength{\itemsep}{5pt}
		\item \label{grstep1}
		Given $(G,X,\xv_0,f,K)$, use a quantized version of any classical algorithm solving \textsf{LWO} for some error distribution $|f|^{2}$ to prepare the superposition of ``noisy orbit-points'', 
		\begin{equation*}
			\frac{1}{\sqrt{Z}}\;\sum_{k \in K, \; \vec{e} \in X} f(\vec{e}) \ket{k\cdot \vec{e}}
		\end{equation*} 
		where $Z$ is a normalizing constant.
		This is done via the following steps,
		\medskip 
		\begin{enumerate}[label=\roman*.]\setlength{\itemsep}{5pt}
			\item\label{grsubstep:i} by preparing first the following superposition,
			$$
			\frac{1}{\sqrt{|K|}} \sum_{k \in K} \sum_{\vec{e} \in X} f(\vec{e}) \ket{\vec{e}}\ket{k},
			$$ 
			\item\label{grsubstep:ii} then apply the action given by the element of the second register to the first one to get the entangled state 
			$$
			\frac{1}{\sqrt{|K|}} \sum_{k \in K} \sum_{\vec{e} \in X} f(\vec{e})\ket{k\cdot \vec{e}}\ket{k},
			$$
			\item\label{grstepiii} and finally disentangling it thanks to a quantized version of any algorithm solving \textsf{LWE}, which recovers $k' \in k \left( H \cap K \right)$ from $k \cdot \vec{e}$ (where $H$ is given in Equation~\eqref{eq:H}), and then apply its inverse from the first register to get the state
			$$
			\frac{1}{\sqrt{Z}} \sum_{k \in K} \sum_{\vec{e} \in  X} f(\vec{e}) \ket{k \cdot \vec{e}}\otimes \sum_{\ell \in H \cap K}\ket{\ell}
			$$
			and then remove the second register. 
		\end{enumerate} 
		\item\label{grstep2} Apply the $\mathsf{QFT}$ over the group $G$.

		\item\label{grstep3} Measure in an appropriate basis. 
	\end{enumerate}
	\medskip

	Our quantum algorithm therefore strictly follows Regev’s framework, but within the more general context provided by homogeneous spaces. We claim that it identifies the source of hardness of $\LWO$ and it also serves as a generalization of Regev’s quantum reduction. But,
	\medskip 
\begin{center} 
	$(a)$ {\it We don't even specify exactly what our reduction algorithm enables us to compute in the last measurement contrary to original Regev's reduction.}
	\end{center} 
\begin{center}
	$(b)$ {\it There is no evidence to suggest that our algorithm is the ``natural'' generalisation.}
	\end{center} 
	\medskip 
	
	All the difficulty in responding to these two comments lies in the fact that, as we have seen in our examples, the group $G$ under consideration is generally non-commutative. The $\mathsf{QFT}$ over $G$ therefore returns a quantum state represented by a non-diagonal matrix, the so-called irreducible  representations, but which is a block-diagonal matrix whose blocks have size $> 1 \times 1$.
	However, a matrix of size $> 1 \times 1$ implies an ambiguity in the choice of the basis to represent it. 
	Certain $\mathsf{QFT}$'s over non-commutative groups can be computed efficiently for a specific, well-chosen basis, while for other bases we do not have an efficient implementation. The measurement that can therefore be performed efficiently must necessarily be carried out in this ``good basis''. 
	This is referred to as {\it strong dual sampling}. In other words, 
	\begin{center} 
	{\it what our reduction enables to compute via the ``strong'' measurement depends heavily on the implementation of the $\mathsf{QFT}$ used.}
	\end{center} 
	Fortunately, with $\mathsf{QFT}_{G}$, there is also another, weaker measurement that is independent of the used implementation, and which can be carried out efficiently provided that $\mathsf{QFT}_{G}$ can be efficiently implemented. Essentially, this is a quantum measurement that returns a label $j$ of an irreducible representation. This is referred to as {\it weak dual sampling}. In other words,
	\begin{center} 
		{\it what our reduction enables to compute via the ``weak'' measurement doesn't depend of the considered implementation of the $\mathsf{QFT}$.}
	\end{center} 
	We borrowed the terminology ``strong'' and ``weak'' sampling from the quantum algorithm known as Fourier sampling \cite[Ch. $12$]{C22}, as the underlying issue is the same: strong Fourier sampling involves measuring in a particular basis of underlying irreducible representations, while weak Fourier sampling involves measuring the labels of irreducible representations. 
	
	Our remarks thus show that even to understand what the reduction computes, that is to answer comment $(a)$ above, we must specify the measure under consideration. In the case of strong sampling, it is even crucial to specify exactly how the $\mathsf{QFT}$ is computed, which obviously depends on the instantiation via $G$. It is therefore clear that we cannot generically answer this comment in the case of strong sampling, everything depends on the choice of $G$ under consideration. On the other hand, whilst strong dual sampling depends on the specific implementation of $\mathsf{QFT}$, weak dual sampling does not. The latter therefore allows us to describe what the reduction does without having to specify how the $\mathsf{QFT}$ is computed and thus it offers the possibility to give a generic answer to the comment $(a)$ above. But perhaps even more interestingly, as we will see below, via weak dual measurement we recover the dual distribution {\it \`a la} Delsarte (as in Equation~\eqref{eq:acdualwdc}), which justifies to our opinion that we generalize Regev's reduction, {\it i.e.,} it answers to the comment $(b)$ above. However, though weak dual sampling offers a clear interpretation, let us stress that our reduction does not reach its full potential with weak dual sampling which is a priori less ``useful'' than what strong dual sampling can measure. 
The situation in the Hamming cube is particularly illustrative and it helps to illustrate the difference between these two kind measurements in our case. Regev’s reduction, using a decoder of a linear code $\mathcal{C}\subseteq \mathbb{F}_{2}^{n}$, outputs before measurement the following superposition over the words of the dual of $\mathcal{C}$ (up to a normalisation factor), 
	$$
	\sum_{\vec{c}^{\perp} \in \mathcal{C}^{\perp}} \widehat{f}(\vec{c}^{\perp})\ket{\vec{c}^{\perp}} \ . 
	$$
	Strong dual sampling consists of sampling a word $\vec{c}^{\perp} \in \mathcal{C}^{\perp}$, while weak dual sampling amounts to sampling $J = |\vec{c}^{\perp}|$. In particular, $J$ follows the following distribution for some normalizing factor~$N$,
	\begin{equation}\label{eq:wsamplingF2n}
	\forall j \in [0,n], \quad \mathbb{P}\left( J = j \right) = \left|\widehat{f}(j)\right|^{2} \cdot \frac{\left| \left\{\vec{c}^{\perp} \in \mathcal{C}^{\perp}\colon \; |\vec{c}^{\perp}| = j \right\}\right|}{N}
	\end{equation} 
	where we implicitly supposed that $f$ was a radial function for the Hamming weight, {\it i.e.,} $f(\vec{x})$ for~$\vec{x} \in \mathbb{F}_{2}^{n}$ is only function of its Hamming weight, and thus its Fourier transform $\widehat{f}$ is also radial. We can therefore see that strong dual sampling allows us to compute words with small Hamming weight in the dual code, which is far more interesting than picking integers from a weight distribution. It is for instance illustrated by the fact that words with small Hamming weight in the dual code are useful for cryptanalysis (see the so-called dual attacks \cite{J01, MR09, CDMT22a, DP23a, CDMT24}). On the other hand, it turns out that weak dual sampling from Equation~\eqref{eq:wsamplingF2n} reveals intrinsic quantities of the association scheme $(\mathbb{F}_{2}^{n},\tau_{\textup{H}})$. Expressing these quantities in the language of association schemes will allow us to understand what our quantum reduction computes during weak dual sampling. First, it turns out for radial functions~$f$ we have,
$$
	\forall j \in [0,n], \quad \widehat{f}(j) =  \sum_{\ell = 0}^{n} f(\ell) \Phi_{j}(\ell)
	$$
	where this expression appeared in Equation~\eqref{eq:dualwdc} when discussing the ``dual distribution'' involved in Delsarte's theory. In particular, here the $\Phi_{j}$'s are Krawtchouk polynomials. Furthermore, we can rewrite the distribution of 
the weak dual sampler $J$ given in Equation~\eqref{eq:wsamplingF2n} as (recall that we suppose that $\mathcal{C}$ is linear),
	$$
	\forall j \in [0,n], \quad \mathbb{P}(J = j) = |\widehat{f}(j)|^{2} \cdot \frac{a'_{(\mathbb{F}_{2}^{n},\tau_{\textup{H}})}(j)}{N} \ . 
	$$
	In particular this formula only involves the dual weight distribution $a'$ and the polynomials $\Phi_{j}$ of the considered association scheme.

	This observation led us to realize that the weak dual sampler in the context of association schemes, when in our reduction we consider association schemes $(X,\tau)$ arising from homogeneous spaces $(G,X)$, allows us to sample according to the dual distribution $a'_{(X,\tau)}$ (see Equation~\eqref{eq:acdualwdc}) as shown in the following informal theorem!
It should be noted that all the examples we have given above are Gelfand pairs from which we can derive associated association schemes. In this case, our reduction is instantiated as the following informal theorem.

	\begin{theorem*}[Reduction for association schemes, informal]
		Let $(X,\tau)$ be an association scheme and~$G$ be the group such that $(G,X)$ is a Gelfand pair, in particular $G$ acts on $X$. We let $n$ denote the integer such that~$\tau: X \times X \rightarrow [0,n]$. Furthermore, we let $f: X \rightarrow \mathbb{C}$ denote a radial function, {\it i.e.,}~$f(h \cdot \vec{x}) = f(\vec{x})$ for all $\vec{x} \in X$ and $h \in H= \{ g \in G\colon g \cdot \vec{x}_0 = \vec{x}_0\}$ for some fixed ``origin''~$\vec{x}_0 \in X$.

		Suppose that we can solve $\mathsf{LWO}(G,X,\vec{x}_0,f,K)$ in time $T_{\mathsf{LWO}}$
and that we can compute~$\mathsf{QFT}_{G}$ in time~$T_{\mathsf{QFT}}$. 
		Then, we can perform in time $O\left(\log_2|G|+ T_{\mathsf{LWO}} + T_{\mathsf{QFT}}\right)$ the following weak dual sampling of $J \in [0,n]$ verifying,
		$$
		\forall j \in [0,n], \quad \mathbb{P}(J=j) = \widetilde{f}(j)\cdot \frac{a_{(X,\tau)}'(j)}{N}
		$$
		where $N$ is a normalizing constant, $a_{(X,\tau)}'$ is given in Equation~\eqref{eq:acdualwdc} and $\widetilde{f}$ is defined as
		$$
		\forall j \in [0,n], \quad \widetilde{f}(j) \eqdef \sum_{\vec{x} \in X} f(\vec{x})\Phi_{j}^{(X,\tau)}\left(\tau(\vec{x},\vec{x}_0)\right)
		$$
		where the $\Phi_{j}^{(X,\tau)}$'s are some polynomials depending on the underlying association scheme $(X,\tau)$.
	\end{theorem*}

	To our opinion, this first (informal) theorem, which by the way does not exploit the full power of our reduction by limiting itself to weak dual sampling, justifies why our approach generalizes Regev’s reduction. After a careful instantiation, we indeed recover $(i)$ Regev’s quantum reduction on the Hamming cube, but we also obtain $(ii)$ a first quantum reduction for $\CEP$, which incidentally appears to lead us to a plausible new algorithmic quantum advantage. Let us explain these two points.

	When we apply the above theorem to the association scheme $(\mathbb{F}_{2}^{n},\tau_{\textup{H}})$, the considered $\LWO$ is the decoding problem of linear codes in the Hamming cube for radial noise. Indeed, the Gelfand pair which realizes this association scheme and that ``respects'' the Hamming geometry turns out to be $(\F_2^n\ltimes \mathfrak{S}_n,\F_2^n)$ as explained in the above instantiations of $\LWO$. In particular, the radial functions defined as in the previous theorem are indeed radial functions in the usual sense, {\it i.e.,}~$f(\vec{x}) = f(\pi(\vec{x})) = f( (\vec{0},\pi) \cdot \vec{x} )$ for all $\vec{x} \in \mathbb{F}_{2}^{n}$ and $\pi \in \mathfrak{S}_{n}$.  
Instantiating the above theorem in this context then amounts to consider, 
	$$
	\mathsf{LWO}\Big(\F_2^n\ltimes \mathfrak{S}_n,\F_2^n,\mathbf{0},f,\CC\times \{\mathrm{id}\}\Big),
	$$ 
	where $\mathcal{C} \subseteq \mathbb{F}_{2}^{n}$ is a linear code. The above weak dual sampler instantiated in this setting then leads to Regev's sampler as given by Equation~\eqref{eq:wsamplingF2n}. Indeed, $a_{(\mathbb{F}_{2}^{n},\tau_{\textup{H}})}'$ is noting else than the weight distribution of the dual code $\mathcal{C}^{\perp}$ of $\mathcal{C}$ \cite[\S 3. A.]{DL98}.

	Let us now consider the setting given the $\CEP$ problem. Following the instantiation of Example~\ref{ex:GLn}, given a code $\mathcal{C}_0$ and $\pi \cdot \mathcal{C}_0$ as input, this problem asks to recover $\pi'$ such that~$\pi' \cdot \pi \cdot \mathcal{C}_0= \mathcal{C}_0$ which is nothing other than the following $\LWO$ problem where there are ``no errors'',
	$$
	\LWO\Big(\GL_n(\mathbb{F}_2), \mathcal{G}_2(n,k),\mathcal{C}_0,1_{\mathcal{C}_0},\mathfrak{S}_n\Big) \ .
	$$ 
	It turns out that this problem can be solved efficiently using the so-called support-splitting algorithm \cite{S00}. We therefore have a first ingredient for running efficiently the sampler from the above informal theorem. The other ingredient is to apply the $\mathsf{QFT}$ over $\GL_{n}(\F_2)$. It turns out that the latter can be computed in time $O\left(2^{n}\right)$ \cite{MRR04} which is sub-exponential in the size of~$\GL_{n}(\F_2)$. We thus obtain, in $O\left(2^{n}\right)$ time, the weak dual sampler $J \in [0,k]$ satisfying (we use the fact the ``Fourier transform'' of $f = \mathbf{1}_{\mathcal{C}_0}$ being the Dirac function at $\mathcal{C}_0$ is uniform):
	\begin{equation}\label{eq:dsamplerCEP}
	\forall j \in [0,k], \quad \mathbb{P}(J = j) = \frac{a'_{(\mathcal{G}_{2}(n,k),\tau)}(j)}{N}
	\end{equation} 
	where $\tau$ is the intersection distance, {\it i.e.,} $\tau(\mathcal{C}_1,\mathcal{C}_2) \eqdef k - \dim (\mathcal{C}_1 \cap \mathcal{C}_2)$ given $\mathcal{C}_1,\mathcal{C}_2 \in  \mathcal{G}_{2}(n,k)$, and~$a'$ is defined as
	$$
	a'_{(\mathcal{G}_{2}(n,k),\tau)}(j) = \sum_{\ell=0}^{k} a(\ell) \Phi_{j}^{(\mathcal{G}_{2}(n,k),\tau)}(\ell) 
$$
	where the $\Phi_{j}^{(\mathcal{G}_{2}(n,k),\tau)}$'s are the so-called $2$--Hahn polynomials~\cite{D78} and, 
	$$
	a(\ell) \eqdef \Big| \left\{ \mathcal{C} \in \mathfrak{S}_{n} \cdot \mathcal{C}_0\colon \; \tau(\mathcal{C},\mathcal{C}_0) = \ell \right\}\Big| \ .
	$$ 

	So, at first glance, it seems that for sampling classically $J$ according to the distribution given in Equation~\eqref{eq:dsamplerCEP}, we need to compute the function $a'_{(\mathcal{G}_{2}(n,k),\tau)}$. However, to compute this function, it appears that we a priori need to compute the $a(\ell)$'s, 
	which seems a priori non-trivial. Indeed, it is unclear how  we could find any alternative but to enumerate the $2^{\Theta(n\log n)}$ codes in the orbit~$\mathfrak{S}_{n} \cdot \mathcal{C}_0$. Our quantum sampler therefore seems to provide a quantum advantage, given that it works in times $O\left(2^{n}\right)$ time.

	This first potential quantum algorithmic advantage is, however, surprising. It is worth noting that we obtained it by instantiating $\LWO$ in the error-free case. But at the same time, if we had instantiated our quantum reduction and its weak dual sampler in this setting (with no errors) but within the Hamming cube for a linear code $\mathcal{C}$, we  would obtain as a sampler $J \in [0, n]$ such that,
	$$
		\forall j \in [0,n], \quad \mathbb{P}\left( J = j \right) = \frac{\left| \left\{\vec{c}^{\perp} \in \mathcal{C}^{\perp}\colon \; |\vec{c}^{\perp}| = j \right\}\right|}{|\mathcal{C}^{\perp}|} \ . 
	$$
	 Notice that this sampler is very easy to obtain. One simply needs to randomly pick $\vec{c} \in \mathcal{C}^{\perp}$ and return its Hamming weight. In particular, we do not need to enumerate the weight distributions of the code $\mathcal{C}$. This might lead us to believe that the weak dual sampler via our reduction in the $\CEP$ setting can also be easily obtained classically. However, it is important to note that the weak dual sampler in the Hamming cube can be obtained efficiently because we have a dual code structure that ``represents'' itself efficiently: it is a code, while it is of exponential size, we can represent it using a basis. However, in the case of $\CEP$, we do not a priori have this dual structure that allows for an ``efficient'' representation of the object that appears after applying the $\mathsf{QFT}$. This gives a first explanation of why it is not a priori trivial to obtain classically an efficient dual weak sampler in the setting provided by $\CEP$.
	\medskip

	{\bf \noindent Organisation of the paper.} The remainder of this paper is organized as follows. Section~\ref{sec:prelim} introduces the main definitions and recalls the basic facts about representation theory and Fourier analysis used throughout the paper. In Section~\ref{sec:FAGelfand}, we recall the concept of Gelfand pairs and explain how they lead to a ``simpler'' Fourier analysis.  Section~\ref{sec:LWO} is devoted to the Learning With Orbits $(\LWO)$ problem where we present its associated source of hardness via our quantum algorithm while Section~\ref{sec:inst} covers various instantiations. Finally, we conclude in Section~\ref{sec:conclusion} by discussing, among other things, several directions for future research.

\section{Preliminaries}\label{sec:prelim}

Our aim in this section is to fix some notation and recall standard results that we will use throughout the paper. We first consider group actions and homogeneous spaces, then recall some facts from representation
theory and Fourier analysis on finite non-commutative groups. We also briefly describe the quantum gate model of computation in this context. Our presentation is mainly based on the excellent references~\cite{Dia88, Sag01, C22}, to which we refer the reader for further details.
\medskip

{\bf \noindent Basic notation.}  The notation $x \eqdef y$ means that
$x$ is being defined as equal to~$y$. We let
$[a,b]$ denote the set of integers $\{a,a+1,\dots,b\}$ and $[b] \eqdef [0,b]$. For a finite set $\mathcal{S}$, we write $|\mathcal{S}|$ for its cardinality and $\mathbf{1}_{\mathcal{S}}$ for its indicator function. Given a family of vectors $(x_i)_{i\in \mathcal{S}}$ in a vector space~$V$, we write $\Span\left((x_i)_{i\in \mathcal{S}}\right)$ for the subspace of~$V$ that it spans. We write $V \cong V'$ if the vector spaces~$V$ and~$V'$ are isomorphic. We let $\mathbb{F}_{q}$ denote the finite field with $q$ elements.

\subsection{Group actions}\label{subsec:groupactions}

The theory of group actions allows us to study symmetries and structural properties of sets. Let $G$ be a finite group, non-necessarily commutative, and $X$ be a finite set. In what follows, we will use lowercase letters to denote elements of $G$, {\it e.g.} $g \in G$, and bold lowercase letters to denote elements of $X$, {\it e.g.} $\vec{x} \in X$. 
We say that $G$ {\it acts on} $X$, denoted by $G\acts X$, when there exists a map, called an {\it action}, defined by, 
\[
\begin{array}{lcl}
    G\times X&\longrightarrow & X\\
    (g,\xv)& \longmapsto & g\cdot \xv
\end{array}
\]
satisfying $e\cdot \xv = \xv$ (where $e$ denotes the identity element of $G$) and $g\cdot(h\cdot\xv) = (gh)\cdot \xv$ for all~$g,h\in G$ and $\xv\in X$. The existence of the action reveals that $X$ carries 
structure from the group $G$. We say that $X$ is {\it a (homogeneous) $G$--space} if for any $\xv,\yv\in X$, there exists $g\in G$ such that $\yv = g\cdot \xv$. When $X$ 
is a $G$--space, its structure appears directly as it can be defined as
\[
X = G\cdot \xv_0 \eqdef \Set{g\cdot \xv_0}{g\in G}
\]
for any $\xv_0\in X$. However, $X$ cannot necessarily be put into a one-to-one correspondence with $G$ since there may exist non-identity elements \(h\in G\) such that $h\cdot \xv_0=\xv_0$.
The set $H$ of $h\in G$ such that $h\cdot \xv_0 = \xv_0$ is called {\it the stabilizer of} $\xv_0$, {\it i.e.,} 
\begin{equation}\label{eq:stab}
    \stab \eqdef \left\{h\in G\colon\; h\cdot \xv_0 = \xv_0 \right\} .
\end{equation} 
Since we will usually fix $\xv_0$, we will omit the dependence of $H$ on $\vec{x}_0$ from our notation. 
Notice now that there is a one-to-one correspondence between $X$ and the left $\stab$--cosets of~$G$ defined by 
\[
\varphi:g\cdot \xv_0 \in X\longmapsto g\stab\eqdef \Set{gh}{h\in \stab}.
\]
We let $G/\stab$ denote the set of {\it left $\stab$--cosets}. The group $G$ also acts naturally on $G/\stab$ via
$g\cdot g'\stab = gg'\stab$. The bijection $\varphi$ then respects the structure of the group action on $X$ since~$\varphi(g\cdot \xv) = g\cdot \varphi(\xv)$ for all $\xv\in X$ and $g\in G$.
\medskip

{\bf \noindent Examples of group actions.}
\begin{enumerate}[label=\thesubsection--(\arabic*), ref=\thesubsection--(\arabic*)]\setlength{\itemsep}{5pt}
    \item\label{ex:gatrans} The Hamming cube $G = \F_2^n$ acts naturally on itself $X = \F_2^n$ via translations $\xv\cdot \yv = \xv+\yv$.

    \item\label{ex:212} The hyperoctahedral group $G = \F_2^n\rtimes \mathfrak{S}_n$ acts on the Hamming cube $X = \F_2^n$ via $(\yv,\pi)\cdot \xv = \pi(\xv)+\yv$.

    \item The symmetric group $G = \mathfrak{S}_n$ acts on the set $X$ of vectors in $\F_2^n$ with Hamming weight~$w$, {\it i.e.,} binary vectors with $w$ non-zero coordinates, via 
    $\pi \cdot \xv = (x_{\pi^{-1}(1)},\dots,x_{\pi^{-1}(n)})$.

    \item\label{ex:qjohnsonsch} The general linear group of degree $n$  over $\mathbb{F}_{q}$, {\it i.e.,} $G = \GL_n(\F_q)$ acts on the set $X$ of $k$--dimensional vector spaces in $\F_q^n$ via  
    $A\cdot \mathcal{C} = \{Av\colon \; v\in \mathcal{C} \}$.

    \item\label{eq:SLn} The special linear group $G=\mathbf{SL}_n(\mathbb{R})$
    (the first infinite group in these examples whereas we will consider only finite groups unless otherwise stated) acts transitively on the set $X$
    of full-rank lattices in $\mathbb{R}^n$ of fixed covolume $c>0$ via
    $A\cdot\mathcal{L}=\{Av\colon\; v\in\mathcal{L}\}$.

    \item\label{ex:216} The general linear group $G=\mathbf{GL}_n(\mathbb R)$ acts
    transitively on the set $X=\mathbf{Sym}_n^{++}(\mathbb R)$ of
    real symmetric positive definite matrices of size $n$ via
    $A\cdot Q=AQA^\top$. Notice that, given a lattice
    $\mathcal L=B\mathbb Z^n$ as in Example~\ref{eq:SLn}, its basis $B$
    defines a positive definite quadratic form of Gram matrix
    $Q=B^\top B\in X$. Changing the basis $B$ into $BU$ for some
    $U\in\mathrm{GL}_n(\mathbb Z)$ amounts to replacing $Q$ by
    $U^\top Q U=U^\top\cdot Q$.

    \item\label{ex:217} Let $q$ be a prime power and let $X=\mathcal Q_{n,m}$ be
    the vector space of $m$-tuples of quadratic forms in $n$ variables
    over $\mathbb F_q$. The group
    $G=\mathcal Q_{n,m}\rtimes\left(\mathbf{GL}_n(\mathbb F_q)
    \times\mathbf{GL}_m(\mathbb F_q)\right)$ acts transitively on $X$ via
    $(\mathbf P,S,T)\cdot\mathbf F=\mathbf P+T\circ\mathbf F\circ S^{-1}$.
    
    \item\label{ex:218} Let $N=\binom{n+1}{2}$. By fixing an ordering of the monomials
    $x_ix_j$ with $1\leq i\leq j\leq n$, we may identify $\mathcal Q_{n,m}$
    with the space $X=\mathbb F_q^{m\times N}$ of coefficient matrices.
    The group $G=\mathbb F_q^{m\times N}\rtimes
    \left(\mathbf{GL}_N(\mathbb F_q)\times\mathbf{GL}_m(\mathbb F_q)\right)$
    acts transitively on $X$ via $(P,A,T)\cdot M=P+TMA^{-1}$.
\end{enumerate}
\medskip

{\bf \noindent Decoding from the perspective of group actions.}  Example~\eqref{ex:gatrans} turns out to be central in coding theory. A {\it (linear) code $\CC$} is defined as a subspace of $\F_2^n$. One of the fundamental problems in 
coding theory is the {\it decoding problem}: given a vector $\yv = \cv + \ev$ with $\cv\in\CC$, it asks to return $\ev$. From the perspective of group actions, the linear code $\CC$ 
is invariant under translations by its own elements, that is~$\cv\cdot \cv' \in \CC$ for all $\cv,\cv'\in\CC$. Therefore, the code contains a symmetric structure with respect to 
the translation action and recovering $\vec{e}$ amounts to determining how~$\vec{y}$ breaks this symmetry.
\medskip

In what follows, we will mostly work with the following generalization of linear codes for different group actions. These are called orbit codes.

\begin{definition}[Orbit code]\label{def:orbitcodes} An orbit code for the action $G\acts X$ is a set of the form $\mathcal{O} = K\cdot \xv_0$ where $K$ is a subgroup of $G$.
\end{definition}

{\bf \noindent Examples of orbit codes.}
\begin{enumerate}[label=\thesubsection--(\arabic*), ref=\thesubsection--(\arabic*)]\setlength{\itemsep}{5pt}
    \item[2.1--(9)\phantom{0}] Consider $\F_2^n\acts \F_2^n$ and set $\xv_0 = \mathbf{0}$. Orbit codes are then precisely linear codes.

    \item[2.1--(10)] Let $\GL_n(\F_2)$ act on the set of $k$--dimensional codes in $\F_{2}^{n}$ and let~$\vec{x}_0 = \mathcal{C}_0$ be any $k$--dimensional code. We identify $\mathfrak{S}_n$ with the subgroup of
    permutation matrices in~$\GL_n(\F_2)$. Then
    $\mathfrak{S}_n \cdot \mathcal{C}_0$ is an orbit code. It consists of all
    linear codes obtained from~$\mathcal{C}_0$ by an isometry of the Hamming cube. 
\end{enumerate}

\subsection{Representations and Fourier transform}
We will study functions $f\colon X\to\C$. They form a Hilbert space
of dimension $|X|$, which we write as
\begin{equation}\label{eq:CX}
\C[X] \eqdef \Set{\sum_{\xv\in X} f(\xv)\ket{\xv}}{f\colon X\to\C}
\end{equation} 
where the vectors $\ket{\xv}$, indexed by the elements of $X$, form an orthonormal basis of $\C[X]$. In what follows, we let $\| \cdot \|$ denote the associated Hilbert norm.
For each~$\vec{x}\in X$, we define $\bra{\vec{x}}$ as the linear
projection operator onto $\ket{\vec{x}}$. In particular, the scalar product
of two basis vectors $\ket{\vec{x}}$, $\ket{\vec{y}}$ is written
$\braket{\vec{x}}{\vec{y}}= \delta_{\vec{x},\vec{y}}$,
where $\delta$ is the Kronecker delta, and it extends by linearity. 
Using this notation we can also write the rank-one operator $\ketbra{\vec{x}}{\vec{y}}$ which sends $\ket{\vec{y}}$ to $\ket{\vec{x}}$ and every vector orthogonal to $\ket{\vec{y}}$ to zero.

In what follows we will make extensive use of the permutation action on $\C[X]$ induced by the action 
$G\acts X$. For each $g \in G$, we define $L_X(g)$ on the basis vectors by
\begin{equation}\label{eq:LX}
L_{X}(g) \ket{\xv} \eqdef \ket{g\cdot \xv}.
\end{equation} 
Notice that each $L_{X}(g)$ is unitary and therefore is diagonalisable. However, when studying these (translation) operators
it is often convenient to define a basis in which they are simultaneously diagonal. When $G$ is commutative, the operators $L_X(g)$ commute pairwise, and such a basis exists. It is commonly called {\it the Fourier basis}. However, when $G$ is non-commutative, the operators
$L_X(g)$ need no longer be simultaneously diagonalizable.
Fortunately, there always exists an orthonormal basis
in which these operators are simultaneously block-diagonal.
The theory underlying this decomposition is called
{\it representation theory}.

\begin{definition} A representation of $G$ is a pair $(\rho,V)$ where $V$ is a finite--dimensional  complex vector space and~$\rho$ is a group homomorphism from $G$ to $\GL(V)$. The dimension of the representation~$(\rho,V)$ is~$d_\rho \eqdef \dim V$.
\end{definition}

Two representations $(\rho,V)$ and $(\rho',V')$ are said \emph{isomorphic}, written $\rho \cong \rho'$,
if there is a linear isomorphism $T:V\rightarrow V'$ such that
$T\rho(g)T^{-1}=\rho'(g)$ for all $g\in G$. In other words, two isomorphic
representations differ in matrix terms by a single change of basis, the same for
every~$g\in G$.  
It turns out that any representation is isomorphic to a unitary
representation, {\it i.e.,} one for which~$\rho(g)^{-1}=\rho(g)^\dagger$ for all~$g\in G$ with respect to a suitable inner product on $V$.

A change of basis can also put all the matrices $\rho(g)$, for $g\in G$, in 
block diagonal form with the {\it same} fixed block structure. Each diagonal block then defines a representation. The direct sum provides a way of combining these blocks into a single representation.
Given two representations~$\rho: G \rightarrow \mathbf{GL}(V)$ and $\rho': G \rightarrow \mathbf{GL}(V')$, we define their {\it direct sum} to be the representation~$(\rho\oplus\rho',V\oplus V')$ given by,
$$
\rho \oplus \rho': g \in G \longmapsto \begin{pmatrix}
	\rho(g) & 0 \\
	0 & \rho'(g)
\end{pmatrix} \in \GL(V \oplus V') \ . 
$$
Here $V \oplus V'$ is the complex vector space $\left\{ (v,v') \in V \times V'  \right\}$ which has dimension $d_{\rho \oplus \rho'} = d_{\rho} + d_{\rho'}$. In particular, in what follows, we let $\left( m\rho \eqdef \underbrace{\rho \oplus \cdots \oplus \rho}_{m \mbox{\tiny \; times}}, \; mV \eqdef \underbrace{V \oplus \cdots \oplus V}_{m \mbox{\tiny \; times}}\right)$ denote the direct sum of $m$ copies of a single representation $(\rho,V)$.

Irreducible representations are the building blocks of representations of finite groups. Their matrices cannot be split
into smaller pieces, {\it i.e.,} diagonal blocks, by a common change of basis that works for every $g\in G$.

\begin{definition}[Irreducible representation]
A representation $(\rho,V)$ of $G$ is irreducible if $V\neq \{\vec{0}\}$ and the only subspaces of $V$ invariant under every $\rho(g)$ are $\{\vec{0}\}$ and $V$. We let $\widehat{G}$ denote the set of isomorphism classes of irreducible representations of $G$.
\end{definition}

In what follows, we label each class in $\widehat{G}$ with an index set $\Lambda$ and we fix for each $\lambda\in \Lambda$
a unitary representative $(\rho_\lambda,V_\lambda)$ and use $\lambda$ to denote the class and and $\rho_\lambda$ its chosen representative.

By Maschke's theorem, we know that every 
representation
of $G$ is a direct sum of irreducible representations. In particular, 
we can write
\begin{equation}
	L_X \cong \bigoplus_{\lambda\in\widehat{G}}m_\lambda^X \rho_\lambda
\end{equation}
where the integer $m_\lambda^X$ is called the \emph{multiplicity} of $\lambda$ in $L_X$. 

It turns out that a single representation contains every
irreducible representation of $G$, which is particularly convenient when we want to study them. It comes from the so-called {\it left regular representation}, {\it i.e.,} letting $G$ act on itself by left multiplication.

\begin{fact}{\cite[\S 11.1]{C22}}  Consider $G\acts G$ with $h\cdot g = hg$. Let $\C[G]$ be the space of complex-valued functions on~$G$ with orthonormal basis $(\ket{g})_{g\in G}$. Define $L_G(h)$ on this basis by,
	$$
	L_G(h)\ket{g}\eqdef\ket{hg}.
	$$
	The representation $(L_G,\C[G])$ is called the \emph{left regular
		representation} of $G$. We have,
\begin{equation}
        \label{eq:fourierdecomposition}
            L_G \cong \bigoplus_{\lambda\in \widehat{G}}d_{\lambda}\rho_\lambda\quad \mbox{and} \quad \C[G] \cong \bigoplus_{\lambda\in\widehat{G}}d_\lambda V_\lambda \ .
    \end{equation}
\end{fact}

The choice of representations $\rho_\lambda\in \widehat{G}$ will depend on their purpose. A set of representations can be 
easy to interpret analytically but rather difficult computationally (as we will do via quantum computing). We fix the choice of representations $\rho_\lambda$ such that 
all $V_\lambda$ are subspaces of $\C[G]$. With this choice, each representation $\rho_\lambda$ is simply the restriction of $L_G$ to $V_\lambda$, we have, 
$$
\forall \ket{f^\lambda}\in V_\lambda,\; \forall g\in G,\quad \rho_\lambda(g)\ket{f^\lambda} = L_G(g)\ket{f^\lambda}.
$$

\medskip 
{\bf \noindent Fourier theory.}
Fourier analysis on a finite group $G$ is based on its irreducible
representations.
\begin{definition}[Fourier transform]\label{de:FT} Let $f\colon G\to \C$. Its Fourier transform is defined by, 
    $$
    \forall \rho_{\lambda} \in \widehat{G},\quad \widehat{f}(\rho_\lambda)\eqdef \sum_{g\in G}f(g)\rho_\lambda(g) \ .
    $$
\end{definition}

In this work we will be particularly interested in Fourier transforms of elements in $\C[X]$, {\it i.e.,} functions $f : X \rightarrow \mathbb{C}$ where $X$ is a $G$--space as discussed in \S\ref{subsec:groupactions}. To this end, we formally identify~$\C[X]$ as a sub-space of $\C[G]$. This can be done as follows. First, fix $\vec{x}_0\in X$ and let $H$ be its stabilizer (see Equation~\eqref{eq:stab}). Recall that we identified $G/H$ with $X$ by sending $gH$ to $g\cdot\xv_0$. For each $\vec{x}\in X$, choose a representative, {\it i.e.,} choose $g_\xv\in G$ such that
$g_\xv\cdot\xv_0=\xv$. We define a linear map
$\psi:\C[X]\to\C[G]$ on the basis from Equation~\eqref{eq:CX} by
\begin{equation}\label{eq:identifCX} 
\psi: \ket{\vec{x}} \longmapsto
\ket{g_{\vec{x}}H} \eqdef \frac{1}{\sqrt{|\stab|}}\sum_{h\in H}\ket{g_{\vec{x}} h} .
\end{equation} 
The right-hand sum depends only on the coset $g_{\vec{x}} H$. Distinct cosets are
disjoint, so the images of the basis vectors are orthonormal and we can identify $\ket{\vec{x}}$ with its image under $\psi$.

Now, $\C[X]$ is not just any sub-space of $\C[G]$: it is the space invariant under right multiplication by the elements of $H$. More precisely, we first define the right regular action $R_G$ on $\C[G]$ by, 
\begin{equation}\label{eq:RG}
R_G(h)\ket{g} \eqdef \ket{gh^{-1}}.
\end{equation}
Then, by definition of the stabilizer $\stab$, the vector $\ket{\xv}$ is stabilized by $R_G(h)$ for all $h\in H$, thus
\begin{equation}
    \C[X] = \Set{\ket{f}\in\C[G]}{\forall h\in \stab,\; R_G(h)\ket{f} = \ket{f}}.
\end{equation}
In what follows, given a function $f\colon X\to\mathbb{C}$,
we slightly abuse notation and write $\widehat{f}$ for
the Fourier transform of its image under the isometric
embedding $\psi$ defined in Equation~\eqref{eq:identifCX}. 
\begin{lemma}\label{lemma:Vpi} Let $f\colon X\to \C$. Then, 
    $$
    \forall \lambda\in\widehat{G},\quad \widehat{f}(\rho_\lambda) = \sqrt{|\stab|}\sum_{\vec{x}\in X}f(\xv)\rho_\lambda(g_\xv)\Pi_\lambda^{\stab}
    $$
    where $g_\xv$ is an arbitrary element of $G$ such that $g_\xv\cdot \xv_0 = \xv$ and
    \begin{equation}\label{eq:projH} 
    \Pi_\lambda^{\stab} \eqdef \frac{1}{|\stab|}\sum_{h\in \stab}\rho_\lambda(h)
    \end{equation} 
  	is the orthogonal projector onto the space 
  	\begin{equation}\label{eq:VrhoStab} 
  		V_\lambda^{\stab} \eqdef \left\{\ket{f^{\lambda}}\in V_\lambda\colon \; \forall h\in \stab,\; \rho_\lambda(h)\ket{f^{\lambda}} = \ket{f^{\lambda}}\right\}.
  	\end{equation} 
\end{lemma}

\subsection{Quantum computing}

To describe {\it quantum computations} on $\C[G]$, we encode elements of~$G$ as distinct bit strings of a fixed length (recall that $G$ is supposed to be a finite group). This lets us view norm one vectors in $\C[G]$ as states of a qubit register. In the {\it quantum gate model}, we measure the cost of implementing a unitary by the number of one- and two-qubit gates required to implement it.

When the register encodes a state in $\C[G]$, its amplitudes in the group basis define a function~$f\colon G\to\C$. The Fourier transform from Definition~\ref{de:FT} gives the decomposition of $f$, viewed as an element
of $\C[G]$, in the Fourier basis associated with the irreducible representations of $G$. 
With the appropriate normalization, this change of basis gives a unitary operator called the Quantum Fourier Transform (\textsf{QFT}), a central operation in quantum computing.

\begin{definition}[Quantum Fourier Transform]\label{def:QFT} 
	Let $\{(\sigma_\lambda,\C^{d_\lambda})\}_\lambda$ be a complete set of inequivalent unitary irreducible representations of $\widehat{G}$. The Quantum Fourier Transform is the
	unitary map
\begin{equation}\label{eq:QFT}
		\begin{array}{lccl}
		\mathcal{F}_G\colon &\C[G]&\longrightarrow&
	\bigoplus_{\lambda\in\widehat{G}}
	\bigl(\C^{d_\lambda}\otimes\C^{d_\lambda}\bigr) \\[1em]
	&\ket{g}
	&\longmapsto& \sum_{\lambda\in\widehat{G}}\sqrt{\frac{d_\lambda}{|G|}}
	\sum_{i,j=1}^{d_\lambda}\sigma_\lambda(g)_{i,j}\ket{\lambda,i,j}
	\end{array} 
	\end{equation} 
	where $\ket{\lambda,i,j}$ has component $\ket{i}\otimes\ket{j}$
	in the block indexed by $\lambda$ and zero in all other blocks.
\end{definition}

\begin{remark}
	For each $\lambda \in \widehat{G}$, let us stress that we reserve the notation $\sigma_\lambda$ for the chosen irreducible representative of the class $\lambda$, realized on $V_\lambda = \C^{d_{{\lambda}}}$.
\end{remark}

The operator $\QFT_G$ is the appropriate unitary to switch elements of $\C[G]$ into the Fourier decomposition in Equation~\eqref{eq:fourierdecomposition}.
\begin{fact}[{\cite[\S 11.2]{C22}}]\label{fact:diagonalizationrightleftoperator} 
	Let $g\in G$. We have
	\begin{equation}	\label{eq:QFT-regular-representations}
		\begin{aligned}
			\mathcal{F}_G L_G(g)\mathcal{F}_G^\dagger
			&=
			\sum_{\lambda\in\widehat{G}}
			\ket{\lambda}\bra{\lambda}
			\otimes\sigma_\lambda(g)
			\otimes I_{d_\lambda},
			\\
			\mathcal{F}_G R_G(g)\mathcal{F}_G^\dagger
			&=
			\sum_{\lambda\in\widehat{G}}
			\ket{\lambda}\bra{\lambda}
			\otimes I_{d_\lambda}
			\otimes\overline{\sigma_\lambda(g)},
		\end{aligned}
	\end{equation}
	where $\overline{\sigma_\lambda(g)}$ denotes
	the entrywise complex conjugate of
	$\sigma_\lambda(g)$.
\end{fact}

Notice that the amplitude of $\ket{\lambda,i,j}$ in the state $\mathcal{F}_G\ket{g}$ is $\sqrt{d_\lambda/|G|}\,\sigma_{\lambda}(g)_{i,j}$ (see Equation~\eqref{eq:QFT}). For the same input $\ket{g}$ and the same label $\lambda$, a change of basis in $\C^{d_\lambda}$ conjugates $\sigma_\lambda(g)$ and can therefore change the amplitudes indexed by $i$ and $j$.
If $G$ is commutative, every $V_\lambda$ is one-dimensional, thus $\sigma_\lambda(g)$ is a basis-independent scalar and there is no ``basis ambiguity''. On the other hand, an implementation of the \textsf{QFT} over a non-commutative group has to specify the orthonormal basis chosen for each $V_\lambda$, since these choices determine the output amplitudes. For instance, the polynomial-size circuit for the \textsf{QFT} over $\mathfrak{S}_n$, {\it i.e.,} $\QFT_{\mathfrak{S}_n}$, described in~\cite[\S 4.1]{MRR04} uses the so-called Young's orthogonal bases, which are adapted to the sub-group chain
$\mathfrak{S}_1\subset\cdots\subset\mathfrak{S}_n$. A basis for which $\QFT_G$ can be efficiently implemented should be considered by default 
as we are also looking for quantum algorithms. Efficiency aside, some bases are better suited to interpretation, while others are more convenient for theoretical calculations.

Considering 
another basis of $\mathbb{C}^{d_{\lambda}}$, 
or choosing unitarily equivalent realizations of the irreducible representations only changes the state~$\QFT_G\ket{g}$ by a unitary.

\begin{fact} \label{fact:basischangeQFT}
	For each $\lambda\in\widehat{G}$, let
	$\ket{v_1^\lambda},\ldots,\ket{v_{d_\lambda}^\lambda}$
	be an orthonormal basis of $V_\lambda$.
	Define the operator~$\mathcal{F}'_G$ as follows,
	\[
	\mathcal{F}'_G\ket{g}
	=
	\sum_{\lambda\in\widehat{G}}
	\sqrt{\frac{d_\lambda}{|G|}}
	\sum_{i,j=1}^{d_\lambda}
	\rho_\lambda(g)_{i,j}
	\ket{\lambda,v_i^\lambda,v_j^\lambda} \quad \mbox{where }\; \rho_\lambda(g)_{i,j}
	=
	\bra{v_i^\lambda}
	\rho_\lambda(g)
	\ket{v_j^\lambda}. 
	\]
For each $\lambda\in\widehat{G}$, let
	$U_\lambda\colon\mathbb{C}^{d_\lambda}\to V_\lambda$
	be a unitary map satisfying,
	\[
	\forall g\in G,\;
	U_\lambda\sigma_\lambda(g)
	=
	\rho_\lambda(g)U_\lambda \ .
	\]
	Then,
	\[
	\left(
	\sum_{\lambda\in\widehat{G}}
	\ket{\lambda}\bra{\lambda}
	\otimes U_\lambda
	\otimes\overline{U_\lambda}
	\right)
	\mathcal{F}_G
	=
	\mathcal{F}'_G,
	\]
	where $\overline{U_\lambda}$ denotes entrywise
	complex conjugation with respect to the canonical
	basis of $\mathbb{C}^{d_\lambda}$ and the chosen
	orthonormal basis of $V_\lambda$.
\end{fact}

Fact~\ref{fact:basischangeQFT} shows that changing the realizations of the
irreducible representations and their orthonormal
bases preserves the squared norm of each
$\lambda$-block. In particular, for any input
state, the probability of observing a given
label $\lambda$ is independent of these choices,
although the probabilities of observing individual
outcomes $(\lambda,i,j)$ may depend on them.

This observation naturally leads to the distinction
between the so-called \emph{weak Fourier sampling}
and \emph{strong Fourier sampling}
\cite[Ch. $12$]{C22}.

\begin{definition}[Weak and strong dual sampling]\label{def:sampling}
	Let $\ket{\psi}\in\mathbb{C}[G]$ be a quantum state. For a fixed choice of orthonormal bases of the
	irreducible representation spaces, write,
	\[
	\mathcal{F}_G\ket{\psi}
	=
	\sum_{\lambda\in\widehat{G}}
	\sum_{i,j=1}^{d_\lambda}
	\alpha_{\lambda,i,j}\ket{\lambda,i,j}.
	\]
\begin{itemize}\setlength{\itemsep}{5pt}
		\item \emph{Weak dual sampling} consists in
		measuring only the first register in the basis
		$(\ket{\lambda})_{\lambda\in\widehat{G}}$.
		More formally, it corresponds to the projective
		measurement associated with the family of
		orthogonal projectors,
		\[
		\forall\lambda\in\widehat{G},\;
		P_\lambda
		\eqdef
		\sum_{i,j=1}^{d_\lambda}
		\ket{\lambda,i,j}\bra{\lambda,i,j}
		=
		\ket{\lambda}\bra{\lambda}
		\otimes I_{d_\lambda}\otimes I_{d_\lambda}\ .
		\]
		In particular, we have
		$\operatorname{rank}(P_\lambda)=d_\lambda^2$.
		The probability of observing $\lambda$ is given by,
		\[
		\mathbb{P}\left( \lambda \right) 
		=
		\bigl\|P_\lambda\mathcal{F}_G\ket{\psi}\bigr\|^2
		=
		\sum_{i,j=1}^{d_\lambda}
		|\alpha_{\lambda,i,j}|^2\ .
		\]
		
		\item \emph{Strong dual sampling} consists in
		measuring all three registers in the basis
		$(\ket{\lambda,i,j})_{\lambda,i,j}$.
		More formally, it corresponds to the projective
		measurement associated with the family of
		orthogonal projectors,
		\[
		\forall\lambda\in\widehat{G},\;
		\forall i,j\in[1,d_\lambda],\;\;
		P_{\lambda,i,j}
		\eqdef
		\ket{\lambda,i,j}\bra{\lambda,i,j}.
		\]
		In particular, we have
		$\operatorname{rank}(P_{\lambda,i,j})=1$.
		The probability of observing $(\lambda,i,j)$
		is given by,
		\[
		\mathbb{P}\left( \lambda,i,j \right)
		=
		\bigl\|P_{\lambda,i,j}
		\mathcal{F}_G\ket{\psi}\bigr\|^2
		=
		|\alpha_{\lambda,i,j}|^2.
		\]
		
	\end{itemize}
\end{definition}

\begin{remark}
	Notice that weak dual sampling is a
	coarse-graining of strong dual sampling since
	\[
	\forall\lambda\in\widehat{G},\;
	P_\lambda
	=
	\sum_{i,j=1}^{d_\lambda}P_{\lambda,i,j}\ .
	\]
	In particular, the probability distribution
	obtained by weak dual sampling is the marginal
	distribution of the first register obtained by
	strong dual sampling, i.e.,
	\[
	\mathbb{P}\left( \lambda \right)
	=
	\sum_{i,j=1}^{d_\lambda}\mathbb{P}\left(\lambda,i,j\right)  \ .
	\]
	Furthermore, by Fact~\ref{fact:basischangeQFT}, the distribution obtained
	by weak dual sampling is independent of the
	choice of orthonormal bases of the irreducible
	representation spaces, whereas the distribution
	obtained by strong dual sampling may depend
	on this choice.
	
	From a computational point of view, weak dual
	sampling {\it can be}\footnote{We stress that
		this only provides an upper bound on the complexity
		of weak dual sampling. Indeed, one could
		conceivably sample the representation label
		$\lambda$ more efficiently than by implementing
		the full quantum Fourier transform.} performed in the time required
	to implement $\mathcal{F}_G$, up to the cost of
	the final measurement. The same holds for strong
	dual sampling in the bases determined by the
	chosen implementation of $\mathcal{F}_G$.
	However, performing strong dual sampling in
	arbitrary prescribed bases may require an
	additional change of basis, whose computational
	cost has to be taken into account.
	
	Finally, when $G$ is commutative, both measurement
	procedures coincide since $d_\lambda=1$ for every~$\lambda\in\widehat{G}$.
\end{remark}

 \section{Fourier analysis of radial functions via Gelfand pairs}\label{sec:FAGelfand}

Fourier analysis on non-commutative group is much more difficult to interpret compared to the commutative case. 
Some irreducible representations are not reduced 
to scalar and therefore act as matrices on vector spaces of dimension strictly greater than one. From a practical point of view, there is 
no proper canonical Fourier basis. It comes with additional degrees of freedom but also with the burden of finding an appropriate basis 
in which we can identify the structures appearing in the vector spaces $V_\rho$.

In representation theory, there exists a commonly used class of functions 
which are known to have a simpler Fourier analysis on $G$ under mild conditions, these are called the {\it radial functions}. In our different instantiations of our quantum algorithm, we will restrict ourselves to
radial functions so that we can use their ``simpler'' Fourier description
to interpret the algorithm's outputs.

\begin{definition}[Radial function]\label{def:radial} Let $G$ be a group acting on a set $X$ and let $H$ be the stabilizer of some~$\vec{x}_0 \in X$. A function $f\colon X\to \C$ is said to be radial if 
	$$
	\forall h \in \stab,\; \forall\vec{x} \in X, \;\; f(h\cdot \xv) = f(\xv) \ . 
	$$
	Equivalently, $f$ is radial if
	$$
	\forall h \in \stab, \;\; L_X(h)\ket{f} = \ket{f} \quad \mbox{where } \; \ket{f} \eqdef \sum_{\vec{x} \in X} f(\vec{x})\ket{\vec{x}} . 
	$$
\end{definition}

{\bf \noindent On the choice of a homogeneous space structure.}
Notice that a radial function is nothing but a function which is
constant on each $\stab$-orbit. In particular, for a fixed set $X$
and a fixed~$\vec{x}_0\in X$, different group actions $G \acts X$ may give rise
to different notions of radiality. Interestingly, in practice, it
is often the notion of radiality we wish to capture that guides
our choice of a homogeneous space structure on $X$.

For instance, suppose that we would like the radial functions to
be precisely those which depend solely on some quantity
$s(\vec{x})$, where $s\colon X\to I$. This amounts to finding a
group $G$ acting transitively on $X$ such that,
\[
s(\vec{x})=s(\vec{y})
\;\Longleftrightarrow\;
\exists h\in\stab,\; \vec{y}=h\cdot\vec{x}\ .
\]
This is illustrated by the first two examples below, where we
consider $X=\F_2^n$ and wish to recover the usual notion of
radiality on the Hamming cube.

\medskip 

{\bf \noindent Examples of radial functions.}
\begin{enumerate}[label=\thesection--(\arabic*), ref=\thesection--(\arabic*)]\setlength{\itemsep}{5pt}
\item\label{ex:rad1} Let $G=\F_2^n$ act on itself $X=\F_2^n$ via translations
and take $\vec{x}_0=\vec{0}$. Suppose that we wish to recover
the usual notion of radiality on the Hamming cube, {\it i.e.,} taking
$s(\vec{x})$ to be the Hamming weight of $\vec{x}$. However,
the stabilizer of $\vec{x}_0$ is trivial, so every function
$f\colon X\to\C$ is radial for this action. In particular, two
distinct words of the same Hamming weight lie in distinct
$\stab$-orbits. This motivates the introduction of another
homogeneous space structure on $X$, as is done in the next example.

\item\label{ex:rad2} Let $G=\F_2^n\rtimes\mathfrak S_n$ and take
$\vec{x}_0=\vec{0}$. Then $\stab=\{\vec{0}\}\times\mathfrak S_n$.
Thus, since $\mathfrak S_n$ acts transitively on words of any
given Hamming weight, we have
\[
s(\vec{x})=s(\vec{y})
\;\Longleftrightarrow\;
\exists \pi\in\mathfrak S_n,\;
\vec{y}=\pi(\vec{x})\ .
\]
Consequently, the radial functions are exactly those that depend
only on the Hamming weight of their input, as desired.

\item Let $G=\mathfrak S_n$ act on the words of Hamming weight
$w$, and take $\vec{x}_0$ to be the word whose first $w$
coordinates are non-zero. Then
$\stab=\mathfrak S_w\times\mathfrak S_{n-w}$ acts by permuting
the first $w$ and the last $n-w$ coordinates separately.
Its orbits are determined by the number of non-zero coordinates
among the first $w$. Thus the radial functions are exactly those
that depend only on the Hamming distance from $\vec{x}_0$.

\item Let $G=\mathbf{GL}_n(\F_q)$ act on the $k$-dimensional
subspaces of $\F_q^n$ and take $\mathcal C_0$ to be any
$k$-dimensional linear code. Then, in a basis adapted to
$\mathcal C_0$, its stabilizer $\stab$ consists of block upper
triangular matrices with diagonal blocks of sizes $k$ and $n-k$.
Its orbits are determined by
$\dim(\mathcal C\cap\mathcal C_0)$. Thus the radial functions
are exactly those that depend only on this intersection dimension.

\item The definition of radiality in terms of $\stab$-invariance
also applies to infinite groups. A natural example is
$G=\mathbf{SL}_n(\mathbb R)$, acting by $A\cdot\Lambda=A\Lambda$
on the full-rank lattices in $\mathbb R^n$ with covolume $c>0$.
Take $\Lambda_0=c^{1/n}\mathbb Z^n$. Its stabilizer is
$\stab=\mathbf{SL}_n(\mathbb Z)$, since these are exactly the
matrices in $G$ that preserve $\Lambda_0$. Two lattices
$A\Lambda_0$ and $B\Lambda_0$ lie in the same $\stab$-orbit
if and only if $B^{-1}UA$ has integer entries for some
$U\in\stab$. For instance,~$\Lambda\mapsto\dim\mathbf{Span}_{\mathbb R}
(\Lambda\cap\Lambda_0)$ is radial, since
$U(\Lambda\cap\Lambda_0)=U\Lambda\cap\Lambda_0$
for every $U\in\stab$. Another example of a radial function is
$\Lambda\mapsto 1/[\Lambda_0:\Lambda\cap\Lambda_0]$, where the
index $[\Lambda_0:\Lambda\cap\Lambda_0]$ is the number of cosets
of $\Lambda\cap\Lambda_0$ in $\Lambda_0$, with $1/\infty=0$.

\item Let $G=\mathbf{GL}_n(\mathbb R)$ act on
$X=\mathbf{Sym}_n^{++}(\mathbb R)$ via $A\cdot Q=AQA^\top$
and take $\vec{x}_0=\vec{Id}_n$. Then~$\stab=\mathbf{O}_n(\mathbb R)$.
By the spectral theorem, two real symmetric matrices lie in
the same~$\stab$-orbit if and only if they have the same
eigenvalues, counted with multiplicity. Thus the radial functions
are exactly those that depend only on the spectrum of their input.

More generally, taking $\vec{x}_0=Q_0\in X$, we have
$\stab=Q_0^{1/2}\mathbf O_n(\mathbb R)Q_0^{-1/2}$.
Consequently, the radial functions are exactly those that depend
only on the spectrum of $Q_0^{-1/2}QQ_0^{-1/2}$.

\item\label{ex:37} Let $G=\mathcal Q_{n,m}\rtimes
(\mathbf{GL}_n(\F_q)\times\mathbf{GL}_m(\F_q))$ act on
$X=\mathcal Q_{n,m}$ as in Example~\ref{ex:217} and take~$\vec{x}_0=\mathbf F_0$. Then,
$
\stab=\left\{
(\mathbf F_0-T\circ\mathbf F_0\circ S^{-1},S,T)\colon (S,T)\in\mathbf{GL}_n(\F_q)\times\mathbf{GL}_m(\F_q)
\right\}$.
In particular, two elements $\mathbf F,\mathbf F'\in X$ lie in
the same $\stab$-orbit if and only if
\[
\mathbf F'-\mathbf F_0
=T\circ(\mathbf F-\mathbf F_0)\circ S^{-1}
\]
for some $(S,T)\in\mathbf{GL}_n(\F_q)\times\mathbf{GL}_m(\F_q)$.
Thus the radial functions are exactly those that depend only on
the isomorphism class of $\mathbf F-\mathbf F_0$.
For instance, the number of common zeros of the quadratic forms
of $\mathbf F-\mathbf F_0$ is radial.

\item\label{ex:38} As in Example~\ref{ex:218}, let $N=\binom{n+1}{2}$ and
identify $\mathcal Q_{n,m}$ with $X=\F_q^{m\times N}$.
Consider~$G=\F_q^{m\times N}\rtimes
(\mathbf{GL}_N(\F_q)\times\mathbf{GL}_m(\F_q))$
where $\vec{x}_0=M_0$ is the coefficient matrix of the system~$\mathbf F_0$ considered in Example~\ref{ex:37}. Two matrices $M,M'\in X$ lie in
the same $\stab$-orbit if and only if
\[
M'-M_0=T(M-M_0)A^{-1}
\]
for some $(A,T)\in\mathbf{GL}_N(\F_q)\times\mathbf{GL}_m(\F_q)$,
or equivalently, if and only if
\[
\mathbf{rank}(M-M_0)=\mathbf{rank}(M'-M_0)\ .
\]
Thus the radial functions are exactly those that depend only on
the rank distance from~$M_0$.
\medskip

Interestingly, as in Examples~\ref{ex:rad1} and~\ref{ex:rad2}, we have endowed
in Examples~\ref{ex:37} and~\ref{ex:38} the same set with two different homogeneous space structures,
giving rise to two different notions of radiality. Indeed, any function that is radial with respect to the latter action is also radial with respect to the former,
whereas the converse does not hold in general. For instance,
taking $\mathbf F_0=\mathbf 0$, the two systems
$(x_1^2,0,\ldots,0)$ and $(x_1x_2,0,\ldots,0)$ have coefficient
matrices of rank one but are not isomorphic, since they have
different numbers of common zeros.

\end{enumerate}
\medskip

So far, we have viewed radial functions as functions
on $X$. Under the identification of $\mathbb{C}[X]$
with a subspace of $\mathbb{C}[G]$ given in
Equation~\eqref{eq:identifCX}, a radial function can equivalently
be viewed as a function on $G$ which is invariant
under both left and right multiplication by
elements of $H$.
In other words, a radial function depends only on
the double $H$-coset of its argument, where
\[
HgH
\eqdef 
\{hgh'\colon h,h'\in H\}\ .
\]
We let $H\backslash G/H$ denote the set of
double $H$-cosets.
Notice that the identification of $X$ with $G/H$
induces a one-to-one correspondence between the
$H$-orbits of $X$ and the double $H$-cosets of $G$
given by, $H\cdot\mathbf{x}$ is identified to $Hg_{\mathbf{x}}H$  
where $g_{\mathbf{x}}\in G$ is any element
satisfying $g_{\mathbf{x}}\cdot\mathbf{x}_0
=\mathbf{x}$.
Indeed, letting $\mathbf{x}=g\cdot\mathbf{x}_0$,
we have the following disjoint union
\[
HgH
=
\bigsqcup_{\mathbf{y}\in H\cdot\mathbf{x}}
g_{\mathbf{y}}H.
\]
In particular,
$
|HgH|=|H|\cdot|H\cdot\mathbf{x}|.
$
We can therefore associate with each double
$H$-coset $HgH$ the following unit vectorn
\begin{equation*}
\ket{HgH}
	\eqdef 
	\frac{1}{\sqrt{|HgH|}}
	\sum_{a\in HgH}\ket{a}
	=
	\frac{1}{\sqrt{|H\cdot\mathbf{x}|}}
	\sum_{\mathbf{y}\in H\cdot\mathbf{x}}
	\ket{\mathbf{y}},
\end{equation*}
where the last equality follows from
Equation~\eqref{eq:identifCX}.
Since double $H$-cosets partition $G$ and radial
functions are precisely the functions which are
constant on each double $H$-coset, the family~$
\left(\ket{D}\right)_{D\in H\backslash G/H}
$
forms an orthonormal basis of the space of
radial functions.
In particular, the dimension of this space is
$|H\backslash G/H|$.

\subsection{Gelfand pairs}

It turns out that radial functions might have simpler Fourier transforms. However, how much they simplify strongly depends on the $G$--space $X$ (with stabilizer $\stab$ for some~$\vec{x}_0 \in X$) under consideration. In
particular, the Fourier transform takes a much simpler form when $(G,\stab)$ is a so-called {\it Gelfand pair}. Our aim in this subsection is to introduce this framework, in which we will specialize our general theorems of the next section providing the output of our quantum algorithm.

The framework of Gelfand pairs addresses two of the difficulties we encountered in the non-commutative case. The Fourier
transform of radial functions over Gelfand pairs is essentially scalar, and we can define a canonical basis for the space of radial functions. General
results on Gelfand pairs can be found in~\cite{Dia88, CST08}.

\begin{definition}[Gelfand pair] Let $H$ be a subgroup of $G$. We say that $(G,H)$ is a Gelfand pair if,
	$$
	\forall \lambda \in \widehat{G}, \quad \dim V_\lambda^H \le 1 \; \mbox{ where } \; V_\lambda^H = \left\{\ket{f^{\lambda}}\in V_\lambda: \; \forall h\in \stab,\; \rho_\lambda(h)\ket{f^{\lambda}} = \ket{f^{\lambda}}\right\}.
	$$
By extension, given a homogeneous \(G\)-space \(X\), we say that $(G,X)$ is a Gelfand pair if $(G,H)$ is a Gelfand pair 
    for the stabilizer $H$ of a point $\xv_0\in X$.
\end{definition}

\begin{remark}\label{rem:conj}
	Since $G$ acts transitively on $X$, all point stabilizers are conjugate in $G$. Hence whether~$(G,X)$ is a Gelfand pair is independent of the choice of $\vec{x}_0 \in X$. 
\end{remark}

{\bf \noindent Examples of Gelfand pairs.}
\begin{enumerate}[label=\thesubsection--(\arabic*), ref=\thesubsection-(\arabic*)]\setlength{\itemsep}{5pt}
	\item\label{ex:311} Let $G$ be a finite commutative group and let $N$ be a finite
	group whose action on $G$ preserves the group operation. Suppose
	that $G\rtimes N$ acts on a finite set $X$ and that for all
	$\vec{x},\vec{y}\in X$, there is a unique $g\in G$ such that
	$g\cdot\vec{x}=\vec{y}$. Then $(G\rtimes N,X)$ is a Gelfand pair.
	In particular, dihedral groups together with $X=\mathbb Z/m\mathbb Z$,
	and the hyperoctahedral group $G=\F_2^n\rtimes\mathfrak S_n$
	together with the Hamming cube $X=\F_2^n$ form Gelfand pairs.
	Notice that taking $N$ to be the trivial group, we also recover
	that $(G,G)$ is a Gelfand pair for any finite commutative group
	$G$ acting on itself by translations.
	
	\item $(\mathfrak S_n,\mathcal S_w^n)$ where $\mathcal S_w^n$
	is the set of vectors in $\F_2^n$ with Hamming weight $w$.
	
	\item $(\mathbf{GL}_n(\F_q),\mathcal G_q(n,k))$ where
	$\mathcal G_q(n,k)$ is the set of $k$-dimensional subspaces
	of $\F_q^n$.
	
	\item $\bigl(\mathcal Q_{n,m}\rtimes
	(\mathbf{GL}_n(\F_q)\times\mathbf{GL}_m(\F_q)),
	\mathcal Q_{n,m}\bigr)$ where $\mathcal Q_{n,m}$ is the vector
	space of $m$-tuples of quadratic forms in $n$ variables over $\F_q$
	(see Example~\ref{ex:217}).
	
	\item $\bigl(\F_q^{m\times N}\rtimes
	(\mathbf{GL}_N(\F_q)\times\mathbf{GL}_m(\F_q)),
	\F_q^{m\times N}\bigr)$ where $N=\binom{n+1}{2}$
	(see Example~\ref{ex:218}).
\end{enumerate}
\medskip

	The last two examples follow directly from Example~\ref{ex:311} since, in both cases, the underlying additive
group is commutative and acts simply transitively by translations.
Interestingly, as illustrated in Examples~\ref{ex:37} and~\ref{ex:38},
these two Gelfand pairs give rise, in general, to different
notions of radiality on the same set.

\begin{remark}
		The notion of a Gelfand pair is known to extend to locally compact
		groups. If $G$ is locally compact and $\stab$ is a compact
		subgroup, then $(G,\stab)$ is called a Gelfand pair if the space
		of~$\stab$-fixed vectors in every irreducible continuous unitary
		representation of $G$ has dimension at most one. For references
		on the compact case, see \cite[Chapter~9, pp.~250--253]{CS99}
		while see~\cite[p.~117]{CST08} for the locally compact case.
		
		Examples of such Gelfand pairs include the following. The Euclidean
		isometry group $\mathbb R^n\rtimes\mathbf O_n(\mathbb R)$ acting
		on $\mathbb R^n$, with stabilizer $\stab=\mathbf O_n(\mathbb R)$
		at the origin. The group $\mathbf{SO}_n(\mathbb R)$ acting on the
		unit sphere $\mathbb S^{n-1}$, with stabilizer
		$\stab=\mathbf{SO}_{n-1}(\mathbb R)$ at $\vec{e}_n$.
		The group $\mathbf{GL}_n(\mathbb R)$ acting on the set~$\mathbf{Sym}_n^{++}(\mathbb R)$ of real symmetric positive
		definite matrices of size $n$, with stabilizer
		$\stab=\mathbf O_n(\mathbb R)$ at $\vec{Id}_n$. More generally, taking an arbitrary
		$Q_0\in\mathbf{Sym}_n^{++}(\mathbb R)$, we have
		$\stab=Q_0^{1/2}\mathbf O_n(\mathbb R)Q_0^{-1/2}$ and thus
		$(\mathbf{GL}_n(\mathbb R),\stab)$ is also a Gelfand pair
		by Remark~\ref{rem:conj}.
		
		Notice that the action of $\mathbf{SL}_n(\mathbb R)$ on the set
		of full-rank lattices in $\mathbb R^n$ of a given covolume $c>0$
		(see Example~\ref{eq:SLn}) does not fall within the above framework
		since the stabilizer $\stab=\mathbf{SL}_n(\mathbb Z)$ of
		$\Lambda_0=c^{1/n}\mathbb Z^n$ is not compact for $n\geq 2$.
\end{remark}

In what follows, unless otherwise stated, we restrict ourselves
to finite Gelfand pairs.
The Gelfand pair property has several important consequences. 
In particular we have the following fact that we will extensively use when instantiating our quantum algorithm over Gelfand pairs.
As we will see, it is this fact that makes Fourier analysis particularly simple.

\begin{fact}\label{fact:Gelfand} Let $(G,X)$ be a Gelfand pair. We assume that there are $N+1$ double cosets in $\dcoset$.
\begin{enumerate}\setlength{\itemsep}{5pt}
        \item[\textup{(1)}] The number of $\lambda\in \widehat{G}$ such that $\dim V_\lambda^H = 1$ equals to $N+1$, denote the associated representations by 
        $(\rho_0,V_0),\dots,(\rho_N,V_N)$. We have, 
        $$
        \forall g\in G,\; L_X(g) = \bigoplus_{j=0}^N \rho_j(g) \quad \mbox{ and } \quad \C[X] = \bigoplus_{j=0}^N V_j \ . $$
\item[\textup{(2)}] For each $j\in [N]$, there exists a unique function $\Phi^j_{0}:X\to\C$ in $\ket{\Phi^j_{0}}\in V_j^H$, {\it i.e.,} $\ket{\Phi^j_{0}} \in V_{j}$ 
        and for all $h \in H$, $\rho_{j}(h)\ket{\Phi_{0}^{j}} = \ket{\Phi_{0}^{j}}$, with norm $1$ and such that $\Phi_0^j(\vec{x}_0)$ is real and
        strictly positive. Furthermore, 
        \begin{equation}\label{eq:projPij}
            \Pi_{j}^\stab \eqdef \Pi_{\rho_j}^H = \proj{\Phi^j_{0}}
        \end{equation}
        where $\Pi_{\rho_j}^{H}$ is the orthogonal projector onto the space $V_{j}^{H}$.
        The functions~$\left(\Phi_{0}^{j}\right)_{j \in [N]}$ are called {\em spherical functions}.
        \item[\textup{(3)}] We have,
        \begin{equation}\label{eq:phix} 
        	V_j = \mathbf{Span}\left(\ket{\Phi^j_{\xv}}: \; \vec{x} \in X\right) \quad \mbox{ where } \; \ket{\Phi^{j}_{\vec{x}}} \eqdef L_X(g_\xv)\ket{\Phi^j_{0}} \ . 
        \end{equation}  
\end{enumerate}
\end{fact}

\subsection{Spherical Fourier transform}

It turns out that when $(G,X)$ is a Gelfand pair, the Fourier transform of a radial function is determined by {\it a single scalar}
per block! Indeed, by Fact~\ref{fact:Gelfand}, and in particular Equation~\eqref{eq:projPij}, the orthogonal projector onto $V_j^H$ is $\Pi_j^H=\proj{\Phi_0^j}$. For a radial function $f$, each Fourier block $\widehat f(\rho_j)$ is a scalar multiple of this projector (by Lemma~\ref{lemma:Vpi}). Taking~$\ket{\Phi_0^j}$ as the first vector of an orthonormal basis of $V_j$ gives the following fact.

\begin{fact}[Spherical Fourier transform, {\cite[Proposition 4.7.2]{CST08}}]
	\label{fact:spherique}
	Let $(G,X)$ be a finite Gelfand pair and let
	$d_j \overset{\mathrm{def}}{=} \dim V_j$.
	For every radial function $f\colon X\to\mathbb{C}$, we have
	\begin{equation}
		\forall j\in[N], \qquad
		\widehat{f}(\rho_j)
		=
		\sqrt{\frac{|G|}{d_j}}\,
		\widetilde{f}(j)
		|\Phi_0^j\rangle\langle\Phi_0^j|,
		\label{eq:spherical-fourier-block}
	\end{equation}
	where $\widetilde{f}$ is called the \emph{spherical Fourier
		transform} of $f$ and is defined by
	\begin{equation}\label{eq:spherique}
		\widetilde{f}(j)\eqdef 
		\sum_{\mathbf{x}\in X}
		f(\mathbf{x})\overline{\Phi_0^j(\mathbf{x})}\ .
	\end{equation}
\end{fact}

\begin{remark}
	Since $\left(|\Phi_0^j\rangle\right)_{j\in[N]}$ forms an
	orthonormal basis of the space of radial functions
	on $X$, the spherical Fourier transform is unitary.
	In particular, for every radial function
	$f:X\to\mathbb{C}$, we have the following inversion
	and Parseval identities,
	\[
	|f\rangle
	=
	\sum_{j=0}^N
	\widetilde{f}(j)|\Phi_0^j\rangle
	\qquad\text{and}\qquad
	\|f\|^2
	=
	\sum_{j=0}^N|\widetilde{f}(j)|^2.
	\]
\end{remark}

 \section{A quantum algorithm for sampling dual points from homogeneous spaces}\label{sec:LWO}

We are now ready to establish
a new quantum algorithm which generalizes Regev's reduction~\cite{R05} in the context of 
homogeneous spaces. As Regev's reduction enabled to identify the Learning With Error ($\LWE$) and its source of hardness, our quantum algorithm identifies a new problem, that we call Learning With Orbits (\textsf{LWO}), and its associated source of hardness.

The $\LWO$ problem is based 
on the notion of inverting a given group action (and it can be thought generally 
as a decoding problem). It then appears that depending on the considered group action and its underlying group and set, it can be instantiated in many ways. We thus show how, for example, the latter is instantiated to recover $\LWE$ or many other well-known problems studied in cryptography like the Code Equivalence Problem ($\CEP$), the Lattice Isomorphism Problem~($\LIP$) or even problems studied in multivariate-- and isogeny--based cryptography. Therefore, our quantum algorithm formally identifies the source of hardness of problems  arising from quantum safe cryptography (and beyond, because of the considerable freedom one has when instantiating). 
We will discuss some instantiations in more details in Section~\ref{sec:inst}.

\subsection{The Learning With Orbit (LWO) problem and its source of hardness}

In order to make it easier to understand the definition of $\LWO$ -- which is based on the framework presented earlier, namely that of the homogeneous space and associated concepts such as orbit codes -- and, in particular, to spare the reader the need to refer back to earlier sections of the paper, we will begin by recalling a few key concepts.

Let $G$ be a finite group and let $X$ be a $G$--space with associated action $g\cdot \xv$, {\it i.e.,} for all $\vec{x},\vec{y} \in X$, it exists $g \in G$ such that $g \cdot \vec{x} = \vec{y}$. We fix a reference point $\xv_0\in X$ and denote by 
$\stab$ its stabilizer. Given a subgroup~$K \leq G$, we will consider the orbit code~${\cO_K} \eqdef K\cdot \xv_0$ (see Definition~\ref{def:orbitcodes}). Orbit codes 
contains a symmetrical property with respect to the group action $G\acts X$, we actually have~$K\acts {\cO_K}$ because
\[
\forall k,k'\in K, \quad k\cdot (k'\cdot \xv_0)= kk'\cdot \xv_0 \in {\cO_K} \ .
\]
Consequently, any orbit code can be seen as cosets ${\cO_K} \cong K/ H\cap K$ where $H \cap K$ is the stabilizer of~$\xv_0$ on~$K$. An ``error'' on the orbit code 
${\cO_K}$ can then be observed whenever its breaks its symmetry by belonging to another orbit,
\textit{i.e.,} when for some $k\in K$ we have 
$$
\vec{y} = k\cdot \vec{e} \notin {\cO_K} \ . 
$$
A natural way of defining the decoding problem for orbit codes is then to recover $k\cdot \xv_0$ given the element $\yv = k\cdot \ev$. This 
motivates the following problem.

\begin{problem}[Learning With Orbits]\label{problem:LWO} Let $X$ be a $G$--space, $\xv_0\in X$ and let $H$ be its stabilizer in~$G$. Let $f\colon X\to \mathbb{C}$ be such that $|f|^2$ is a distribution. Finally, we let $K$ denote a subgroup of $G$. The Learning With Orbits $(\mathsf{LWO})$ problem is the following. 
\medskip

    {\noindent $\mathsf{LWO}(G,X,\xv_0,f,K)\colon$}
    \begin{itemize}\setlength{\itemsep}{5pt}
        \item Given $\yv \eqdef k\cdot \ev$ where $k$ is sampled uniformly from $K$ and $\ev$ is sampled independently according 
        to $|f|^2$.
        \item Goal: find $k'\in k\left( H \cap K \right)$.
    \end{itemize}
\end{problem}

\begin{remark}
For fixed $\mathbf{x}_0$ and $f$, the $\mathsf{LWO}$ problem only
depends on the action of $K$ on $X$, since~$H \cap K = \{ k \in K\colon\; k\cdot \vec{x}_0 = \vec{x}_0 \}$.
However, different choices of the ambient group $G$ may induce
different geometries on $X$, as they may give rise to different
$H$-orbits and thus to different notions of radiality.
\end{remark}

The following non-exhaustive list of examples illustrates
how several computational problems commonly studied in
cryptography can be viewed as instantiations of $\LWO$ through
an appropriate choice of the underlying homogeneous space.
\medskip

\bfemph{Examples of instanciations of $\LWO$.}
\begin{enumerate}[label=\thesubsection--(\arabic*), ref=\thesubsection-(\arabic*)]\setlength{\itemsep}{5pt}
	
	\item\label{ex:Hcc} {\bf Decoding binary linear codes.} Let $G = \F_2^n\ltimes \mathfrak{S}_n$ acting on  $X = \F_2^n$ as $(\cv,\pi) \cdot \vec{e} = \cv+\pi(\ev)$ and $\xv_0 = \mathbf{0}$, thus $H = \{ \vec{0}\} \times \mathfrak{S}_n$ (see Example~\ref{ex:212}). Consider 
	$K =\CC\times \{\mathrm{id}\}$ where~$\CC\subseteq \F_2^n$ is a linear code. Then $K$ is a subgroup of $G$ and,
	$$
	\mathsf{LWO}\Big(\F_2^n\ltimes \mathfrak{S}_n,\F_2^n,\mathbf{0},f,K\Big)
	$$ 
	consists of recovering $\cv\in \CC$ given $\yv = (\cv,\mathrm{id}) \cdot \ev = \cv+\ev$ where~$\ev$ is sampled from the distribution~$\abs{f}^2$ and $\cv$ is sampled uniformly in $\CC$. It is exactly the decoding problem on~$\CC$.
\item\label{eq:CEP} {\bf Permutation equivalence of binary linear codes.} Let $G = \GL_{n}(\F_2)$ acting on~$X = \mathcal{G}_{2}(n,k)$ be the set of $k$-dimension subspaces of $\F_2^n$ as~$A\cdot \mathcal{C} = \{Av\colon \; v\in \mathcal{C} \}$ (see Example~\ref{ex:qjohnsonsch}). 
	Fix $\xv_0 = \CC_0$ to be a linear code of dimension~$k$ in $\F_2^n$. Consider~$K = \{P_\pi\colon\; \pi\in\mathfrak{S}_n\}$ with the permutation matrices $P_\pi \in \mathbb{F}_{2}^{n \times n}$ associated to~$\pi \in \mathfrak{S}_n$. Then $K\cong\mathfrak{S}_n$ is a subgroup and, 
	$$
	\mathsf{LWO}\Big(\GL_{n}(\F_2),\mathcal{G}_{2}(n,k),\CC_0,\mathbf{1}_{\CC_0},\mathfrak{S}_n\Big), 
	$$
consists of recovering $\pi'\in \mathfrak{S}_n$ given $\CC = P_\pi \cdot \CC_0$ such that $P_{\pi'}\cdot \CC_0 = \CC$. That is an instance of the Code Equivalence Problem (\CEP).

	\item\label{ex:LWE} {\bf Learning With Errors ($\LWE$)} Let $G=(\mathbb{Z}/q\mathbb{Z})^{m}\rtimes\mathfrak S_m$
	act on $X=(\mathbb{Z}/q\mathbb{Z})^m$ as in Example~\ref{ex:Hcc}. Take $\mathbf x_0=\vec{0}$ and fix~$\vec{A}\in (\mathbb{Z}/q\mathbb{Z})^{m\times n}$ with full rank (where $m \geq n$).
	Consider $K=\{(\vec{A}\vec{s},\mathrm{id})\colon \;\vec{s}\in (\mathbb{Z}/q\mathbb{Z})^n\}$.
	Then,
	$$
	\mathsf{LWO}\Big((\mathbb{Z}/q\mathbb{Z})^m\rtimes\mathfrak{S}_m,(\mathbb{Z}/q\mathbb{Z})^m,\vec{0},f,K\Big)
	$$
	consists of recovering $\vec{s}$ given $\vec{A}$ and
	$\vec{y}=\vec{A}\vec{s}+ \vec{e}$, where $\vec{s}$ is uniform in $(\mathbb{Z}/q\mathbb{Z})^n$
	and $\vec{e}$ is sampled according to $|f|^{2}$.
	This is the Learning With Errors ($\LWE$) problem. 
	\end{enumerate} 
	\medskip

	\begin{remark}[On the difference between Hamming decoding and $\mathsf{LWE}$]
		Suppose for simplicity that~$q$ is prime. The similarity between
		Examples~\ref{ex:Hcc} and~\ref{ex:LWE} is no coincidence. For a fixed
		matrix $\vec{A}\in\mathbb{F}_q^{m\times n}$ of full column rank,
		recovering $\mathbf{s}$ from $\vec{A}\mathbf{s}+\mathbf{e}$ amounts
		to decoding the linear code
		$\mathcal{C}=\{\vec{A}\mathbf{s}\colon\;\mathbf{s}\in\mathbb{F}_q^n\}$.
		
		To describe the Hamming geometry of $X=\mathbb{F}_q^m$, it is
		natural to take
		\[
		G \eqdef X\rtimes M_{m,q},
		\quad \text{where }\;
		M_{m,q} \eqdef 
		(\mathbb{F}_q^\times)^m\rtimes\mathfrak{S}_m \ . 
		\]
		Notice that $M_{m,q}$ is the group of linear Hamming isometries.
		Indeed, by permuting the coordinates and scaling each of them
		independently by a non-zero scalar, one can map any vector to
		any other vector of the same Hamming weight. Thus the orbits
		of the stabilizer $H=\{\mathbf{0}\}\times M_{m,q}$ of
		$\mathbf{x}_0=\mathbf{0}$ are precisely the Hamming spheres
		centered at $\mathbf{0}$.
		
		In $\mathsf{LWE}$, the coordinates of $\mathbf{e}$ are sampled independently
		according to a common distribution $\chi$ over $\mathbb{F}_q$.
		We may therefore take
		\[
		f(\mathbf{e})
		\eqdef 
		\prod_{i=1}^m \sqrt{\chi(e_i)}\ .
		\]
		The distribution $\chi$ may assign different probabilities to
		distinct non-zero elements of $\mathbb{F}_q$. In that case,
		$f$ is not radial for the above choice of $H$.
		If $\chi(a)=\chi(-a)$ for all $a\in\mathbb{F}_q$, one may
		instead take
		\[
		G=X\rtimes
		\bigl(\{\pm1\}^m\rtimes\mathfrak{S}_m\bigr),
		\]
		whose stabilizer of $\mathbf{0}$ acts by permuting the coordinates
		and changing their signs independently. Consequently, $f$ is
		radial for this choice of homogeneous space structure.
		
		In both cases, $K=\mathcal{C}\times\{\mathrm{id}\}$ acts by
		translations. Hence the decoding problem is unchanged for a
		fixed error law, although the stabilizer orbits may differ.
	\end{remark}
	
\medskip 
	
	\begin{enumerate}[label=\thesubsection--(\arabic*), ref=\thesubsection-(\arabic*)]\setlength{\itemsep}{5pt}
	\item[4.1--(4)] {\bf Lattice isomorphism.} Let $G=\mathbf{GL}_n(\mathbb R)$ act on $X=\mathbf{Sym}^{++}_n(\mathbb R)$,
	the set of real symmetric positive definite matrices of size $n$, by
	$A\cdot Q=AQA^\top$ (see Example~\ref{ex:216}). Fix $\mathbf x_0=Q_0\in X$ and notice that 
	$
	A\cdot Q_0=Q_0
	\Longleftrightarrow
	Q_0^{-1/2}A Q_0^{1/2}\in \mathbf{O}_n(\mathbb R)$ and 
	thus~$H=Q_0^{1/2}\mathbf{O}_n(\mathbb R)Q_0^{-1/2}$.
	\medskip

	{\it \noindent General lattices.}
	Consider the subgroup $K=\mathbf{GL}_n(\mathbb Z)$ of unimodular matrices.
	Then
	\[
	H\cap K=\{V\in\mathbf{GL}_n(\mathbb Z)\colon \; VQ_0V^\top=Q_0\}
	\]
	is the group of integral automorphisms of $Q_0$ for this action. Thus,
	\[
	\mathsf{LWO}\Big(\mathbf{GL}_n(\mathbb R),
	\mathbf{Sym}^{++}_n(\mathbb R),Q_0,
	\mathbf 1_{Q_0},\mathbf{GL}_n(\mathbb Z)\Big)
	\]
	consists in finding, given $Q=UQ_0U^\top$ with $U\in K$, a matrix
	$U'\in K$ satisfying $U'Q_0(U')^\top=Q$, or equivalently, $U'\in U(H\cap K)$. 
	This is the quadratic form formulation of the
	Lattice Isomorphism Problem (\textsf{LIP}) \cite[\S 2.2]{DvW22}.
	
\medskip

	{\it \noindent The cubic lattice.}
	Take $\Lambda_0=\mathbb Z^n$ with its canonical basis, so that
	$\mathbf x_0=Q_0=\vec{Id}_n$. Then~$H= \mathbf{O}_n(\mathbb R)$ and
	$H\cap K= \mathbf{O}_n(\mathbb Z)$ is the group of signed permutation
	matrices. In this case,
	\[
	\mathsf{LWO}\Big(\mathbf{GL}_n(\mathbb R),
	\mathbf{Sym}^{++}_n(\mathbb R),\vec{Id}_n,
	\mathbf 1_{\vec{Id}_{n}},\mathbf{GL}_n(\mathbb Z)\Big)
	\]
	consists in finding, given $Q=UU^\top$ with $U\in K$, a matrix
	$U'\in K$ such that $U'(U')^\top=Q$. Equivalently,
	$U'\in U\, \mathbf{O}_n(\mathbb Z)$. This is the quadratic form
	formulation of $\mathbb Z\mathsf{LIP}$ \cite{BGPS23}.
	More generally, taking $\Lambda_0=c^{1/n}\mathbb Z^n$ of covolume
	$c>0$ amounts to replacing $\vec{Id}_{n}$ by~$c^{2/n}\vec{Id}_{n}$.

	\item[4.1--(5)] {\bf Vectorization for the CSIDH action.}
	Let $p>3$ be a prime with $p\equiv 3\pmod 4$, and let
	$\pi=\sqrt{-p}$ and $\mathcal O=\mathbb Z[\pi]$. Let
	$X=\operatorname{Ell}_p(\mathcal O,\pi)$ denote the set of
	$\mathbb F_p$-isomorphism classes of supersingular elliptic curves~$E/\mathbb F_p$ with~$\operatorname{End}_{\mathbb F_p}(E)\simeq\mathcal O$,
	where Frobenius corresponds to~$\pi$.
	The ideal class group $G=\operatorname{Cl}(\mathcal O)$ acts freely and
	transitively on $X$ by $[\mathfrak a]\star E=E/E[\mathfrak a]$, using an
	integral representative prime to $p$ \cite[Theorem~7]{CLMPR18}.
	Take $\mathbf x_0=E_0\in X$ and $K=G$. Then~$H=\{1\}$ and,
	\[
	\mathsf{LWO}\Big(\operatorname{Cl}(\mathcal O),
	\operatorname{Ell}_p(\mathcal O,\pi),E_0,
	\mathbf 1_{E_0},\operatorname{Cl}(\mathcal O)\Big)
	\]
	consists of recovering the unique ideal class $[\mathfrak a]$ given
	$E=[\mathfrak a]\star E_0$. This is the vectorization problem
	\cite[Problem~6]{Cou06} for the action used in \textsf{CSIDH}~\cite{CLM+18}.
	Here $[\mathfrak a]$ is uniform in $\operatorname{Cl}(\mathcal O)$.
	The original protocol samples secret exponents from a bounded interval.
	
\item[4.1--(6)] {\bf Isomorphism of polynomials with two secrets.} We give two instantiations of $\LWO$ corresponding to the
	same problem, one in terms of quadratic systems and the
	other in terms of their coefficient matrices. In either
	case, the pair $(S,T)$ is sampled uniformly from
	$L=\mathbf{GL}_n(\mathbb{F}_q)\times\mathbf{GL}_m(\mathbb{F}_q)$.

	Let $q$ be a prime power and let~$V=\mathcal Q_{n,m}$ denote the
	$\mathbb F_q$-vector space of $m$-tuples of homogeneous quadratic forms
	in $n$ variables. Fix $\mathbf F_0\in V$. We give two instantiations
	of the same problem, in both of which the secret $(S,T)$ is sampled uniformly from
	$L=\mathbf{GL}_n(\mathbb F_q)\times\mathbf{GL}_m(\mathbb F_q)$.
	\medskip

	{\it \noindent Quadratic systems.}
	Let $G_1=V\rtimes L$ act on $X_1=V$ by
	$
	(\mathbf P,S,T)\cdot\mathbf F
	=\mathbf P+T\circ\mathbf F\circ S^{-1}
	$. Since the additive group of $V$ acts simply transitively on $X_1$,
	$(G_1,X_1)$ is a Gelfand pair by Example~\ref{ex:311}.
	Take $\mathbf x_0=\mathbf F_0$ and $K_1=\{\mathbf 0\}\times L$.
	The stabilizer of $\mathbf F_0$ in $G_1$ is~$
	H_1=\{(\mathbf F_0-T\circ\mathbf F_0\circ S^{-1},S,T):(S,T)\in L\}
	$. In particular, $H_1\cap K_1=\{\mathbf 0\}\times L_0$, where~$L_0=\{(S,T)\in L:T\circ\mathbf F_0=\mathbf F_0\circ S\}$. Thus,
	\[
	\mathsf{LWO}\Big(G_1,V,\mathbf F_0,\mathbf 1_{\mathbf F_0},K_1\Big)
	\]
	consists in finding, given $\mathbf F=T\circ\mathbf F_0\circ S^{-1}$,
	a pair $(S',T')\in L$ satisfying $\mathbf F=T'\circ\mathbf F_0\circ(S')^{-1}$, or equivalently, $(S',T')\in(S,T)L_0$.
	This is the homogeneous quadratic
	variant of the Isomorphism of Polynomials with Two Secrets problem
	(\textsf{IP2S}) (see \cite[Definitions~2.11 and~2.15]{DPS20}).
	\medskip

	{\it \noindent Coefficient matrices.}
	Let $N=\binom{n+1}{2}$ and let $\nu_2(\mathbf x)$ be the column vector
	of monomials~$x_i x_j$ with $1\leq i\leq j\leq n$, in some fixed order.
	Identify $V$ with $M=\mathbb F_q^{m\times N}$ by writing
	$\mathbf F(\mathbf x)=M_{\mathbf F}\nu_2(\mathbf x)$.
	The identity $\nu_2(S\mathbf x)=\rho(S)\nu_2(\mathbf x)$ defines a
	representation~$\rho\colon\mathbf{GL}_n(\mathbb F_q)\to\mathbf{GL}_N(\mathbb F_q)$.
	Writing $M_0=M_{\mathbf F_0}$, we have
	\[
	\mathbf F=T\circ\mathbf F_0\circ S^{-1}
	\;\Longleftrightarrow\;
	M_{\mathbf F}=TM_0\rho(S)^{-1}.
	\]
	In particular, $L_0=\{(S,T)\in L\colon TM_0=M_0\rho(S)\}$.
	We now allow independent changes of bases on $M$ as in the space of
	bilinear forms \cite{Del78}. Since $\rho(-S)=\rho(S)$, the matrix~$\rho(S)$ alone does not determine $S$ when $q$ is odd.
	To retain both secrets, we include~$S$ as a separate coordinate
	acting trivially on $M$. Let,
	$
		G_2=\bigl(M\rtimes(\mathbf{GL}_N(\mathbb F_q)
		\times\mathbf{GL}_m(\mathbb F_q))\bigr)
		\times\mathbf{GL}_n(\mathbb F_q),
	$
	acting on $X_2 = M$ as 	$(P,A,T,S)\cdot Y=P+TYA^{-1}$.
	The additive group of $M$ acts simply transitively on $X_2$, so
	$(G_2,X_2)$ is again a Gelfand pair by Example~\ref{ex:311}.
	Take~$\vec{x}_0=M_0$ and $K_2=\iota(L)$, where
	$\iota(S,T)=(0,\rho(S),T,S)$ is an injective homomorphism. Then~$
	H_2=\{(M_0-TM_0A^{-1},A,T,S)\colon \; A\in\mathbf{GL}_N(\mathbb F_q),\
	(S,T)\in L\}$ and 
	 $H_2\cap K_2=\iota(L_0)$.
	Hence,
	\[
	\mathsf{LWO}\Big(G_2,M,M_0,\mathbf 1_{M_0},K_2\Big)
	\]
	consists in finding, given $Y=TM_0\rho(S)^{-1}$, a pair $(S',T')\in L$
	such that $Y=T'M_0\rho(S')^{-1}$. 
	\medskip

	{\noindent \it Comparison of the two instantiations.}
	Under the identification of quadratic systems with their
	coefficient matrices, the two instantiations of $\LWO$ described
	above give rise to the same $\mathsf{IP2S}$ problem. Indeed, taking
	$Y=M_{\mathbf{F}}$, the set of solutions $(S',T')\in L$
	is precisely~$(S,T)L_0$ in either instantiation.
	
	The difference lies in the choice of the ambient group.
	In the first instantiation, changes of variables induce
	transformations of the form $\rho(S)$ on the space of
	degree-two monomials. In the second instantiation, we allow
	arbitrary changes of basis on this space through the action
	of $\mathbf{GL}_N(\mathbb{F}_q)$, while retaining the
	constraint $A=\rho(S)$ within the subgroup $K_2$.
	
	Consequently, as illustrated in Examples~\ref{ex:37} and~\ref{ex:38},
	the two instantiations give rise to different notions of
	radiality. In the former, radial functions depend only on
	the isomorphism class of $\mathbf{F}-\mathbf{F}_0$, whereas
	in the latter, they depend only on the rank of~$M_{\mathbf{F}}-M_{\mathbf{F}_0}$. The choice of the group $G$ will then change what our quantum reduction will ultimately output.

	\item[4.1--(7)] {\bf Decoding in the Lee metric.}
	Let
	$G=(\mathbb{Z}/q\mathbb{Z})^m\rtimes(\{\pm 1\}^m\rtimes\mathfrak{S}_m)$ acting on
	$X=(\mathbb{Z}/q\mathbb{Z})^m$ as
	$
	(\mathbf c,\boldsymbol\varepsilon,\pi)\cdot\mathbf e
	=\mathbf c+\boldsymbol\varepsilon\star\pi(\mathbf e)
	$
	where $\star$ denotes the component-wise product. 
	Notice that the transformations $x\mapsto c+\varepsilon x$
	of $\mathbb{Z}/q\mathbb{Z}$ form the dihedral group $D_q$
	of order $2q$, for~$q\geq 3$. Consequently, $G$ is
	isomorphic to the so-called \emph{wreath product}
	\[
	D_q\wr\mathfrak{S}_m
	\eqdef
	D_q^m\rtimes\mathfrak{S}_m,
	\]
	where $\mathfrak{S}_m$ acts on $D_q^m$ by permuting
	its $m$ factors.
Take $\mathbf x_0=\mathbf 0$, thus
	$H=\{\mathbf 0\}\times(\{\pm1\}^m\rtimes\mathfrak S_m)$.
	Consider $K=\mathcal C\times\{\mathrm{id}\}$ where
	$\mathcal C\subseteq (\mathbb{Z}/q\mathbb{Z})^m$ is an additive code. Then $K$ is a
	subgroup and,
	\[
	\mathsf{LWO}\left(
	(\mathbb{Z}/q\mathbb{Z})^m\rtimes(\{\pm1\}^m\rtimes\mathfrak S_m),
	(\mathbb{Z}/q\mathbb{Z})^m,\mathbf 0,f,K
	\right)
	\]
	consists of recovering $\mathbf c\in\mathcal C$ given
	$\mathbf y=\mathbf c+\mathbf e$ where $\mathbf e$ is sampled
	according to $|f|^2$ and $\mathbf c$ is sampled uniformly from
	$\mathcal C$. This is an instance
	of the decoding problem in the Lee metric
	\cite[Chapter~10]{Rot06}.
	However, unlike in the Hamming case, the $H$-orbits
	do not coincide in general with the spheres centered at
	$\mathbf 0$ in the Lee metric. Indeed, two elements of $X$
	lie in the same~$H$-orbit if and only if they have the same
	\emph{Lee composition}, namely the same number of coordinates
	of Lee weight $i$ for every $i\in[\lfloor q/2\rfloor]$.
	For instance, $(2,0)$ and $(1,1)$ in~$(\mathbb Z/5\mathbb Z)^2$
	have the same Lee weight but lie in distinct $H$-orbits. Therefore, any function depending only on the Lee weight
	is radial, whereas the converse does not hold in general.
	
\end{enumerate}
\medskip 
\begin{remark} $\mathsf{LWO}$ can also be defined without fixing $K$ but a distribution $\kappa$ of subgroups of~$G$. We write accordingly $\mathsf{LWO}(G,X,\xv_0,f,\kappa)$. Then, the problem $\mathsf{LWO}(G,X,\xv_0,f,K)$ corresponds to the case where the subgroups are distributed 
    according to $\kappa = \delta_{K}$. In practice, the distribution~$\kappa$ depends on the convenient or efficient manners we have to sample 
    random subgroups of $G$. For this reason, we prefer to express the general results depending on the choice of the 
    group $K$ and apply them to each application.

    For instance, consider the decoding problem. The distribution $\kappa$ should sample subgroups of~$\F_2^n\ltimes \mathfrak{S}_n$ of the form $\CC\times \{\mathrm{id}\}$. Therefore, $\kappa = \kappa'\times \{\mathrm{id}\}$ where 
    $\kappa'$ is a distribution of vector subspaces of $\F_2^n$. Usually, $\kappa'$ is defined by sampling uniformly random matrices 
    of $\F_2^{k\times n}$, which defines the generator matrix of the random code, or random matrices of $\F_2^{(n-k)\times n}$, which defines 
    the parity-check matrix of the code.
\end{remark}
We are now ready to present our quantum algorithm which extends Regev's reduction~\cite{R05}. Conceptually, it works the same way:
create an entangled state, disentangle it using an algorithm solving \textsf{LWO} to obtain a superposition of errors 
and then apply the appropriate \textsf{QFT}. The final 
state obtained then contains information about the Fourier decomposition of $\mathbf{1}_{\cO_K}$. Our reduction will be presented in a general context but also specialized to 
the case of Gelfand pairs.
We start with Theorem~\ref{theorem:reduction} stating  the source of hardness of $\mathsf{LWO}$ in full generality. Before setting this out, let us recalling the definition of the {\it trace distance} between two quantum states $\ket{\psi}$ and $\ket{\phi}$, 
\begin{equation}\label{eq:traceDist}
	\dtr{\ket{\psi}}{\ket{\phi}} \eqdef \sqrt{1-\abs{\braket{\psi}{\phi}}^2}\ . 
\end{equation}
The main interest of the trace distance in quantum computing lies in the fact that it provides an upper bound on the {\it statistical distance} between the distributions obtained by performing the same measurement on~$\ket{\psi}$ and~$\ket{\phi}$.
\begin{fact}[\cite{NC10}{,Th 9.2}] We let $p_m$ ({\it resp.} $q_m$) denote the probability of getting the outcome $m$ when measuring  
	$\ket{\psi}$ ({\it resp.} $\ket{\phi}$). Let $\vec{p} \eqdef (p_m)_{m}$ and $\vec{q} \eqdef (q_m)_{m}$, then
	\begin{equation}
        \label{eq:tracedistancetotalvardist}
		\mathrm{D}_{\mathrm{stat}}(\mathbf{p},\mathbf{q}) \le \dtr{\ket{\psi}}{\ket{\phi}}
	\end{equation}
	where $\mathrm{D}_{\mathrm{stat}}$ is called the statistical distance and is defined by 
	\[
	\mathrm{D}_{\mathrm{stat}}\left(\mathbf{p},\mathbf{q}\right) \eqdef \frac{1}{2}\sum_{m}\abs{p_m-q_m}.
	\]
\end{fact}

\begin{theorem}\label{theorem:reduction} Let $(G,X)$ be a homogeneous space and, we let $f\colon X \rightarrow \mathbb{C}$  denote a positive and radial function (as per Definition~\ref{def:radial}).

	Suppose that there exists an algorithm $\A$ solving $\mathsf{LWO}(G,X,\xv_0,f,K)$ in running time $T_{\A}$ and with 
success probability $\varepsilon_{\A}$. 
Suppose also that there exists a quantum algorithm $\B$ implementing the Quantum Fourier Transform $\mathcal{F}_{G}$ (as per Definition~\ref{def:QFT}) in running time $T_{G}$.

Then, there exists a quantum algorithm, using $\A$ and $\B$ as subroutines,  running in time $O\left( \log_2 |G| + T_{\A} + T_{G} \right)$, that takes as input $K$ and outputs a state 
$\ket{\phi_{\A}}$ satisfying,
\begin{multline*} 
\dtr{\ket{\phi_\A}}{\ket{\phi_{\mathrm{ideal}}}} \le \sqrt{1- \frac{\abs{{\cO_K}}}{Z}\cdot \varepsilon_{\A}^2} \\ \mbox{where }\; \ket{\phi_\mathrm{ideal}} \eqdef 
		\frac{1}{\sqrt{|H|\cdot Z}}
\sum_{\lambda\in\widehat{G}}
\sqrt{\frac{d_\lambda}{|G|}}
\ket{\lambda}\otimes
\sum_{i=1}^{d_\lambda}
\widehat{\mathbf{1}_{\mathcal{O}_K}}(\sigma_\lambda) \cdot 
\widehat{f}(\sigma_\lambda)
\ket{i}\otimes\ket{i}
\end{multline*} 
for some normalizing factor $Z$.
\end{theorem}

In the following corollary, we state the theorem for the case of Gelfand pairs $(G, X)$. 
The algebraic structures arising from Gelfand pairs (see \S\ref{sec:FAGelfand}) allows us to simplify the quantum state in Theorem \ref{theorem:reduction} by considering only the spherical transform (as per Fact \ref{fact:spherique}, particularly Equation~\eqref{eq:spherique}) of $f$ and $1_{\mathcal{O}_{K}}$ which returns scalar rather than matrices.

\begin{corollary}\label{coro:reduction} Let $(G,X)$ be a Gelfand pair and, we let $f\colon X \rightarrow \mathbb{C}$ denote a positive and radial function (as per Definition~\ref{def:radial}).

	Suppose that there exists an algorithm $\A$ solving $\mathsf{LWO}(G,X,\xv_0,f,K)$ in running time $T_{\A}$ and with 
success probability $\varepsilon_{\A}$. 
Suppose also that there exists a quantum algorithm $\B$ implementing the Quantum Fourier Transform $\mathcal{F}_{G}$ (as per Definition~\ref{def:QFT}) in running time $T_{G}$.

Then, there exists a quantum algorithm, using $\A$ and $\B$ as subroutines, running in time $O\left( \log_2 |G| + T_{\A} + T_{G} \right)$, that takes as input $K$ and outputs a state 
$\ket{\phi_{\A}}$ satisfying,
\begin{multline*}
       \dtr{\ket{\phi_\A}}{\ket{\phi_{\mathrm{ideal}}}} \le \sqrt{1- \frac{\abs{{\cO_K}}}{Z}\cdot \varepsilon_{\A}^2}  \\
       \mbox{where } \; \ket{\phi_\mathrm{ideal}} \eqdef 
       \frac{|\mathcal{O}_K|}{\sqrt{Z}}
       \sum_{j=0}^{N}
       \widetilde{f}(j)\ket{j}
       \otimes\Pi_j^K\ket{\Phi_0^j}
       \otimes\ket{\Phi_0^j}
\end{multline*}
    for some normalizing factor $Z$ and isometries $U_j:V_j\to \C^{d_j}$. 

\end{corollary}

\begin{remark}
    \label{remark:Z}
	The factor $Z$ in the above theorem and corollary turns out to verify,
	$$
	Z = |\mathcal{O}_{K}| + \sum_{\substack{\vec{c}, \vec{c'} \in \mathcal{O}_{K},\; \vec{x},\vec{x}' \in X \\ \vec{c} \neq \vec{c}', \vec{x}\neq \vec{x}'}}\overline{f(\vec{x}')} f(\vec{x}) \braket{k_{\vec{c}'} \cdot \vec{x}' }{k_{\vec{c}} \cdot \vec{x}}
	$$
	where given $\vec{c} \in \mathcal{O}_{K}$, we let $k_{\vec{c}}$ denote a fixed element in $K$ such that $\vec{c} = k_{\vec{c}} \cdot \vec{x}_0$. 
	In particular,~$Z = |\mathcal{O}_{K}|$ when $f = 1_{\{\vec{x}_0\}}$. 
\end{remark}

\subsection{Our quantum algorithm}

Our aim in this subsection is to describe the quantum algorithm that yields to Theorem~\ref{theorem:reduction} and to prove the latter. Our algorithm proceeds in the same way than Regev's reduction~\cite{R05} except that its operations are carried out within the broader framework provided by $\LWO$. 
In Regev's reduction~\cite{R05}, the central idea is that by using an algorithm solving $\LWE$, one can build 
a superposition of noisy code points. Our quantum algorithm starts similarly by using a $\LWO$ solver to build the following superposition of ``orbit-noisy'' $\mathcal{O}_{K} = K \cdot \vec{x}_0$ points,
\begin{equation}\label{eq:noiseoperator}
    \frac{1}{\sqrt{Z}}\sum_{\cv\in {\cO_K}}\sum_{\xv\in X}f(\xv)\ket{k_\cv\cdot \xv}
\end{equation}
where $Z$ is a normalizing factor ensuring that it is a quantum state and the $k_{\vec{c}} \in K$ are fixed representatives of the $\vec{c}$ in  $\mathcal{O}_{K} = K \cdot \vec{x}_0$ . 
As in the usual Regev's reduction, this superposition of errors turns out to have a simple expression 
when we apply the operator $\QFT_G$, {\it i.e.,} the quantum Fourier transform over $G$ (as per Definition~\ref{def:QFT}), on it. It then involves the Fourier transform (as per Definition~\ref{de:FT}) of the function $\mathbf{1}_{{\cO_K}}$,
\begin{equation}\label{eq:noiseoperatorQFT}
    \QFT_G\frac{1}{\sqrt{Z}}\sum_{\cv\in {\cO_K}}\sum_{\xv\in X}f(\xv)\ket{k_\cv\cdot \xv}
     = \frac{1}{\sqrt{Z}} \sum_{\lambda\in \widehat{G}}\sqrt{\frac{d_\lambda}{\abs{X}}}
     \ket{\lambda}\otimes \widehat{\mathbf{1}_{{\cO_K}}}(\sigma_\lambda)\sum_{i=1}^{d_\lambda}\ket{i}\otimes 
     \widehat{f}(\sigma_\lambda)\sum_{k=1}^{d_\lambda}\ket{k}
\end{equation}

Original Regev's reduction~\cite{R05} exactly produces the analogue (in the $\LWE$ setting) of the above quantum state. However, it supposes to use a perfect solver $\A$, {\it i.e.,} $\varepsilon_{\A}=1$. 
In our case, we will not make this strong assumption, we will instead assume that the $\LWO$ decoder~$\A$ succeeds with probability $\varepsilon_{\A}\in [0,1]$. The price to pay with this weaker assumption is that our reduction will not produce the quantum state given by Equation~\eqref{eq:noiseoperator}. However, as shown in \S\ref{subsubsec:distideal}, the produced state will be at trace distance $\leq \sqrt{1- |\mathcal{O}_K|/Z \cdot \varepsilon_{\mathcal{A}}^{2}}$ of the quantum state given in Equation~\eqref{eq:noiseoperator} (this mainly the analysis given in \cite{DRT23}). 
Now note that applying the unitary~$\QFT_{G}$ cannot increase the trace distance. 
The state produced by the reduction after applying $\QFT_G$ will therefore be at a trace distance $\leq \sqrt{1- |\mathcal{O}_K|/Z \cdot \varepsilon_{\mathcal{A}}^{2}}$ from the right-hand side of Equation~\eqref{eq:noiseoperatorQFT}, which we prove in \S\ref{subsubsec:decnoise}.
Let us, however, begin by formally setting out our quantum algorithm in Algorithm \ref{alg:main}.
\medskip

\begin{figure}[!htbp]
	\centering
\begin{minipage}{\linewidth}
	\begin{tcolorbox}[width=\linewidth, colback=white, colframe=black, colupper=black, boxrule=0.5pt, arc=1.5mm, left=5mm, right=5mm, top=2mm,bottom=2mm,before skip=0pt,after skip=0pt]
		\noindent\textbf{Quantum reduction identifying} $\LWO(G,X,\xv_0,f,K)$ \textbf{source of hardness.}\par\medskip 
		\noindent\textbf{Assumption:} $\A$ be an algorithm solving $\LWO{}(G,X,\xv_0,f,K)$ with success probability~$\varepsilon_{\A}$.
		\begin{enumerate}[label=\textbf{Step--(\arabic*):},leftmargin=*,align=left,labelsep=0.8em,topsep=5pt,itemsep=6pt]
			\item Build the initial state, 
			\begin{equation*}
				\frac{1}{\sqrt{\abs{K}}}\sum_{\ev\in X}\sum_{k\in K}f(\ev)\ket{k}\ket{\ev} . 
			\end{equation*}
			\item Apply a controlled operator $\mathrm{c}L_G$ such that $\mathrm{c}L_G\ket{k}\ket{\ev} = \ket{k}\ket{k\cdot \ev}$,
			\begin{equation*}
				\frac{1}{\sqrt{\abs{K}}}\sum_{\ev\in X}\sum_{k\in K}f(\ev)\ket{k}\ket{k\cdot \ev}.
				\end{equation*}
				\item Apply the unitary $U_\A$ such that $U_\A\ket{k}\ket{k\cdot \xv} = \ket{\A(k\cdot \ev)^{-1}k}\ket{k\cdot \ev}$ to get, 
				\begin{equation}
				\frac{1}{\sqrt{\abs{K}}}\sum_{\ev\in X}\sum_{k\in K}f(\ev)\ket{\A(k\cdot \ev)^{-1}k}\ket{k\cdot \ev}.
				\end{equation}
				\item Remove the first register and apply the operator $\QFT_G$.
\end{enumerate}
	\end{tcolorbox}
\captionof{algorithm}{Steps of the algorithm identifying $\LWO$ source of hardness.}
	\label{alg:main}
\end{minipage}
\end{figure}

\subsubsection{Distance with the ideal state}\label{subsubsec:distideal}

After the three first steps of Algorithm~\ref{alg:main}, we obtain the quantum state defined as,
\begin{equation}\label{eq:psiA}
\ket{\Psi_\A} \eqdef \frac{1}{\sqrt{\abs{K}}}\sum_{\ev\in X}\sum_{k\in K}f(\ev)\ket{\A(k\cdot \ev)^{-1}k}\ket{k\cdot \ev} . 
\end{equation} 
This state is not convenient to study analytically what happens after the last step of Algorithm~\ref{alg:main}, mostly because it heavily depends on the effectiveness of the decoder $\A$. On the other hand, if~$\A$ were perfect, that is, if it resolved $\LWO$ with probability one, then the resulting quantum state would be exactly:
\begin{multline}\label{eq:psiAideal}
\ket{\Psi_{\A_{\mathrm{id}}}} \eqdef \ket{\stab \cap K}\otimes \ket{\Psi^{(1)}_{\A_{\mathrm{id}}}}\quad \mbox{where } \ket{\Psi^{(1)}_{\A_{\mathrm{id}}}} \eqdef \frac{1}{\sqrt{Z}}\sum_{\cv\in \CK}\sum_{\ev\in X}f(\ev)\ket{k_\cv\cdot \ev} \; \mbox{ with } \; \\ 
 \ket{H \cap K}\eqdef \frac{1}{\sqrt{|H \cap K|}} \sum_{\ell \in H \cap K}\ket{\ell} \mbox{ and } k_{\vec{c}} \in K \mbox{ a representative of } \vec{c} = k \cdot \vec{x}_0 \in \mathcal{O}_{K} \ .  
\end{multline} 
We have added the subscript ``ideal'' to indicate that this is an ideal situation, with a ``perfect'' decoder. This ideal state is not the one generally produced at the third step of the reduction.
\begin{remark}
	If we were to aim to reproduce the ideal state, this would require us to take into account ``error amplitudes'' $f$ for which no ambiguity is permitted.
\end{remark}
The inevitable question now is to ask how close the quantum state produced in Algorithm~\ref{alg:main} via the decoder $\A$ and its associated unitary $U_{\A}$ is to the ideal state. The answer is given in the following lemma.

\begin{lemma} \label{lemma:statdis} We let $f\colon X \rightarrow \mathbb{C}$ denote a positive and radial function. Let $\A$ be an algorithm solving 
    $\mathsf{LWO}(G,X,\xv_0,f,K)$ with probability $\varepsilon_{\A}$. We let $\ket{\Psi_{\A}}$ ({\it resp.} $\ket{\Psi_{\A_{\mathrm{id}}}}$) denote the quantum state from Equation~\eqref{eq:psiA} ({\it resp.} Equation~\eqref{eq:psiAideal}). Then,
    \begin{equation}
        \dtr{\ket{\Psi_\A}}{\ket{\Psi_{\mathrm{ideal}}}} \le \sqrt{1- \frac{\abs{{\cO_K}}}{Z}\cdot \varepsilon_{\A}^2} \ . 
    \end{equation}
\end{lemma}

\begin{proof}

    Recall that $H = \left\{ g \in G\colon g\cdot \vec{x}_0 = \vec{x}_0 \right\}$ and $\mathcal{O}_{K} = K\cdot \vec{x}_0$. In particular, $\mathcal{O}_{K}$ is in bijection with the cosets $K/H \cap K$. By using Equation~\eqref{eq:psiAideal} we deduce the following computation,
    \begin{align}
        \ket{\ideal} &= \ket{\stab \cap K}\otimes \frac{1}{\sqrt{Z}}\sum_{\cv\in \CK}\sum_{\ev\in X}f(\ev)\ket{k_\cv\cdot \ev} \nonumber \\
        &=\frac{1}{\abs{H \cap K}}\ket{H \cap K}\otimes \frac{1}{\sqrt{Z}}\sum_{k\in K}\sum_{\ev\in X}f(\ev)\ket{k\cdot \xv}\label{eq:idealsumk}
    \end{align}
as the $k_{\vec{c}} \in K$ are fixed representatives of the $\vec{c}$ in  $\mathcal{O}_{K}$ and each coset has size $|H \cap K|$. Now, we can write the inner-product between $\ket{\psi_\A}$ and $\ket{\ideal}$ by using the Equation~\eqref{eq:idealsumk} as,
    \begin{align}
        \braket{\Psi_A}{\Psi_{\mathrm{ideal}}} &= 
        \frac{1}{\abs{H \cap K}}\bra{H \cap K}\otimes \frac{1}{\sqrt{Z}}\sum_{k'\in K}\sum_{\xv\in X}f(\xv)\bra{k'\cdot \xv}\nonumber\\
        &\qquad\qquad\qquad\qquad\qquad\qquad\qquad\qquad\frac{1}{\sqrt{\abs{K}}}\sum_{k\in K}\sum_{\ev\in X}f(\ev)\ket{\A(k\cdot \ev)^{-1}k}\ket{k\cdot \ev}\nonumber\\
        &=\frac{1}{\abs{H \cap K} \cdot \sqrt{Z \cdot \abs{K}}}\sum_{k',k\in K}\sum_{\xv,\ev\in X}f(\xv)f(\ev)\braket{H \cap K}{\A(k\cdot \ev)^{-1}k}\braket{k'\cdot \xv}{k\cdot \ev}\label{eq:scalProd}
    \end{align}    
    Let~$\mathcal{G}_\A$ denote 
    the set of pairs that $\A$ decodes correctly when solving $\LWO$, {\it i.e.,}
    $$
    \mathcal{G}_{\A} = \left\{ (k,\vec{e}) \in K \times X\colon \A(k\cdot \ev)^{-1}k\in H\cap K  \right\} \ . 
    $$ 
    In particular,the probability of success $\varepsilon_{\A}$ of $\A$ is given by 
    \begin{equation}\label{eq:epsA}
    	\varepsilon_\A = \mathbb{P}_{k,\vec{x}}\Big( (k,\vec{x}) \in \mathcal{G}_\A\Big) = \sum_{(k',\xv') \in \mathcal{G}_\A}\frac{|f(\xv')|^2}{\abs{K}}
    \end{equation}
where the last equality follows from the fact that in $\LWO$ we choose $k$ uniformly at random in $K$ while $\vec{x}$ is drawn according to $|f|^{2}$.

    Notice now, as $\ket{H \cap K} = \frac{1}{\sqrt{\abs{H \cap K}}} \sum_{\ell \in H \cap K} \ket{\ell}$, that,
\[
    \braket{H \cap K}{\A(k\cdot \ev)^{-1}k} = \begin{cases}
        0 & \text{ if } (k, \ev)\notin \mathcal{G}_\A\\
        \frac{1}{\sqrt{| H \cap K|}} & \text{ otherwise}
    \end{cases}.
    \]
    Plugging this into Equation~\eqref{eq:scalProd} leads to, 
\begin{align}
        \braket{\Psi_A}{\Psi_{\mathrm{ideal}}} 
        &= \frac{1}{|H \cap K | \cdot \sqrt{Z\cdot \abs{H \cap K} \cdot \abs{K}}}\sum_{(k,\ev) \in \mathcal{G}_\A}\sum_{k'\in K}\sum_{\xv\in X}
         f(\xv)f(\ev)\braket{k'\cdot \xv}{k\cdot \ev} \nonumber \\
        &= \frac{1}{\abs{H \cap K} \cdot \abs{K}}\sqrt{\frac{\abs{{\cO_K}}}{Z}}\sum_{(k,\ev) \in \mathcal{G}_\A}\sum_{k'\in K}\sum_{\xv\in X}
         f(\xv)f(\ev)\braket{k'\cdot \xv}{k\cdot \ev} \label{eq:sclaProdf}
    \end{align}
    where in the last equality we used that $|\cO_K| = |K|/|H\cap K|$. 
    We now derive a lower bound on this quantity by exploiting
    the positivity and $H$-invariance of $f$ as it is radial. Fix $(k,\ev)\in\mathcal{G}_{\A}$. For every
    $\ell\in H\cap K$, consider the pair,
    $$
    (k',\vec{x})\eqdef (k\ell,\ell^{-1}\cdot\vec{e})\ .
    $$
    Clearly, these pairs are pairwise distinct and they satisfy,
    $$
    k'\cdot\vec{x}
    = k\ell\cdot(\ell^{-1}\cdot\vec{e})
    = k\cdot \vec{e} \ 
    $$
    Furthermore, by the $H$-invariance of $f$, we have
    $f(\ell^{-1}\cdot\ev)=f(\ev)$.
    Since $f$ is positive, restricting the sum to these
    pairs yields,
    \begin{align*}
    	\sum_{k'\in K}\sum_{\vec{x}\in X}
    	f(\vec{x})f(\vec{e})
    	\langle k'\cdot\vec{x}\mid k\cdot\vec{e}\rangle
    	&\geq
    	\sum_{\ell\in H\cap K}
    	f(\ell^{-1}\cdot\vec{e})f(\vec{e})
    	\notag\\
    	&= |H\cap K|\,f(\vec{e})^2\ .
    \end{align*}
    Therefore, plugging this into Equation~\eqref{eq:sclaProdf} leads to,
    \begin{align*}
    	\langle\Psi_{\A}\mid\Psi_{\mathrm{ideal}}\rangle
    	&\geq
    	\frac{1}{|H\cap K|\cdot|K|}
    	\sqrt{\frac{|\mathcal{O}_K|}{Z}}
    	\sum_{(k,\ev)\in\mathcal{G}_{\A}}
    	|H\cap K|\,f(\ev)^2\\
    	&=
    	\sqrt{\frac{|\mathcal{O}_K|}{Z}}
    	\sum_{(k,\ev)\in\mathcal{G}_{\A}}
    	\frac{f(\ev)^2}{|K|}\\
    	&=
    	\sqrt{\frac{|\mathcal{O}_K|}{Z}}\cdot \varepsilon_{\A},
    \end{align*}
    where the last equality follows from Equation~\eqref{eq:epsA}.  It concludes the proof by definition of the trace distance in Equation~\eqref{eq:traceDist}.
\end{proof}

\subsubsection{From perfect decoding to the noise operator}\label{subsubsec:decnoise}

We now compute the quantum state obtained after applying $\QFT_{G}$ to the ideal state $\ket{\Psi^{(1)}_{\A_{\mathrm{id}}}}$ from Equation~\eqref{eq:psiAideal}. Given that Algorithm~\ref{alg:main} applies~$\QFT_{G}$ to the quantum state $\ket{ \Psi_{\A} }$ after removing the first register, and that the latter is at trace distance~$\leq \sqrt{1- \abs{{\cO_K}}/Z\cdot\varepsilon_{\A}^2}$ from~$\ket{\Psi_{\A_{\mathrm{id}}}} =  \ket{H\cap K} \otimes \ket{\Psi^{(1)}_{\A_{\mathrm{id}}}}$, we will conclude that the quantum state produced during the reduction is at trace distance  $\leq  \sqrt{1- \abs{{\cO_K}}/Z\cdot\varepsilon_{\A}^2}$ from $\QFT_{G}\ket{\Psi^{(1)}_{\A_{\mathrm{id}}}}$. 
Our computation of this quantum state will rely on the following ``noise operator''. We define this operator in full generality because it will be more convenient 
for our computations in the Fourier basis.

\begin{definition}[Noise operator]\label{def:noiseoperator} Let $f \colon G\to \C$, then the noise operator of $f$ is the operator defined on $\C[G]$ by, 
    \begin{equation}\label{eq:no}
        \forall a\in G,\;N_f\ket{a} \eqdef \sum_{g\in G}f(g)\ket{ag} = \sum_{g\in G}f(g)R_G(g^{-1})L_G(a)\ket{e}
    \end{equation}
    where $e$ denotes the identity element of $G$. 
\end{definition}
For any orbit code $\cO_K$, we can define its superposition state by, 
\begin{equation}\label{eq:ketOK}
    \ket{\cO_K} \eqdef \frac{1}{\sqrt{\abs{\cO_K}}}\sum_{\cv\in \cO_K} \ket{\cv}.
\end{equation}
When we apply the noise operator with a radial function on the superposition $\ket{\cO_K}$, we recover the second register $\ket{\Psi^{(1)}_{\A_{\mathrm{id}}}}$ of the ideal state $\ket{\ideal}$.

\begin{lemma}\label{lemma:idealasnoiseop} Let $f \colon X \rightarrow \mathbb{C}$ be a radial function, then 
    \begin{equation}
        \ket{\Psi^{(1)}_{\A_{\mathrm{id}}}} =  \sqrt{\frac{\abs{\cO_K}}{\abs{\stab}\cdot Z}} N_f\ket{\cO_K}
    \end{equation}
    where $\ket{\cO_K} \in \mathbb{C}[X]$ is identified as an element of $\mathbb{C}[G]$ (see~Equation\eqref{eq:identifCX}). 
\end{lemma}
\begin{proof} 
    To prove the lemma, it is enough to show that  for $\vec{y} \in \mathcal{O}_{K}$,
    \[
    N_f\ket{\yv} = \sqrt{\abs{\stab}}\sum_{\ev\in X}f(\ev)\ket{g_\yv\cdot \ev}.
    \]
    Recall that we identify $\ket{y} \in \mathbb{C}[X]$ as an element of $\mathbb{C}[X]$ via $\ket{\yv} = \frac{1}{\sqrt{\abs{\stab}}}\sum_{h\in\stab}\ket{g_\yv h}$ (see~Equation\eqref{eq:identifCX}). Accordingly, 
    $f:X\to G$ is identified as a function $f:G\to \C$ with $f(g) = \frac{f(g\cdot \xv_0)}{\sqrt{\abs{\stab}}}$. Thus by definition of $N_{f}$,
    \[
    N_f\ket{\yv} = \frac{1}{\sqrt{\abs{\stab}}}\sum_{h\in \stab}\sum_{g\in G}f(g)\ket{g_{\yv}hg} .
    \]
    We can make the change of variable $g' = hg$ and use the fact that $f(h^{-1}g') = f(g')$ by radiality, 
    \[
    N_f\ket{\yv} = \frac{1}{\sqrt{\abs{\stab}}}\sum_{h\in \stab}\sum_{g'\in G}f(h^{-1}g')\ket{g_{\yv}{g'}}
    = \sqrt{\abs{\stab}}\sum_{g\in G}f(g)\ket{g_{\yv}g} .
    \]
    The sum over $G$ can be written as a double sum over $X$ and $\stab$ (recall that $X$ and $G/H$ are in bijection via $\vec{x} \mapsto g_{\vec{x}}H$),
    \begin{align*}
        \sqrt{\abs{\stab}}\sum_{g\in G}f(g)\ket{g_{\yv}g} 
        &=\sqrt{\abs{\stab}}\sum_{\xv\in X}\sum_{h\in H}\frac{f(g_\xv h\cdot \xv_0)}{\sqrt{\abs{\stab}}}\ket{g_{\yv}g_\xv h}\\
        &=\sqrt{\abs{\stab}}\sum_{\xv\in X}f(\xv)\ket{g_{\yv}\cdot  \xv}
    \end{align*}
    which concludes the proof by Equation~\eqref{eq:psiAideal}. 
\end{proof}

Expressing $\ket{\Psi^{(1)}_{\A_{\mathrm{id}}}}$ by using the noise operator $N_f$ will turn out to be particularly convenient to obtain an explicit formula for the state $\QFT_G\ket{\Psi^{(1)}_{\A_{\mathrm{id}}}}$.
Indeed, because $N_f\ket{a}$ can be written as right and left translations (Definition~\ref{def:noiseoperator}), we can 
apply Fact \ref{fact:diagonalizationrightleftoperator} which leads to the following theorem.

\begin{theorem}\label{theorem:finalstateregev} 
	Let $f\colon X\to\mathbb{C}$ be a radial function and
	$\mathcal{O}_K=K\cdot\mathbf{x}_0\subseteq X$
	be an orbit code. Then,
	\begin{equation}
		\mathcal{F}_G
		\ket{\Psi_{\mathcal{A}_{\mathrm{id}}}^{(1)}}
		=
		\frac{1}{\sqrt{|H|\cdot Z}}
		\sum_{\lambda\in\widehat{G}}
		\sqrt{\frac{d_\lambda}{|G|}}
		\ket{\lambda}\otimes
		\sum_{i=1}^{d_\lambda}
		\widehat{\mathbf{1}_{\mathcal{O}_K}}(\sigma_\lambda) \cdot 
		\widehat{f}(\sigma_\lambda)
		\ket{i}\otimes\ket{i}.
	\end{equation}
\end{theorem}

\begin{proof}
	Throughout the proof, we identify each function
	$f\colon X\to\mathbb{C}$ with its lift to $G$ given by~$g\mapsto f(g\cdot\mathbf{x}_0)/\sqrt{|H|}$,
	as in Equation~\eqref{eq:identifCX}.
	By Equation~\eqref{eq:no}, for every $a\in G$, we have,
	\[
	N_f\ket{a}
	=
	\sum_{g\in G} f(g)\ket{ag}
	=
	\sum_{g\in G} f(g)L_G(ag)\ket{e},
	\]
	where $e$ denotes the identity element of $G$.
	Furthermore, by Equations~\eqref{eq:identifCX} and~\eqref{eq:ketOK},
	\[
	\ket{\mathcal{O}_K}
	=
	\frac{1}{\sqrt{|\mathcal{O}_K|}}
	\sum_{\mathbf{c}\in\mathcal{O}_K}\ket{\mathbf{c}}
	=
	\frac{1}{\sqrt{|\mathcal{O}_K|}}
	\sum_{g'\in G}\mathbf{1}_{\mathcal{O}_K}(g')\ket{g'}.
	\]
	It follows that
	\[
	N_f\ket{\mathcal{O}_K}
	=
	\frac{1}{\sqrt{|\mathcal{O}_K|}}
	\sum_{g,g'\in G}
	\mathbf{1}_{\mathcal{O}_K}(g')f(g)L_G(g'g)\ket{e}.
	\]
	Since $\sigma_\lambda(e)=I_{d_\lambda}$,
	Definition~\ref{def:QFT} gives,
	\[
	\mathcal{F}_G\ket{e}
	=
	\sum_{\lambda\in\widehat{G}}
	\sqrt{\frac{d_\lambda}{|G|}}
	\ket{\lambda}\otimes
	\sum_{i=1}^{d_\lambda}\ket{i}\otimes\ket{i}.
	\]
	Applying Fact~\ref{fact:diagonalizationrightleftoperator} and using
	$\sigma_\lambda(g'g)=\sigma_\lambda(g')\sigma_\lambda(g)$,
	we obtain,
	\[
	\mathcal{F}_G L_G(g'g)\ket{e}
	=
	\sum_{\lambda\in\widehat{G}}
	\sqrt{\frac{d_\lambda}{|G|}}
	\ket{\lambda}\otimes
	\sum_{i=1}^{d_\lambda}
	\sigma_\lambda(g')\sigma_\lambda(g)\ket{i}\otimes\ket{i}.
	\]
	Now, by Definition~\ref{de:FT}, for each $\lambda\in\widehat{G}$,
	\begin{align*}
		\sum_{g,g'\in G}
		\mathbf{1}_{\mathcal{O}_K}(g')f(g)
		\sigma_\lambda(g')\sigma_\lambda(g)&= 
		\left(
		\sum_{g'\in G}
		\mathbf{1}_{\mathcal{O}_K}(g')\sigma_\lambda(g')
		\right)
		\left(
		\sum_{g\in G}f(g)\sigma_\lambda(g)
		\right)=
		\widehat{\mathbf{1}_{\mathcal{O}_K}}(\sigma_\lambda)
		\widehat{f}(\sigma_\lambda)\ .
	\end{align*}
	Combining these identities yields,
	\begin{equation}
		\label{eq:fourier-noisy-orbit}
		\mathcal{F}_G N_f\ket{\mathcal{O}_K}
		=
		\frac{1}{\sqrt{|\mathcal{O}_K|}}
		\sum_{\lambda\in\widehat{G}}
		\sqrt{\frac{d_\lambda}{|G|}}
		\ket{\lambda}\otimes
		\sum_{i=1}^{d_\lambda}
		\widehat{\mathbf{1}_{\mathcal{O}_K}}(\sigma_\lambda)
		\widehat{f}(\sigma_\lambda)\ket{i}\otimes\ket{i}.
	\end{equation}
	Finally, by Lemma~\ref{lemma:idealasnoiseop},
	\[
	\mathcal{F}_G\ket{\Psi_{\mathcal{A}_{\mathrm{id}}}^{(1)}}
	=
	\sqrt{\frac{|\mathcal{O}_K|}{|H|Z}}\,
	\mathcal{F}_G N_f\ket{\mathcal{O}_K}.
	\]
	Substituting Equation~\eqref{eq:fourier-noisy-orbit}
	into this equation concludes the proof. 
\end{proof}

In the case where $(G,X)$ is a Gelfand pair, the quantum state $	\mathcal{F}_G\ket{\Psi_{\mathcal{A}_{\mathrm{id}}}^{(1)}}$ heavily simplifies thanks to the change of basis to $V_\lambda$ that can be done so that 
the Fourier transform $f$ is essentially scalar (see Fact~\ref{fact:Gelfand}).

\begin{corollary}\label{coro:FTideal}
	Let $(G,X)$ be a Gelfand pair, let $f:X\to\mathbb{C}$ be radial,
	and let $\mathcal{O}_K=K\cdot\mathbf{x}_0$ be an orbit code.
	Let $(\rho_0,V_0),\ldots,(\rho_N,V_N)$ be the irreducible
	representations of Fact~\ref{fact:Gelfand}.
	For each~$j\in[N]$, fix an orthonormal basis
	$\left(\ket{v_i^j}\right)_{i=1}^{d_j}$ of $V_j$ with
	$\ket{v_1^j}=\ket{\Phi_0^j}$, and write
	\[
	\Pi_j^K=\frac{1}{|K|}\sum_{k\in K}\rho_j(k).
	\]
	Then there exists a unitary operator of the form,
	$
	U=\sum_{\lambda\in\widehat{G}}
	\ketbra{\lambda}{\lambda}
	\otimes U_\lambda\otimes\overline{U_\lambda}
	$
	such that,
	\begin{equation}
		\label{eq:spherical-orbit-state}
		U\mathcal{F}_G\ket{\Psi_{\mathcal{A}_{\mathrm{id}}}^{(1)}}
		=
		\frac{|\mathcal{O}_K|}{\sqrt{Z}}
		\sum_{j=0}^{N}
		\widetilde{f}(j)\ket{j}
		\otimes\Pi_j^K\ket{\Phi_0^j}
		\otimes\ket{\Phi_0^j},
	\end{equation}
	where $\widetilde{f}$ is defined in Fact~\ref{fact:spherique}.
\end{corollary}

\begin{proof}
	By Lemma~\ref{lemma:Vpi}, $\widehat{f}(\sigma_\lambda)=0$ whenever $V_\lambda^H=\{0\}$. 
    Thus, by Fact~\ref{fact:Gelfand}, only the $N+1$ classes indexed by $j\in[N]$ can contribute to the sum in 
    Theorem~\ref{theorem:finalstateregev}. For each such $j$, the representations~$\sigma_j$ and $\rho_j$
	are unitarily equivalent. Choose a unitary map~$U_j\colon\mathbb{C}^{d_j}\to V_j$ satisfying
	\[
	\forall g \in G, \; U_j\sigma_j(g)=\rho_j(g)U_j\ . 	
\]
	On the remaining blocks, take $U_\lambda=I_{d_\lambda}$. By Definition~\ref{de:FT}, 
    for every $\psi\colon G\to\mathbb{C}$, we have then,
	\[
	U_j\widehat{\psi}(\sigma_j) = \widehat{\psi}(\rho_j)U_j\ .
	\]
	Furthermore, since $U_j$ is unitary,
	\begin{align*}
		\sum_{i=1}^{d_j}U_j\ket{i}\otimes\overline{U_j}\ket{i}&=
		\sum_{r,s=1}^{d_j}\left(\sum_{i=1}^{d_j}(U_j)_{r,i}\overline{(U_j)_{s,i}}\right)\ket{v_r^j}\otimes\ket{v_s^j}=\sum_{i=1}^{d_j}\ket{v_i^j}\otimes\ket{v_i^j}.
	\end{align*}
	Applying $U$ to the state in Theorem~\ref{theorem:finalstateregev} therefore gives,
	\begin{equation}
		\label{eq:orbit-adapted-basis}
		U\mathcal{F}_G\ket{\Psi_{\mathcal{A}_{\mathrm{id}}}^{(1)}}
        =\frac{1}{\sqrt{|H|Z}}\sum_{j=0}^{N}\sqrt{\frac{d_j}{|G|}}\ket{j}
        \otimes\sum_{i=1}^{d_j}\widehat{\mathbf{1}_{\mathcal{O}_K}}(\rho_j)\widehat{f}(\rho_j)\ket{v_i^j}\otimes\ket{v_i^j}.
	\end{equation}
	Now, since $f$ is radial, its Fourier transform can be expressed by its spherical Fourier transform $\widetilde{f}$ (see Fact~\ref{fact:spherique}),
	\[
	\widehat{f}(\rho_j) = \sqrt{\frac{|G|}{d_j}}\,\widetilde{f}(j)\Pi_j^H \quad \mbox{where } \; 
	\Pi_j^H=\proj{\Phi_0^j}.
	\]
    We recall that each $\cv\in \CK$ can be mapped to a coset $k_{\mathbf{c}}(H\cap K)\in K/(H\cap K)$ via the identification~$k_\cv \cdot \xv_0 = \cv$.
Now, as $\rho_j(h)\Pi_j^H=\Pi_j^H$ for every $h\in H$ by definition of $\Pi_{j}^{H}$, Lemma~\ref{lemma:Vpi} yields,
	\begin{align*}
		\widehat{\mathbf{1}_{\mathcal{O}_K}}(\rho_j)
        &=\sqrt{|H|}\sum_{\mathbf{c}\in\mathcal{O}_K}\rho_j(k_{\mathbf{c}})\Pi_j^H	
        = \frac{\sqrt{|H|}}{|H\cap K|}\sum_{k\in K}\rho_j(k)\Pi_j^H = \sqrt{|H|}\,|\mathcal{O}_K|\,\Pi_j^K\Pi_j^H,
	\end{align*}
	where we used $|\mathcal{O}_K|=|K|/|H\cap K|$.
	Recall now that $\Pi_j^H$ is a projection, thus $(\Pi_j^H)^2=\Pi_j^H$. It follows that,
	\[
	\widehat{\mathbf{1}_{\mathcal{O}_K}}(\rho_j)\widehat{f}(\rho_j)
    =\sqrt{\frac{|G||H|}{d_j}}\,|\mathcal{O}_K|\,\widetilde{f}(j)\Pi_j^K\Pi_j^H.
	\]
	Finally, our choice of basis gives $\Pi_j^H\ket{v_i^j}=\delta_{i,1}\ket{\Phi_0^j}$.
	Hence all the terms expect the $i=1$ vanish in the sum of equation~\eqref{eq:orbit-adapted-basis}.
	Substituting this expression and simplifying the terms, we obtain
	\begin{equation*}
		U\mathcal{F}_G\ket{\Psi_{\mathcal{A}_{\mathrm{id}}}^{(1)}}
        =\frac{|\mathcal{O}_K|}{\sqrt{Z}}\sum_{j=0}^{N}\widetilde{f}(j)\ket{j}\otimes\Pi_j^K\ket{\Phi_0^j}\otimes\ket{\Phi_0^j}
	\end{equation*}
	which concludes the proof. 
\end{proof}

We are now ready to end this section by proving Theorem \ref{theorem:reduction} and Corollary \ref{coro:reduction}.

\begin{proof}[Proof of Theorem ({\it resp.} Corollary) \ref{theorem:reduction} ({\it resp. \ref{coro:reduction}})]  The mentioned quantum algorithm is given in Algorithm \ref{alg:main}. To end the proof we simply have to combine Theorem \ref{theorem:finalstateregev} ({\it resp.} Corollary \ref{coro:FTideal}) with Lemma~\ref{lemma:statdis}.
\end{proof}

 \section{Instantiations}\label{sec:inst}

Our main algorithm (Algorithm~\ref{alg:main}) outputs a quantum state which contains information about dual objects related to 
the orbit code considered in the $\LWO$ instance. However, we have not specified the kind of information contained and which measurement we would need to perform 
on the quantum state. We will provide in Subsection \ref{subsec:associationscheme} an interpretation for the case of Gelfand pairs which turns out to be connected to the theory of the so-called association schemes. Let 
us first recall the formula obtained in Corollary~\ref{coro:FTideal}, 
    \begin{equation*}
        U\QFT_G\ket{\Psi^{(1)}_{\A_{\mathrm{id}}}} = \frac{\abs{\cO_K}}{\sqrt{Z}}\sum_{j=0}^N \widetilde{f}(j) \ket{j}\otimes \Pi_j^K \ket{\Phi_0^j}\otimes \ket{\Phi_0^j}
    \end{equation*}
where $U$ is some unitary. Note that applying a unitary on a quantum state do not remove any information contain in it. However, we cannot 
assume without argument that measuring in the obtained basis is efficient. We will start by arguing that this quantum state contains informations that 
we believe are conceptually related to the notion of dual points. 
\begin{lemma}\label{lemma:strongfourier} Let $\{\ket{\chi^j}\}_{\chi^j}$ be an orthonormal basis of $V_j$ (by using notation of Fact \ref{fact:Gelfand}),
    \begin{equation*}
        \Pi_j^K \ket{\Phi_0^j} = \frac{1}{\abs{\CK}}\sqrt{\frac{\abs{X}}{d_j}}\sum_{\chi^j}\sum_{\cv\in\CK}\overline{\chi^j(\cv)}\ket{\chi^j}
    \end{equation*}
\end{lemma}
\begin{proof}
    First, we observe that $L_G(g)\ket{\Phi_0^j} = \rho_j(g)\ket{\Phi_0^j}$ since $\ket{\Phi_0^j}\in V_j$. Thus, we have, 
    \begin{align*}
        \Pi_j^K \ket{\Phi_0^j} &= \frac{1}{\abs{K}}\sum_{k\in K}L_G(k)\ket{\Phi_0^j}=\frac{1}{\abs{\CK}}\sum_{\cv\in\CK}\ket{\Phi_\cv^j}.
    \end{align*}
    It turns out that the functions $\ket{\Phi_\cv^j}$ can expressed using 
    the orthonormal basis of $V_j$. Let $E_j$ denote the projector onto the space $V_j$, then by definition it can be written as, 
    \begin{equation*}
        E_j = \sum_{\chi_j}\proj{\chi^j} .
    \end{equation*}
    Furthermore, $\ket{\Phi_0^j} = \sqrt{\frac{\abs{X}}{d_j}}E_j\ket{\xv_0}$ since $\ket{\Phi_0^j}$ corresponds to the projection of the space of $H$-invariant functions 
    on $V_j$. By definition of the representation $\rho_j$, we have also have $\rho_j(g)E_j\ket{\xv_0} = E_j L_G(g)\ket{\xv_0}$. In particular, we have 
    $\ket{\Phi_{\cv}^j} = \rho_{k_\cv}\ket{\Phi_0^j} = \sqrt{\frac{\abs{X}}{d_j}}E_j\ket{\cv}$ for $\cv\in \CK$,
    \begin{equation*}
        \Phi_{\cv}^j(\xv) = \sqrt{\frac{\abs{X}}{d_j}}\sum_{\chi_j}\chi^j_{\ell}(\xv)\overline{\chi^j_{\ell}(\cv)} \ . 
    \end{equation*}
    Therefore, we have that,  
    \begin{align*}
        \Pi_j^K \ket{\Phi_0^j}&= \frac{1}{\abs{\CK}}\sum_{\cv\in\CK}\ket{\Phi_\cv^j}
        =\frac{1}{\abs{\CK}}\sum_{\cv\in\CK}\sum_{\xv\in X}\Phi_\cv^j(\xv)\ket{\xv}\\
        &=\frac{1}{\abs{\CK}}\sqrt{\frac{\abs{X}}{d_j}}\sum_{\cv\in\CK}\sum_{\chi^j}\chi^j(\xv)\overline{\chi^j(\cv)}\ket{\xv}\\
        &=\frac{1}{\abs{\CK}}\sqrt{\frac{\abs{X}}{d_j}}\sum_{\chi^j}\sum_{\cv\in\CK}\overline{\chi^j(\cv)}\ket{\chi^j}
    \end{align*}
    which concludes the proof. 
\end{proof}

\begin{remark} \label{remark:hammingsup}Consider the pair $(\F_2^n\ltimes \mathfrak{S}_n,\F_2^n)$ (see Example~\ref{ex:212}). One 
    can show that an orthonormal basis of $V_j$ (see, \textit{e.g.}, \cite[\S 5.3]{CST08}) is given by the set $\{\ket{\chi_\yv}\colon \; \abs{\yv} = j\}$ with 
    \[
    \ket{\chi_\yv} = \frac{1}{\sqrt{2^n}}\sum_{\xv\in\F_2^n}(-1)^{\langle \xv,\yv\rangle}\ket{\xv}
    \]
    where $\langle \xv,\yv\rangle$ denotes the usual inner product on $\F_2^n$. Applying Lemma~\ref{lemma:strongfourier} with 
    this orthonormal basis and an orbit code with $K = \CC\times \{\mathrm{id}\}$ gives,
    \begin{align*}
        \Pi_j^K \ket{\Phi_0^j}
        & = \frac{1}{2^k}\sqrt{\frac{1}{\binom{n}{j}}}\sum_{\yv\in\F_2^n\atop{\abs{\yv}=  j}}\sum_{\cv\in \CC}(-1)^{\langle \vec{c},\yv\rangle}\ket{\chi_\yv} =\sqrt{\frac{1}{\binom{n}{j}}}\sum_{\cv^\perp\in \CC^\perp\atop{\abs{\cv^\perp}=  j}}\ket{\chi_{\cv^\perp}}
    \end{align*}
    where $\CC^\perp$ is commonly known as the dual of the code $\CC$ defined by $\CC^\perp = \{\cv^\perp \in \mathbb{F}_{2}^{n}\colon\; \langle \cv^\perp,\cv\rangle = 0\;\text{for all }\cv\in\CC\}$.
\end{remark}

Extending more concretely the result of Remark~\ref{remark:hammingsup} stating that 
the $\Pi_j^H\ket{\Phi_0^j}$ can be seen a superposition over ``dual points''  faces many obstructions. Contrary to the above example, the orthonormal basis 
considered may not be efficient to work with. Moreover, the choice of a basis from which the measurements will return valuable outputs heavily depends 
on the Gelfand pair we are working with. These are common issues when working with $\mathsf{QFT}$'s from non-abelian groups. 

Although it remains apparently hard to perform what we called \textit{strong dual sampling} (as per Definition \ref{def:sampling}), we can still gather informations which remain the same for all 
bases we consider. Indeed, any change of bases will only change the second and third registers (see Fact~\ref{fact:basischangeQFT}) by unitary operations. In particular, 
the measurement on the representation labels does not depend on the choice of basis. This is what we called \textit{weak dual sampling}. Performing 
a weak dual sampling on the ideal state (from Equation~\eqref{eq:spherical-orbit-state} in Corollary\ref{coro:FTideal}) of Algorithm~\ref{alg:main} yields the following sampler of~$j\in [N]$,
\begin{equation*}
    \Prob\left( J_\mathrm{id} = j\right) = \frac{\abs{\CK}^2}{Z}\abs{\widetilde{f}(j)}^2\left\|\Pi_j^K \ket{\Phi_0^j}\right\|^2.
\end{equation*}
As already observed in Lemma~\ref{lemma:strongfourier}, the \textit{information} about the dual objects of the orbit code is contained in $\Pi_j^K \ket{\Phi_0^j}$, thus 
the norm $\left\|\Pi_j^K \ket{\Phi_0^j}\right\|^2$ appearing in the sampler has some importance and we will show in Section~\ref{subsec:associationscheme} that it relates 
to a well-known quantity called dual distribution of a code.

\subsection{Association schemes}
\label{subsec:associationscheme}

We will introduce the notion of (commutative) association schemes, a structure which has been widely studied in different areas of mathematics and computer science. While 
we will not give an exhaustive introduction to the theory of association schemes, our objective is to present results to illustrate the idea 
that association schemes are roughly speaking a graph interpretation of Gelfand pairs, which are more general.

The main advantage of association schemes is that they give a way to study the Fourier analysis of Gelfand pairs without diving 
in the representation theory of non-Abelian groups which can be cumbersome. For instance, association schemes have been well studied in coding theory 
when introduced by Delsarte in~\cite{D72} to obtain bounds on codes and much more developped later, see \textit{e.g.}, \cite{D73,D78,DL98}. These results 
mostly use properties and relations which can be retrieved from Fourier analysis of radial functions.

\begin{definition}[Association scheme]\label{def:associationscheme} An association scheme $(X,\mathcal{R})$ is defined as a set $X$ with a partition $\mathcal{R}$ of $X\times X$ of $N+1$ classes 
    $R_{0},\dots, R_N$ satisfying, 
    \begin{enumerate}\setlength{\itemsep}{5pt}
        \item $R_0 = \Set{(\xv,\xv)}{\xv\in X}$,
\item If $R^\star = \left\{(\yv,\xv)\colon \; (\xv,\yv)\in R\right\}$, then $R^\star \in \mathcal{R}$,
\item For all $i,j,k\in[N]$, there exists $p_{i,j}^k$ such that we have 
        \begin{equation}
            \forall (\xv,\zv)\in R_k, \; \abs{\Set{\yv\in X}{(\xv,\yv)\in R_i\text{ and }(\yv,\zv)\in R_j}} = p_{i,j}^k \ . 
        \end{equation}
\item \label{item:commutativitypijk} We have $p_{i,j}^k = p_{j,i}^k$ for all $i,j,k\in [N]$.
    \end{enumerate}
\end{definition}

Recall that one of the main features of Gelfand pairs was the existence of an orthogonal decomposition,
$$
\mathbb{C}[X]=\bigoplus_{i=0}^{N}V_i
$$
into pairwise non-isomorphic irreducible representations of $G$.
Interestingly, association schemes allow us to recover an analogous decomposition of $\mathbb{C}[X]$ using only the combinatorial structure of the relations between elements 
of $X$, without explicitly relying on an underlying group action.

To see this, we associate with each relation $R_j$ its so-called \emph{adjacency matrix} defined by
\begin{equation}
	A_j\eqdef  \sum_{\mathbf{x},\mathbf{y}\in X} \mathbf{1}_{R_j}(\mathbf{x},\mathbf{y}) \ket{\mathbf{x}}\bra{\mathbf{y}}.
\end{equation}

The motivation behind the third property in Definition~\ref{def:associationscheme} becomes particularly clear when
considering products of adjacency matrices. Indeed, for any $(\mathbf{x},\mathbf{z})\in R_k$,
we have
$$
	\bra{\mathbf{x}}A_iA_j\ket{\mathbf{z}} = 
	\sum_{\mathbf{y}\in X}
	\mathbf{1}_{R_i}(\mathbf{x},\mathbf{y})
	\mathbf{1}_{R_j}(\mathbf{y},\mathbf{z}) =p_{i,j}^k\ .
$$
Therefore,
$$
A_iA_j=\sum_{k=0}^{N}p_{i,j}^k A_k.
$$

In particular, the adjacency matrices form a basis of an $(N+1)$-dimensional algebra,
known as the \emph{Bose--Mesner algebra} of the association scheme.
Furthermore, by the fourth property in Definition~\ref{def:associationscheme}, this algebra is commutative.
We can now recover an orthogonal decomposition
of $\mathbb{C}[X]$ analogous to the one obtained for Gelfand pairs (see Fact~\ref{fact:Gelfand}).

\begin{fact}
	Let $(X,\mathcal{R})$ be a commutative association scheme. The adjacency matrices are simultaneously
	diagonalizable and we have the following orthogonal
	decomposition
	$$
	\mathbb{C}[X]=\bigoplus_{i=0}^{N}V_i,
	$$
	where, for some scalars $p_j(i)\in\mathbb{C}$, $
	V_i=\{v\in\mathbb{C}[X]\colon\;
	\forall j\in[N],\ A_jv=p_j(i)v\} $. We let $E_i$ denote the orthogonal projector
	onto $V_i$.
\end{fact}

The orthogonal projectors
$(E_i)_{i\in[N]}$ form another basis of the
Bose--Mesner algebra. In particular, we have
the following fact.

\begin{fact}
	For each $i\in[N]$, there exists a unique function $q_i\colon [N]\to\mathbb{C}$ such that
	\begin{equation}\label{eq:adjacencyproj} 
		E_i=\frac{1}{|X|}\sum_{j\in[N]}q_i(j)A_j \ .
	\end{equation}
	The values $q_i(j)$ are called the
	\emph{$q$-numbers} of $(X,\mathcal{R})$.
\end{fact}

\bfemph{Dual distributions and $q$-numbers}
The $q$-numbers have certainly importance in the theory of association schemes and their applications. For instance, let $S$ be a subset of $X$, then a natural object to consider are the number 
of elements $(\sv,\tv)\in S\times S$ which belongs to $R_j$, \textit{i.e.}, 
\begin{equation}
    \label{eq:distancedist}
    a_S(j) \eqdef \frac{\abs{\Set{(\sv,\tv)\in R_j}{\sv,\tv\in S}}}{\abs{S}}\ .
\end{equation}
Then, a well-known quantity is the dual distribution of $S$, defined by 
\begin{equation}\label{eq:dualdist}
    a_S'(i) \eqdef \frac{1}{\abs{X}}\sum_{j\in[N]}q_i(j)a_S(j)\ .
\end{equation}

\begin{remark}
    The dual distribution has been notably introduced in coding theory as a way to define a linear programming method to bound the size of a code 
    given its minimum distance~\cite{D72}. In the so-called Hamming scheme, if $\CC\subset \F_2^n$ is a (linear) code, $a_\CC(j)$ is then 
    the weight enumerator of the code, that is $a_\CC(j)$ equals the number of codewords of weight $j$. It satisfies trivial linear constraints which can be used 
    for a linear programming method, \textit{e.g.} $a_\CC(0) = 1$ or $a_\CC\ge 0$. However, these constraints do not give interesting upper bounds. Delsarte then 
    showed that the dual distribution was also non-negative, \textit{i.e.}, $a_\CC'\ge 0$. The last linear constraint then gives Delsarte's linear program which 
    yielded the best general upper-bounds on the size of a code with fixed minimum distance until recently~\cite{AG26}.
\end{remark}

\bfemph{From Gelfand pairs to association schemes} Corollary \ref{coro:reduction} instantiates our quantum algorithm in the 
context of Gelfand pairs which can also be seen in the association scheme view-point. It will give an easier to interpret formula for the weak dual sampler (as per Definition \ref{def:sampling}) on the labels~$j$'s. Naturally, the probability for measuring $j$ turns out 
to be a well-known quantity in the theory of association schemes as introduced by Delsarte, \textit{the dual distribution of a code} as given in Equation\eqref{eq:dualdist}.

\begin{fact} \label{fact:aschemegelfand} Let $(G,X)$ be a Gelfand pair. We define the action $G\acts X\times X$ by 
	$$
	g\cdot (\xv,\yv) \eqdef (g\cdot \xv,g\cdot \yv) \ .
	$$ 
	Let $\mathcal{R}$ be 
    the partition induced by $G\acts X\times X$ on $X\times X$, then $(X,\mathcal{R})$ is a commutative association scheme. More precisely, let $\{H g_j H\}_{j\in [N]}$ be 
    the distinct double cosets of $\dcoset$, then 
    \begin{equation}
        \label{eq:rjgelfand}
        R_j = \Set{(\xv,\yv)\in X\times X}{g_{\xv}^{-1}g_{\yv}\in Hg_j H}
    \end{equation}
    and the projectors $E_j$'s are the projectors on the spaces $V_j$.
\end{fact}
\begin{remark} Any Gelfand pair can define an association scheme. The converse is known to not be true, there exist (commutative) association scheme which cannot 
    be defined using the construction of Fact~\ref{fact:aschemegelfand}. Such association schemes are discussed in~\cite[\S 8]{GK17}, \textit{e.g.}, 
    the Shrikhande graph~\cite[Example 8.1]{GK17}.
\end{remark}

The scheme defined is much more related to the Gelfand pairs than it may appear. We can show that the $q$-numbers are actually the spherical functions we have 
defined when we studied the Fourier analysis of radial functions on Gelfand pairs (see Fact~\ref{fact:Gelfand}).

\begin{proposition} Let $(G,X)$ be a Gelfand pair and let $(X,\mathcal{R})$ be the associated association scheme as defined in Fact~\ref{fact:aschemegelfand}, we have 
    \begin{equation}
    q_j(i) = \sqrt{d_j\abs{X}}\cdot \overline{\Phi_0^j(\xv)}\quad \text{for all } (\xv_0,\xv)\in R_i\ . 
    \end{equation}
\end{proposition}
\begin{proof} The operator $E_j$ is a projection on the space $V_j$. Note that by the Gelfand pair properties (see Fact~\ref{fact:Gelfand}), the dimension of 
    the $V_j^H$ equals one. We show that the function $\psi\colon X\to G$ defined by $\psi(\xv) = \overline{q_j(i)}$ for $(\xv_0,\xv)\in R_i$ is in $V_j^H$, thus 
    it is proportional to $\Phi_0^j$ also in $V_j^H$. It follows from the definition of $\psi$ that it is $H$-invariant because 
    $\psi(h\cdot \xv) = \psi(\xv)$ since $(\xv_0,h\cdot \xv)$ and $(\xv_0,\xv)$ belong to the same $R_i$. Then, we show that, 
    $\ket{\psi}$ belongs to the set $V_j$. We use the relation~\eqref{eq:adjacencyproj} to show that
    \begin{equation}
        \bra{\xv_0}E_j\ket{\xv} = \frac{1}{\abs{X}}q_j(i) = \overline{\psi(\xv)}\quad \text{ for } (\xv_0,\xv)\in R_i\ .
    \end{equation}
    In particular, we deduce that $E_j\ket{\xv_0} =  \frac{1}{\abs{X}}\ket{\psi}$ and thus $\ket{\psi}\in V_j^\stab$. 

    It follows that $\psi(\xv) = \alpha \Phi_0^j(\xv)$ for some $\alpha \in \C$. We have $\Phi_0^j(0) = \sqrt{\frac{d_j}{\abs{X}}}$ (Fact~\ref{fact:Gelfand}) and 
    $\psi_{\xv_0} = q_j(0) = d_j$. Thus, we have $\alpha = \sqrt{d_j \abs{X}}$. Hence, $q_j(i) = \overline{\psi(\xv)} = \sqrt{d_j \abs{X}}\overline{\Phi_0^j(\xv)}$ 
    for $(\xv_0,\xv)\in R_i$.
\end{proof}

This interpretation of the Gelfand pair $(G,X)$ allows us to obtain a succinct formula for the sampler we obtain at the end of our quantum reduction given in 
Algorithm~\ref{alg:main}.

\begin{lemma}\label{lemma:idealsampler} Let $(G,X)$ be a Gelfand pair and let $(X,\mathcal{R})$ be the associated association scheme, then the probability 
    of measuring the outcome $j$ via the weak dual sampling of $\ket{\phi_\mathrm{ideal}}$ (as given in Corollary \ref{coro:reduction}) is 
\begin{equation}
        \Prob\left( j \right) = \frac{\abs{\CK} \cdot \abs{X}}{Z\:d_j}a_{\CK}'(j)|\widetilde{f}(j)|^2 
    \end{equation}
\end{lemma}

\begin{proof} 
	Recall that by Corollary~\ref{coro:reduction},
	\begin{equation}\label{eq:phiIdeal} 
	\ket{\phi_\mathrm{ideal}} = 
	\frac{|\mathcal{O}_K|}{\sqrt{Z}}
	\sum_{j=0}^{N}
	\widetilde{f}(j)\ket{j}
	\otimes\Pi_j^K\ket{\Phi_0^j}
	\otimes\ket{\Phi_0^j} \ .
	\end{equation} 
    We have $\braket{\Phi_{\xv}^j}{\Phi_{\yv}^j} = \frac{q_j(i)}{d_j}$ for $(\xv,\yv)\in R_i$. Moreover, we have
    \begin{equation*}
        \Pi_j^K \ket{\Phi_0^j} = \frac{1}{\abs{K}}\sum_{k\in K} \rho_j(k)\ket{\Phi_0^j} = \frac{1}{\abs{\CK}}\sum_{\cv\in \CK}\ket{\Phi_{\cv}^j}.
    \end{equation*}
    Therefore, we deduce that 
    \begin{equation*}
        \norme{\Pi_j^K \ket{\Phi_0^j}}^2 = \frac{1}{\abs{\CK}^2}\sum_{\cv,\cv'\in \CK}\braket{\Phi_{\cv}^j}{\Phi_{\cv'}^j}\ .
    \end{equation*}
    Note that we can group the couples $(\cv,\cv')\in \CK$ depending on which $R_i$ they belong, then 
    \begin{equation*}
        \norme{\Pi_j^K \ket{\Phi_0^j}}^2 = \frac{1}{\abs{\CK}^2}\sum_{i=0}^N\sum_{(\cv,\cv')\in R_i}\braket{\Phi_{\cv}^j}{\Phi_{\cv'}^j} = \frac{1}{\abs{\CK}d_j}\sum_{i=0}^N a_{\CK}(i)q_j(i)\ . 
    \end{equation*}
    Therefore, we deduce that $\norme{\Pi_j^K \ket{\Phi_0^j}}^2 = \frac{\abs{X}}{\abs{\CK}d_j}a_{\CK}'(j)$.
We deduce that the probability of measuring $j$ from the state in Equation~\eqref{eq:phiIdeal} is given by 
    \begin{equation*}
        \frac{\abs{\cO_K}^2}{Z}\abs{\widetilde{f}(j)}\norme{\Pi_j^K\ket{\Phi_0^j}}^2 = \frac{\abs{\CK}\cdot \abs{X}}{Z\:d_j}a_{\CK}'(j)|\widetilde{f}(j)|^2
    \end{equation*}
    which concludes the proof. 
\end{proof}

We are now ready to state the main theorem of the subsection. 

\begin{theorem}\label{theorem:samplergelfand} Let $(G,X)$ be a Gelfand pair and let $f\colon X\to \mathbb{R}$ be radial and positive.

    Suppose that there exists an algorithm $\A$ solving $\mathsf{LWO}(G,X,\xv_0,f,K)$ in running time $T_{\A}$ and with 
success probability $\varepsilon_{\A}$. 
Suppose also that there exists a quantum algorithm $\B$ implementing the Quantum Fourier Transform $\mathcal{F}_{G}$ (as per Definition~\ref{def:QFT}) in running time $T_{G}$. 

Then, there exists a quantum algorithm, using $\A$ and $\B$ as subroutines,  running in time $O\left( \log_2 |G| + T_{\A} + T_{G} \right)$, that takes as input $K$ and 
outputs $j$ given a distribution $J_\A$ satisfying 
\begin{equation}\label{eq:samplergelfand}
	\Delta\left( J_{\A}, J_{\mathrm{id}} \right) \leq \sqrt{1- \frac{\abs{{\cO_K}}}{Z}\cdot \varepsilon_{\A}^2}
\end{equation}
where $Z$ is as in Theorem \ref{theorem:reduction} and,
$$
\forall j \in [N], \;\; \mathbb{P}\left( J_{\mathrm{id}} = j \right) = \frac{a_{\CK}'(j)|\widetilde{f}(j)|^2}{N}  \quad \mbox{with } \; N = \frac{Z\:d_j}{\abs{\CK}\cdot \abs{X}} \ . 
$$
\end{theorem}

\begin{proof} 
    We consider the quantum algorithm in Corollary~\ref{coro:reduction}, 
    that is Algorithm~\ref{alg:main}. Let $\ket{\phi_\A}$ and~$\ket{\phi_{\mathrm{ideal}}}$ be the states introduced in 
    Corollary~\ref{coro:reduction}. Lemma~\ref{lemma:idealsampler} states that measuring the labels of the state~$\ket{\phi_{\mathrm{ideal}}}$ samples a $j\in [N]$ according 
    to the distribution $J_{\mathrm{id}}$ defined by 
    \begin{equation}
        \Prob[J_\mathrm{id} = j] =  \frac{\abs{\CK} \abs{X}}{Z\:d_j}a_{\CK}'(j)|\widetilde{f}(j)|^2.
    \end{equation}
    Similarly, let $J_\A$ denote the law which describes the probability of observing $j$ when performing the weak dual sampling (as per Definition~\ref{def:sampling}) of $\ket{\phi_\A}$.

    Considering that the algorithm $\A$ fails with probability $\varepsilon_\A$, then the trace distance between~$\ket{\phi_\A}$ and $\ket{\phi_\mathrm{id}}$ is 
    bounded by $\sqrt{1-\frac{\abs{\CK}}{Z}\varepsilon_\A^2}$. Equation~\eqref{eq:tracedistancetotalvardist} then ensures that 
    the statistical distance between $J_\mathrm{id}$ and $J_\A$ is also bounded, we have 
    \begin{equation*}
        \mathrm{D}_{\mathrm{stat}}(J_\mathrm{id},J_\A)\le \sqrt{1-\frac{\abs{\CK}}{Z}\cdot \varepsilon_\A^2}
    \end{equation*}
    which concludes the proof. 
\end{proof}

\begin{corollary}\label{coro:weakDS}
    Let $(G,X)$ be a Gelfand pair and let $f\colon X\to \mathbb{R}$ be radial and positive.

    Suppose that there exists an algorithm $\A$ solving $\mathsf{LWO}(G,X,\xv_0,\delta_{\xv_0},K)$ in running time $T_{\A}$ and with 
success probability $\varepsilon_{\A}$. 
Suppose also that there exists a quantum algorithm $\B$ implementing the Quantum Fourier Transform $\mathcal{F}_{G}$ (as per Definition~\ref{def:QFT}) in running time $T_{G}$.

Then, there exists a quantum algorithm, using $\A$ and $\B$ as subroutines,  running in time $O\left( \log_2 |G| + T_{\A} + T_{G} \right)$, that takes as input $K$ and 
outputs $j$ given a distribution $J_\A$ satisfying 
\begin{equation*}
	\Delta\left( J_{\A}, J_{\mathrm{id}} \right) \leq \sqrt{1-\varepsilon_{\A}^2}
\end{equation*}
where $Z$ is as in Theorem \ref{theorem:reduction} and,
$$
\forall j \in [N], \;\; \mathbb{P}\left( J_{\mathrm{id}} = j \right) = a_{\CK}'(j)
$$
\end{corollary}

\begin{proof} We instantiate Theorem~\ref{theorem:samplergelfand} with $f = \delta_{\xv_0}$. There are two main consequences: 
    $Z = \abs{\CK}$ and~$\widetilde{f}(j) = \sqrt{\frac{d_j}{\abs{X}}}$. Indeed, let us first recall Remark~\ref{remark:Z}, 
    \begin{equation*}
        Z = \abs{\CK}+\sum_{\cv,\cv'\in \CK,\xv,\xv'\in X\atop{\cv\neq \cv',\xv\neq \xv'}}\overline{f(\xv')}f(\xv)\braket{k_{\cv'}\cdot \xv'}{k_{\cv}\cdot \xv}
    \end{equation*}
    which directly yields $Z = \abs{\CK}$ because $f(\xv) = 0$ when $\xv\neq \xv_0$. The spherical transform of $f$ can be 
    easily computed 
    \begin{equation*}
        \widetilde{f}(j) = \sum_{\xv\in X}\delta_{\xv_0}(\xv)\Phi_0^j(\xv) = \Phi_0^j(\xv_0) = \sqrt{\frac{d_j}{\abs{X}}}\ .
    \end{equation*}
    The $N$ given in Theorem~\ref{theorem:samplergelfand} is then exactly,
    \begin{equation*}
        N = \frac{Z\:d_j}{\abs{\CK}\abs{X}} = 1\cdot \abs{f(j)}^2
    \end{equation*}
    which concludes the proof. 
\end{proof}

\subsection{Grassmannian scheme and the Code Equivalence Problem (CEP)}

Our goal in this subsection is to instantiate Corollary~\ref{coro:weakDS} to provide via our quantum algorithm a sampler over some dual distribution. We will in particular instantiate the weak dual sampler of our quantum algorithm in the setting given by the Code Equivalence Problem ($\CEP$) for binary codes (as per Example~\ref{eq:CEP}). Recall that this boils down to considering
the group $G$ to be the general linear group of $\F_2^n$
denoted by $\GL(\F_2^n)$, that is the set of $n\times n$ invertible 
matrices with coefficients in~$\F_2$. Let $\mathcal{G}_k$ be the set of $k$-dimensional vectors subspaces of $\F_2^n$ which is 
usually called the~$k$-Grassmannian. The group $\GL(\F_2^n)$ acts transitively on $\mathcal{G}_k$ with the following action, 
\begin{equation*}
    \forall A\in \GL(\F_2^n),\; \forall \CC\in \mathcal{G}_k,\;\; A\cdot \CC \eqdef \{A\cv\colon\; \cv\in\CC\}\ .
\end{equation*}
The pair $(\GL(\F_2^n),\mathcal{G}_k)$ is a well-known Gelfand pair which is related to the so-called $2$-Johnson association 
scheme. 
\medskip

{\bf \noindent The Code Equivalence Problem as a decoding problem.} In coding theory, elements of~$\mathcal{G}_k$ are called (linear) codes. A well-known problem involving linear codes is $\CEP$, which, given two isometric codes (under the Hamming metric), requires finding the isometry. This is the following problem.

\begin{problem}[$\CEP(\CC)$] Let $\CC\subseteq \mathbb{F}_{2}^{n}$ be a linear code and let $\pi$ be a permutation sampled uniformly from $\mathfrak{S}_n$. The Code Equivalence Problem $(\mathsf{CEP})$ problem is the following. 
	\medskip
	
	{\noindent $\mathsf{CEP}(\mathcal{C})\colon$}
	\begin{itemize}\setlength{\itemsep}{5pt}
        \item Given $\CC' \eqdef \pi\cdot \CC$,
        \item Goal: find $\pi'\in \mathfrak{S}_n$ such that $\pi'\cdot \CC = \CC'$.
    \end{itemize}
\end{problem}
When $\dim \CC = k$, the problem $\CEP(\CC)$ is actually an instantiation of $\LWO$,
\begin{equation*}
    \CEP(\CC) = \LWO\Big(\GL(\F_2^n),\mathcal{G}_k,\CC,\delta_{\CC},K\Big)
\end{equation*}
with $K = \{P_\pi\colon \; \pi\in \mathfrak{S}_n\}\cong \mathfrak{S}_{n}$ where $P_\pi$ denotes the permutation matrix associated to $\pi$.
Considering our discussion in Section~\ref{subsec:associationscheme}, Gelfand pairs can also be interpreted as association schemes and natural relations appear when we 
study the one associated to $k$-Grassmannian.
\begin{fact} Let $(\mathcal{G}_k,\mathcal{R})$ be the association scheme as defined in Fact~\ref{fact:aschemegelfand} from the Gelfand pair $(\GL(\F_2^n),\mathcal{G}_k)$. 
    Let $\tau$ denote the following distance on the $k$-dimensional vector subspaces of $\F_2^n$,
    \begin{equation*}
        \forall \CC,\CC' \in \mathcal{G}_k,\;\; \tau(\CC,\CC') \eqdef k-\dim(\CC\cap \CC') \ . 
    \end{equation*}
    Then, the underlying relations of $(\mathcal{G}_k,\mathcal{R})$ are given by $R_j = \left\{(\CC,\CC')\in \mathcal{G}_k\times \mathcal{G}_k\;|\;\tau(\CC,\CC') = j\right\}$.
\end{fact}

The distance distribution introduced in~\eqref{eq:distancedist} starts becoming meaningful when we look at the orbit codes $\mathcal{O}_{K} = K \cdot \mathcal{C} = \{\pi\cdot \CC\colon \; \pi\in\mathfrak{S}_n\}$. 
Let $a_\CC$ denote the distance distribution $a_{\cO_{K}}$, then we have,
\begin{equation*}
    a_\CC(j)  =\abs{\Set{\pi\cdot \CC}{k-\dim(\CC\cap \pi\cdot \CC) = j}}.
\end{equation*}
The dual distribution $a'_{\mathcal C}$ is then given by
$$
\forall i \in [\min(k,n-k)], \; 
a'_{\mathcal C}(i)
= \sum_{j=0}^{\min(k,n-k)} a_{\mathcal C}(j) q_i(j),
$$
where the $q_i$'s are the so-called \emph{$q$-Hahn polynomials} with $q=2$, whose explicit expressions are given by
\cite[p.~18]{BKZZ24},
\[q_i(j) 
= \frac{m_i}{v_j}\sum_{u=0}^{j}(-1)^{j-u} 2^{ui+\binom{j-u}{2}}\gbinomtwo{k-u}{k-j}\gbinomtwo{k-i}{u}\gbinomtwo{n-k+u-i}{u},
\]
with,
\[
m_i = \gbinomtwo{n}{i} - \gbinomtwo{n}{i-1}
\quad \text{and} \quad
v_j = 2^{j^2}\gbinomtwo{k}{j}\gbinomtwo{n-k}{j}
\]
denote the multiplicities and the valencies of the association scheme, respectively.
Furthermore, each element of $\mathcal O_K$ is obtained from exactly
$|\mathsf{Aut}(\mathcal C)|$ permutations of the coordinates of $\mathcal C$ where $\mathsf{Aut}(\mathcal C) = \{\pi\in\mathfrak S_n\colon\; \pi\cdot\mathcal C=\mathcal C\}$
denotes the automorphism group of $\mathcal C$ under the action of~$\mathfrak S_n$. It follows that,
\begin{equation}\label{eq:a'} 
a'_{\mathcal C}(i)= \frac{1}{|\mathsf{Aut}(\mathcal C)|} \sum_{\pi \in \mathfrak S_n} q_i\left(k-\dim(\mathcal C\cap\pi\cdot\mathcal C)\right) \ . 
\end{equation} 
Now to instantiate Corollary \ref{coro:weakDS} in this setting we first need an efficient solver for $\CEP$. A classical algorithm for solving this problem is Sendrier's {\it Support Splitting Algorithm} (SSA)~\cite{S00}. It operates by iteratively refining a partition of the support of a code using permutation-invariant properties. Although its extension~\cite{SS13} is heuristically expected to succeed on any pair of equivalent binary linear codes
and performs remarkably well in practice, its success is not theoretically guaranteed.

Fortunately, it was proposed in~\cite[Appendix~7.1]{BCGQ11} a deterministic algorithm reducing the permutation
equivalence problem between two binary $[n,k]$-linear codes to at most $\binom{n}{k}$ instances of graph
isomorphism. In particular, for any binary linear code $\mathcal C$ and any $\pi\in\mathfrak S_n$, given
$\mathcal C$ and $\pi\cdot\mathcal C$, this algorithm returns some $\sigma\in\pi\operatorname{Aut}(\mathcal C)$ with probability one and in time bounded by $2^{n(1+o(1))}$. Though the running time of this algorithm is exponential it will be enough for our purpose, proving the following theorem providing a potential quantum algorithmic advantage.

\begin{theorem}
	Let $k \leq n$ be integers and $\mathcal{C} \subseteq \mathbb{F}_{2}^{n}$ be a linear code with dimension $k$. There exists a quantum algorithm running in time $O\left(2^{n(1+o(1))}\right)$ and which outputs $J \in [\min(k,n-k)]$ be distributed as,
	$$
	\forall j \in [\min(k,n-k)], \;\; \mathbb{P}\left( J = j \right) = a_{\mathcal{C}}'(j) \quad \mbox{where }\; a_{\mathcal{C}}' \;  \mbox{ is given in Equation~\eqref{eq:a'}} \ . 
	$$
\end{theorem}

\begin{proof}
	We simply combine Corollary \ref{coro:weakDS} with the algrithm from \cite[Appendix~7.1]{BCGQ11} solving $\CEP$ with success probability one in running time $O\left(2^{n(1+o(1))}\right)$ and the $\mathsf{QFT}$ over $\mathbf{GL}_{n}(\mathbb{F}_{2})$ computed in time $O\left(2^{n}\right)$ \cite{MRR04} .
\end{proof}

 \section{Concluding Remarks and Further Work}\label{sec:conclusion}

We laid the mathematical and algorithmic foundations for an extension of Regev’s quantum reduction. Our quantum reduction then identified the Learning With Orbits ($\LWO$) problem and its source of hardness. The $\LWO$ problem can be interpreted as the problem of ``decoding'' an orbit code from a ``noisy'' orbit. We then showed how several computational problems commonly studied in cryptography can be viewed as instantiations of $\LWO$ through an appropriate choice of an underlying group $G$ acting transitively on a set $X$, {\it i.e.,} through the choice of an underlying homogeneous space. However, as we have seen, for instance with the problem of decoding binary linear codes, a single problem can be written as two different instantiations of $\LWO$, that is, two distinct choices of underlying homogeneous spaces can lead to the same problem. We have thus seen that a crucial concept for deciding which ``structure'' to choose--or not to choose--to describe an instantiation of $\LWO$ was the radiality of its inderlying noise. The latter has to guide our choice depending on the ``geometry'' we wish to consider. Next, we demonstrated that our quantum reduction, which identifies the source of hardness of $\LWO$, yields two types of classical information via two different measures: strong and weak dual sampling (in a sense, the equivalent of strong and weak sampling in the quantum Fourier sampling algorithm).  However, we did not show how to instantiate our quantum reduction in the case of strong dual sampling. This measure depends heavily on the specific implementation of the $\mathsf{QFT}$ used in the reduction. It is therefore highly dependent on the choice of the homogeneous space in $\LWO$, and we leave this for future works. We have, however, shown what our quantum reduction yields to in the case of weak dual sampling. We have demonstrated how the latter allows sampling according to the Delsarte dual distribution. We then showed how this weak dual sampler (which does not exploit the full power of our reduction) could, a priori, already lead to a first potential quantum algorithmic advantage. We did this using the so-called support-splitting algorithm and the homogeneous space setting of the binary code equivalence problem. This setting is particularly interesting because it demonstrates the importance of choosing the appropriate homogeneous space to consider. The code equivalence problem can be instantiated in two different ways: one instantiation yields a useless reduction, while the other is useful. The first involves choosing the action of $G_1 = \mathfrak{S}_{n}$ on a fixed code. The second involves choosing the action of $G_2 = \mathbf{GL}_{n}(\mathbb{F}_{2})$ on the set of all linear codes with fixed dimension.
The issue with the first choice is that constructing the superposition of all permutations of a fixed code $\mathcal{C}$  (via the use of a quantization of an algorithm solving the code equivalence problem) amounts to considering the uniform superposition within the orbit of~$\mathcal{C}$. Therefore, the Fourier transform of this orbit via $G_1$ will always yield the trivial state. We must therefore consider the orbit of the permuted code in a larger space, and this is where $G_2\supsetneq G_1$ came into play.  Finally, as we have also seen, the code equivalence problem, as well as lattice isomorphism problems and problems arising in isogeny and multivariate-based cryptography, are viewed in our instantiation as ``error-free'' $\LWO$ problems. It is also worth noting that our framework makes it easy to define a noisy version of these problems. The concept of ``closeness'' stems from the radial structure resulting from the choice of the underlying homogeneous space.

 We believe that our quantum reduction paves the way for identifying the source of hardness for many problems, as well as for identifying quantum algorithmic advantages through the careful design of strong and weak dual sampling (it is also important to note that we leave the case of infinite groups as a future extension of our work).
Our work also opens up many other lines of research (just as $\LWE$ and Regev’s quantum reduction have done), some examples of which are given below.

\begin{itemize}\setlength{\itemsep}{5pt}
	\item Under suitable parameter conditions, the $\LWE$ problem admits a worst-case to
	average-case self-reduction~\cite{R05}.
	Roughly speaking, the idea is to simulate from fixed ``worst-case''~$\LWE$ samples, fresh ``average'' $\LWE$ samples by taking
	random linear combinations of the original equations, at the cost
	of increasing the noise.
	Interestingly, such reductions crucially rely on the notion of
	{\it duality}. Indeed, to ensure that the
	newly generated equations are nearly uniformly times a secret plus a noise, that is to say are true average~$\LWE$ samples, one
	needs to {\it smooth} the dual lattice, {\it i.e.,} to sample the
	coefficients of these linear combinations almost uniformly modulo
	the dual lattice~\cite{MR07}. However, it is worth noting noting that this concept of a dual lattice lies at the core of Regev’s reduction. Our quantum reduction also identifies a dual structure, but now in a generic way (depending entirely on the choice of the homogeneous space and thus underlying decoding problem considered). We therefore believe that the tools introduced for our reduction will also make it possible to provide worst-case to
	average-case self-reductions for $\LWO$ and its instantiations.

	\item  A natural quantum analogue of $\LWE$ is obtained by putting the
	error term in superposition. This gives rise to two closely
	related problems, formalized in~\cite{CLZ22}.
	Informally, the~$\mathsf{S}\ket{\mathsf{LWE}}$ problem consists in
	recovering the secret given quantum $\LWE$ samples, whereas the~$\mathsf{C}\ket{\mathsf{LWE}}$ problem consists in constructing a
	superposition of~$\LWE$ states over all possible secrets.
	These problems have been instrumental in designing quantum
	algorithms for variants of $\mathsf{SIS}$ and the Dihedral Coset
	Problem~\cite{CLZ22}. Perhaps even more surprisingly, it has recently been established~\cite{CH26}
	of ``quantum equivalence'' between
	$\mathsf{S}\ket{\mathsf{LWE}}$ and the inhomogeneous version of $\mathsf{SIS}$
	($\mathsf{ISIS}$).
	Interestingly, the coding-theoretic counterpart of
	$\mathsf{S}\ket{\mathsf{LWE}}$, known as the {\it Quantum Decoding Problem}, has also been studied in its own right~\cite{CT24,BCT26}.
	Similar ideas have led to remarkable results in verifiable
	quantum advantage~\cite{YZ22} and quantum optimization through~\cite{JSWZSKIKB25,CT25a,Cha25}.
	Finally, quantum superpositions of $\LWE$ samples have found
	applications in cryptography, notably in encryption schemes
	with certified deletion~\cite{Por23} and, somewhat surprisingly, in the construction of quantum {\it oblivious} $\LWE$
	samplers~\cite{DFS24}, with important implications for
	the post-quantum security of lattice-based SNARKs.

	We can then follow the same route with $\LWO$ and thus potentially all the problems studied in quantum-safe cryptography. This begins by first defining the problems $\mathsf{S}\ket{\mathsf{LWO}}$ and $\mathsf{C}\ket{\mathsf{LWO}}$. In what follows, given $\vec{x},\vec{x}_0 \in X$, we let $g_{\vec{x}} \in G$ denote a fixed element such that $\vec{x} = g_{\vec{x}} \cdot \vec{x}_0$.

	\begin{definition}[$\ket{\mathsf{LWO}}$ state]
		Let $(G,X,\vec{x}_0,f,K)$ as given the $\mathsf{LWO}$ problem. We define the
		$\ket{\mathsf{LWO}}$ state associated to $\vec{c} \in K\cdot \vec{x}_0$ as,
		$$
		\ket{\mathsf{LWO}}_{\vec{c},f}
		\eqdef
		\sum_{\vec{e} \in X} f(\vec{e})
		\ket{k_{\vec{c}}\cdot \vec{e}} .
		$$
	\end{definition}
	
	Notice that measuring this state in the ``computational basis''
	yields a classical $\LWO$ sample
	with secret $\vec{c} = k_{\vec{c}} \cdot \vec{x}_0 \in K\cdot \vec{x}_0$ and error distribution $|f|^2$.
	Two natural computational problems then arise from this
	definition (as done for the $\LWE$ case as in~\cite{CLZ22}).
	
	\begin{definition}[Construct-$\ket{\mathsf{LWO}}$]
		The $\mathsf{C}\ket{\mathsf{LWO}}$ problem consists, given $(G,X,\vec{x}_0,f,K)$ as in the $\mathsf{LWO}$ problem,
		in constructing the quantum state,
		$$
		\frac{1}{\sqrt{Z}}
		\sum_{\vec{c} \in K \cdot \vec{x}_0} 
		\ket{\mathsf{LWO}}_{\vec{c},f}
		=
		\frac{1}{\sqrt{Z}}
		\sum_{\vec{c} \in K \cdot \vec{x}_0}
		\sum_{\vec{e} \in X}
		f(\vec{e})
		\ket{k_{\vec{c}} \cdot \vec{e}},
		$$
		where $Z$ is the appropriate normalization factor.
	\end{definition}
	
	\begin{definition}[Search-$\ket{\mathsf{LWO}}$]
		The $\mathsf{S}\ket{\mathsf{LWO}}$ problem consists, given $(G,X,\vec{x}_0,f,K)$ as in the $\mathsf{LWO}$ problem,
		and a single copy of the quantum state,
		\[
		\ket{\mathsf{LWO}}_{\vec{c},f}
		=
		\sum_{\vec{e} \in X} f(\vec{e})
		\ket{k_{\vec{c}} \cdot \vec{e}},
		\]
		where $\vec{c} \in K \cdot \vec{x}_0$ is chosen uniformly
		at random, in recovering $\vec{c}$.
	\end{definition}

\end{itemize} 
\section*{Acknowledgements}

The authors were supported by the European Union (ERC StG, \textsf{IQ-SCALe}, 101219089). Views and opinions expressed are however those of the authors only and do not necessarily reflect those of the European Union or the
European Research Council. Neither the European Union nor the granting authority can be held responsible for them. \bibliographystyle{alpha}   

\begin{thebibliography}{CLM{\etalchar{+}}18b}

\bibitem[AG26]{AG26}
Omar Alrabiah and Venkatesan Guruswami.
\newblock Binary code rate bounds via classical--quantum channels, 2026.

\bibitem[BCGQ11]{BCGQ11}
L{\'a}szl{\'o} Babai, Paolo Codenotti, Joshua~A. Grochow, and Youming Qiao.
\newblock Code equivalence and group isomorphism.
\newblock In {\em Proceedings of the Twenty-Second Annual ACM-SIAM Symposium on
  Discrete Algorithms}, pages 1395--1408. SIAM, 2011.

\bibitem[BCT26]{BCT26}
Agathe Blanvillain, Andr{\'e} Chailloux, and Jean-Pierre Tillich.
\newblock The quantum decoding problem: Tight achievability bounds and
  application to {Regev}'s reduction.
\newblock {\em IEEE Transactions on Information Theory}, 72(7):4980--4999,
  2026.

\bibitem[BDG{\etalchar{+}}26]{BDGJLS26}
Pierre Briaud, Itai Dinur, Riddhi Ghosal, Aayush Jain, Paul Lou, and Amit
  Sahai.
\newblock Quantum advantage via solving multivariate polynomials.
\newblock In {\em Proceedings of the 2026 Annual {ACM-SIAM} Symposium on
  Discrete Algorithms ({SODA})}, pages 1383--1423, 2026.

\bibitem[BGPSD23]{BGPS23}
Huck Bennett, Atul Ganju, Pura Peetathawatchai, and Noah Stephens-Davidowitz.
\newblock Just how hard are rotations of {$\mathbb{Z}^n$}? {A}lgorithms and
  cryptography with the simplest lattice.
\newblock In Carmit Hazay and Martijn Stam, editors, {\em Advances in
  Cryptology -- {EUROCRYPT} 2023, Part {V}}, volume 14008 of {\em Lecture Notes
  in Computer Science}, pages 252--281. Springer, 2023.

\bibitem[BKZZ24]{BKZZ24}
Eiichi Bannai, Hirotake Kurihara, Da~Zhao, and Yan Zhu.
\newblock Bivariate {$Q$}-polynomial structures for the nonbinary {Johnson}
  scheme and the association scheme obtained from attenuated spaces.
\newblock {\em Journal of Algebra}, 657:421--455, 2024.

\bibitem[BMPS20]{BMPS20}
Jean-Fran{\c{c}}ois Biasse, Giacomo Micheli, Edoardo Persichetti, and Paolo
  Santini.
\newblock {LESS} is more: Code-based signatures without syndromes.
\newblock In {\em Progress in Cryptology -- {AFRICACRYPT} 2020}, volume 12174
  of {\em Lecture Notes in Computer Science}, pages 45--65. Springer, 2020.

\bibitem[CD25]{CD25}
André Chailloux and Thomas {Debris-Alazard}.
\newblock New solutions to {D}elsarte's dual linear programs.
\newblock 71(1):297--316, 2025.

\bibitem[CDMT22]{CDMT22a}
Kevin Carrier, Thomas {Debris{-}Alazard}, Charles {Meyer{-}Hilfiger}, and
  Jean{-}Pierre Tillich.
\newblock Statistical decoding 2.0: Reducing decoding to {LPN}. supplementary
  material: Asymptotic parameters and complexities, 2022.
\newblock
  https://github.com/tillich/RLPNdecoding/tree/master/supplementaryMaterial.

\bibitem[CDMT24]{CDMT24}
K{\'{e}}vin Carrier, Thomas Debris{-}Alazard, Charles Meyer{-}Hilfiger, and
  Jean-Pierre Tillich.
\newblock Reduction from sparse {LPN} to {LPN}, dual attack 3.0.
\newblock In Marc Joye and Gregor Leander, editors, {\em Advances in Cryptology
  - {EUROCRYPT} 2024 - 43rd Annual International Conference on the Theory and
  Applications of Cryptographic Techniques, Zurich, Switzerland, May 26-30,
  2024, Proceedings, Part {VI}}, volume 14656, pages 286--315. Springer, 2024.
\newblock Artifact available at
  \url{https://artifacts.iacr.org/eurocrypt/2024/a10/}.

\bibitem[CE03]{CE03}
Henry Cohn and Noam Elkies.
\newblock New upper bounds on sphere packings {I}.
\newblock {\em Annals of Mathematics}, 157(2):689--714, 2003.

\bibitem[CH26]{CH26}
Andr{\'e} Chailloux and Paul Hermouet.
\newblock On the quantum equivalence between {$S|\mathrm{LWE}\rangle$} and
  {ISIS}.
\newblock In {\em Advances in Cryptology -- {CRYPTO} 2026}, volume 16802 of
  {\em Lecture Notes in Computer Science}, pages 391--428. Springer, 2026.

\bibitem[Cha25]{Cha25}
Andr{\'e} Chailloux.
\newblock {OPI} x soft decoders.
\newblock arXiv:2511.22691, 2025.

\bibitem[Chi22]{C22}
Andrew~M. Childs.
\newblock Lecture notes on quantum algorithms.
\newblock Lecture notes, University of Maryland, 2022.
\newblock Version dated 19 September 2022.

\bibitem[CLM{\etalchar{+}}18a]{CLMPR18}
Wouter Castryck, Tanja Lange, Chloe Martindale, Lorenz Panny, and Joost Renes.
\newblock {CSIDH}: An efficient post-quantum commutative group action.
\newblock In Thomas Peyrin and Steven~D. Galbraith, editors, {\em Advances in
  Cryptology -- {ASIACRYPT} 2018, Part {III}}, volume 11274 of {\em Lecture
  Notes in Computer Science}, pages 395--427. Springer, 2018.

\bibitem[CLM{\etalchar{+}}18b]{CLM+18}
Wouter Castryck, Tanja Lange, Chloe Martindale, Lorenz Panny, and Joost Renes.
\newblock {CSIDH}: An efficient post-quantum commutative group action.
\newblock In {\em Advances in Cryptology -- {ASIACRYPT} 2018}, volume 11274 of
  {\em Lecture Notes in Computer Science}, pages 395--427. Springer, 2018.

\bibitem[CLZ22]{CLZ22}
Yilei Chen, Qipeng Liu, and Mark Zhandry.
\newblock Quantum algorithms for variants of average-case lattice problems via
  filtering.
\newblock In Orr Dunkelman and Stefan Dziembowski, editors, {\em Advances in
  Cryptology - {EUROCRYPT} 2022 - 41st Annual International Conference on the
  Theory and Applications of Cryptographic Techniques, Trondheim, Norway, May
  30 - June 3, 2022, Proceedings, Part {III}}, volume 13277, pages 372--401.
  Springer, 2022.

\bibitem[Cou06]{Cou06}
Jean-Marc Couveignes.
\newblock Hard homogeneous spaces.
\newblock Cryptology ePrint Archive, Report 2006/291, 2006.

\bibitem[CS99]{CS99}
John~H. Conway and Neil J.~A. Sloane.
\newblock {\em Sphere Packings, Lattices and Groups}, volume 290 of {\em
  Grundlehren der mathematischen Wissenschaften}.
\newblock Springer-Verlag, New York, third edition, 1999.

\bibitem[CSST08]{CST08}
Tullio Ceccherini-Silberstein, Fabio Scarabotti, and Filippo Tolli.
\newblock {\em Harmonic Analysis on Finite Groups: Representation Theory,
  Gelfand Pairs and Markov Chains}.
\newblock Cambridge Studies in Advanced Mathematics. Cambridge University
  Press, 2008.

\bibitem[CT24]{CT24}
Andr{\'e} Chailloux and Jean-Pierre Tillich.
\newblock The quantum decoding problem.
\newblock In {\em 19th Conference on the Theory of Quantum Computation,
  Communication and Cryptography ({TQC} 2024)}, volume 310 of {\em Leibniz
  International Proceedings in Informatics ({LIPIcs})}, pages 6:1--6:14.
  Schloss Dagstuhl -- Leibniz-Zentrum f{\"u}r Informatik, 2024.

\bibitem[CT25]{CT25a}
Andr\'{e} Chailloux and Jean-Pierre Tillich.
\newblock Quantum advantage from soft decoders.
\newblock In {\em Proceedings of the 57th Annual ACM Symposium on Theory of
  Computing}, STOC '25, page 738–749, New York, NY, USA, 2025. Association
  for Computing Machinery.

\bibitem[Del72]{D72}
Philippe Delsarte.
\newblock Bounds for unrestricted codes, by linear programming.
\newblock {\em Philips Research Reports}, 27(3):272--289, 1972.

\bibitem[Del73]{D73}
Philippe Delsarte.
\newblock {\em An Algebraic Approach to the Association Schemes of Coding
  Theory}.
\newblock PhD thesis, Universit{\'e} catholique de Louvain, June 1973.
\newblock Published in Philips Research Reports Supplements, no. 10, vi+97 pp.

\bibitem[Del78a]{Del78}
Philippe Delsarte.
\newblock Bilinear forms over a finite field, with applications to coding
  theory.
\newblock {\em Journal of Combinatorial Theory, Series A}, 25(3):226--241,
  1978.

\bibitem[Del78b]{D78}
Philippe Delsarte.
\newblock {Hahn} polynomials, discrete harmonics, and {$t$}-designs.
\newblock {\em SIAM Journal on Applied Mathematics}, 34(1):157--166, 1978.

\bibitem[DFS24]{DFS24}
Thomas {Debris-Alazard}, Pouria Fallahpour, and Damien Stehl{\'e}.
\newblock Quantum oblivious {LWE} sampling and insecurity of standard model
  lattice-based {SNARKs}.
\newblock In {\em Proceedings of the 56th Annual {ACM} Symposium on Theory of
  Computing ({STOC} 2024)}, pages 423--434. ACM, 2024.

\bibitem[Dia88]{Dia88}
Persi Diaconis.
\newblock Group representations in probability and statistics.
\newblock {\em Lecture Notes-Monograph Series}, 11:i--192, 1988.

\bibitem[DL98]{DL98}
Philippe Delsarte and Vladimir~Iossifovitch Levenshtein.
\newblock Association schemes and coding theory.
\newblock {\em IEEE Transactions on Information Theory}, 44(6):2477--2504,
  1998.

\bibitem[DP23]{DP23a}
L{\'{e}}o Ducas and Ludo~N. Pulles.
\newblock Accurate score prediction for dual attacks.
\newblock preprint, November 2023.
\newblock preprint.

\bibitem[DPS20]{DPS20}
Jintai Ding, Albrecht Petzoldt, and Dieter~S. Schmidt.
\newblock {\em Multivariate Public Key Cryptosystems}, volume~80 of {\em
  Advances in Information Security}.
\newblock Springer, second edition, 2020.

\bibitem[DRT23]{DRT23}
Thomas {Debris-Alazard}, Maxime Remaud, and Jean{-}Pierre Tillich.
\newblock Quantum reduction of finding short code vectors to the decoding
  problem.
\newblock November 2023.
\newblock in press, see also arXiv:2106.02747 (v2).

\bibitem[DvW22]{DvW22}
L{\'e}o Ducas and Wessel P.~J. van Woerden.
\newblock On the lattice isomorphism problem, quadratic forms, remarkable
  lattices, and cryptography.
\newblock In {\em Advances in Cryptology -- {EUROCRYPT} 2022}, pages 643--673.
  Springer, 2022.

\bibitem[GK17]{GK17}
{\v S}tefan Gy{\"u}rki and Mikhail Klin.
\newblock Some new non-{S}churian association schemes on $2p^2$ points, $p$ an
  odd prime, and related combinatorial structures.
\newblock {\em Australasian Journal of Combinatorics}, 67(2):394--437, 2017.

\bibitem[HR14]{HR14}
Ishay Haviv and Oded Regev.
\newblock On the lattice isomorphism problem.
\newblock In {\em Proceedings of the Twenty-Fifth Annual ACM-SIAM Symposium on
  Discrete Algorithms}, pages 391--404. SIAM, 2014.

\bibitem[Jab01]{J01}
Abdulrahman~Al Jabri.
\newblock A statistical decoding algorithm for general linear block codes.
\newblock In Bahram Honary, editor, {\em Cryptography and coding. Proceedings
  of the 8\textsuperscript{th} IMA International Conference}, volume 2260,
  pages 1--8, Cirencester, UK, December 2001. Springer.

\bibitem[JSW{\etalchar{+}}25]{JSWZSKIKB25}
Stephen~P. Jordan, Noah Shutty, Mary Wootters, Adam Zalcman, Alexander
  Schmidhuber, Robbie King, Sergei~V. Isakov, Tanuj Khattar, and Ryan Babbush.
\newblock Optimization by decoded quantum interferometry.
\newblock {\em Nature}, 646(8086):831--836, 2025.

\bibitem[KL78]{KL78}
Gregory Kabatianskii and Vladimir~Iossifovitch Levenshtein.
\newblock Bounds for packings on a sphere and in space.
\newblock {\em Problems of Information Transmission}, (14):1--17, 1978.

\bibitem[KOW25]{KOW25}
Robin Kothari, Ryan O'Donnell, and Kewen Wu.
\newblock No exponential quantum speedup for {$\mathrm{SIS}^\infty$} anymore,
  2025.

\bibitem[Lev79]{L79a}
Vladimir~Iossifovitch Levenshtein.
\newblock Bounds for packings in {$n-$}dimensional euclidean space.
\newblock {\em Soviet Math. Dokl}, 20:417--421, 1979.

\bibitem[MR07]{MR07}
Daniele Micciancio and Oded Regev.
\newblock Worst-case to average-case reductions based on {Gaussian} measures.
\newblock {\em SIAM Journal on Computing}, 37(1):267--302, 2007.

\bibitem[MR09]{MR09}
Daniele Micciancio and Oded Regev.
\newblock Lattice-based cryptography.
\newblock In {\em Post-quantum cryptography}, pages 147--191. Springer, 2009.

\bibitem[MRR04]{MRR04}
Cristopher Moore, Daniel Rockmore, and Alexander Russell.
\newblock Generic quantum {Fourier} transforms.
\newblock In {\em Proceedings of the Fifteenth Annual ACM-SIAM Symposium on
  Discrete Algorithms}, pages 778--787, 2004.

\bibitem[MRRW77]{MRRW77}
R.~J. McEliece, E.~R. Rodemich, H.~Rumsey, and L.~R. Welch.
\newblock New upper bounds on the rate of a code via the delsarte-macwilliams
  inequalities.
\newblock {\em IEEE Transactions on Information Theory}, 23(2):157--166, 1977.

\bibitem[NC10]{NC10}
Michael~A. Nielsen and Isaac~L. Chuang.
\newblock {\em Quantum Computation and Quantum Information: 10th Anniversary
  Edition}.
\newblock Cambridge University Press, 2010.

\bibitem[Por23]{Por23}
Alexander Poremba.
\newblock Quantum proofs of deletion for learning with errors.
\newblock In {\em 14th Innovations in Theoretical Computer Science Conference
  ({ITCS} 2023)}, volume 251 of {\em Leibniz International Proceedings in
  Informatics ({LIPIcs})}, pages 90:1--90:14. Schloss Dagstuhl --
  Leibniz-Zentrum f{\"u}r Informatik, 2023.

\bibitem[PR97]{PR97}
Erez Petrank and Ron~M. Roth.
\newblock Is code equivalence easy to decide?
\newblock {\em IEEE Transactions on Information Theory}, 43(5):1602--1604,
  1997.

\bibitem[PS97]{PS97}
Wilhelm Plesken and Bernd Souvignier.
\newblock Computing isometries of lattices.
\newblock {\em Journal of Symbolic Computation}, 24(3--4):327--334, 1997.

\bibitem[Reg05]{R05}
Oded Regev.
\newblock On lattices, learning with errors, random linear codes, and
  cryptography.
\newblock In {\em Proceedings of the 37th Annual {ACM} Symposium on Theory of
  Computing, Baltimore, MD, USA, May 22-24, 2005}, pages 84--93, 2005.

\bibitem[Rod80]{R80}
Eugene~R. Rodemich.
\newblock An inequality in coding theory.
\newblock In {\em Papers Presented to the American Mathematical Society},
  volume~1, page~15, 1980.

\bibitem[Rot06]{Rot06}
Ron Roth.
\newblock {\em Introduction to Coding Theory}.
\newblock Cambridge University Press, 2006.

\bibitem[Sag01]{Sag01}
Bruce~E. Sagan.
\newblock {\em The Symmetric Group: Representations, Combinatorial Algorithms,
  and Symmetric Functions}, volume 203 of {\em Graduate Texts in Mathematics}.
\newblock Springer, New York, NY, 2 edition, 2001.

\bibitem[Sch91]{S91b}
Claus{-}Peter Schnorr.
\newblock Factoring integers and computing discrete logarithms via diophantine
  approximations.
\newblock In Donald~W. Davies, editor, {\em Advances in Cryptology -
  {EUROCRYPT} '91, Workshop on the Theory and Application of of Cryptographic
  Techniques, Brighton, UK, April 8-11, 1991, Proceedings}, volume 547 of {\em
  Lecture Notes in Computer Science}, pages 281--293. Springer, 1991.

\bibitem[Sen00]{S00}
Nicolas Sendrier.
\newblock Finding the permutation between equivalent linear codes: The support
  splitting algorithm.
\newblock {\em IEEE Transactions on Information Theory}, 46(4):1193--1203,
  2000.

\bibitem[Sho94]{S94a}
Peter~W. Shor.
\newblock Algorithms for quantum computation: Discrete logarithms and
  factoring.
\newblock In S.~Goldwasser, editor, {\em FOCS}, pages 124--134, 1994.

\bibitem[SS13]{SS13}
Nicolas Sendrier and Dimitris~E. Simos.
\newblock How easy is code equivalence over {$\mathbb{F}_q$}?
\newblock In {\em International Workshop on Coding and Cryptography (WCC
  2013)}, Bergen, Norway, 2013.

\bibitem[SSTX09]{SSTX09}
Damien Stehl{\'{e}}, Ron Steinfeld, Keisuke Tanaka, and Keita Xagawa.
\newblock Efficient public key encryption based on ideal lattices.
\newblock In Mitsuru Matsui, editor, {\em Advances in Cryptology - {ASIACRYPT}
  2009, 15th International Conference on the Theory and Application of
  Cryptology and Information Security, Tokyo, Japan, December 6-10, 2009.
  Proceedings}, volume 5912, pages 617--635. Springer, 2009.

\bibitem[YZ22]{YZ22}
Takahashi Yamakawa and Mark Zhandry.
\newblock Verifiable quantum advantage without structure.
\newblock In {\em 63rd {IEEE} Annual Symposium on Foundations of Computer
  Science, {FOCS} 2022, Denver, CO, USA, October 31 - November 3, 2022}, pages
  69--74. {IEEE}, 2022.

\end{thebibliography}
\newcommand{\etalchar}[1]{$^{#1}$}

\end{document}